\documentclass[11pt]{article}
\usepackage{comment,array,booktabs,multirow,xcolor,subcaption,caption,setspace,threeparttable}
\usepackage{float,afterpage,pdflscape}
\usepackage{amsthm,amsmath,enumerate,amsbsy,amsfonts,amssymb,mathabx,amscd,graphicx,algorithm,algpseudocode,indentfirst}
\usepackage{natbib}
\usepackage[margin=1in]{geometry}
\usepackage{authblk,mathrsfs,epsfig}
\usepackage[colorlinks,bookmarksopen,bookmarksnumbered,citecolor=blue,urlcolor=blue,linkcolor=blue,hypertexnames=false]{hyperref}
\hypersetup{pdftitle={Differentially Private Adaptive Neyman Allocation for Sequential Experiments},pdfauthor={Yaqi Zhou, Zihan Wang, Xinghao Qiao, Dong Li}}

\def\spacingset#1{\renewcommand{\baselinestretch}{#1}\small\normalsize}
\spacingset{1}
\renewcommand{\arraystretch}{1.3}

\newtheorem{definition}{Definition}
\newtheorem{theorem}{Theorem}
\newtheorem{corollary}{Corollary}
\newtheorem{lemma}{Lemma}

\newtheorem{proposition}{Proposition}
\newtheorem{remark}{Remark}
\newtheorem{example}{Example}

\newtheorem{assumption}{Assumption}

\newcommand{\argmin}{\ensuremath{\operatornamewithlimits{argmin}}}
\newcommand{\bxi}{\boldsymbol \xi}
\newcommand{\btheta}{\boldsymbol \theta}
\newcommand{\bbeta}{\boldsymbol \beta}
\newcommand{\bx}{{\mathbf x}}
\newcommand{\by}{{\mathbf y}}
\newcommand{\bv}{{\mathbf v}}
\newcommand{\bbb}{{\mathbf b}}
\newcommand{\bD}{{\bf D}}
\newcommand{\bA}{{\bf A}}
\newcommand{\bI}{{\bf I}}
\newcommand{\bS}{{\bf S}}
\newcommand{\bX}{{\bf X}}
\newcommand{\bU}{{\bf U}}
\newcommand{\bQ}{{\bf Q}}
\newcommand{\cA}{{\cal A}}
\newcommand{\cD}{{\cal D}}
\newcommand{\cE}{{\cal E}}
\newcommand{\cM}{{\cal M}}
\newcommand{\cG}{{\cal G}}
\newcommand{\cS}{{\cal S}}
\newcommand{\cR}{{\cal R}}
\newcommand{\cN}{{\cal N}}
\newcommand{\cF}{{\cal F}}
\newcommand{\eR}{\mathbb{R}}
\newcommand{\eE}{\mathbb{E}}
\newcommand{\eP}{\mathbb{P}}
\newcommand{\var}{\text{Var}}
\def\T{{ \mathrm{\scriptscriptstyle T} }}
\def\NV{{ \mathrm{\scriptscriptstyle Naive} }}

\begin{document}
{
\spacingset{1.25}
\title{\bf \LARGE Differentially Private Adaptive Neyman Allocation for Sequential Experiments\hspace{.2cm}\\}
\author[1]{Yaqi Zhou\thanks{These authors are co-first authors and contributed equally to this work.}}
\author[2]{Zihan Wang\protect\footnotemark[1]}
\author[3]{Xinghao Qiao}
\author[1]{Dong Li}
\affil[1]{\it Department of Statistics and Data Science, Tsinghua University, Beijing, China}
\affil[2]{\it Department of Information Systems, Business Statistics and Operations Management, Hong Kong University of Science and Technology, Kowloon, Hong Kong}
\affil[3]{\it Faculty of Business and Economics, The University of Hong Kong, Pokfulam, Hong Kong}
\setcounter{Maxaffil}{0}
\renewcommand\Affilfont{\itshape\small}
\date{\vspace{-5ex}}
\maketitle
}

\spacingset{1.5}
\begin{abstract}
Adaptive experimental designs can approach the oracle Neyman allocation by dynamically adjusting treatment probabilities based on past observations. However, such adaptivity may leak sensitive information about participants, raising privacy concerns that remain largely unexplored. In this paper, we initiate a systematic study of differentially private adaptive designs under the design-based potential outcomes framework. We develop a new regression-adjusted adaptive design that combines stochastic gradient descent with online ridge regression. Rather than directly perturbing individual records, we propose a novel privacy mechanism that adds calibrated noise to the stochastic gradients and incremental regression statistics used for adaptive updates. By leveraging parallel composition and post-processing properties of differential privacy, our design protects the entire allocation sequence under a fixed privacy budget, regardless of the experiment horizon. We establish finite-sample regret bounds that explicitly and respectively quantify the costs of privacy protection and design learning. We show that the resulting adaptive augmented inverse probability weighted estimator is asymptotically normal and attains the optimal Neyman variance. We also construct Wald-type confidence intervals with asymptotically valid coverage. Our results provide practical guidance on when to adopt adaptive designs over fixed designs and how to determine the experiment horizon to realize efficiency gains under privacy constraints. Simulations are conducted to showcase the superior performance of our proposed methods.
\end{abstract}

\bigskip

\newpage
\spacingset{1.5}
\setlength{\abovedisplayskip}{0.2\baselineskip}
\setlength{\belowdisplayskip}{0.2\baselineskip}
\setlength{\abovedisplayshortskip}{0.2\baselineskip}
\setlength{\belowdisplayshortskip}{0.2\baselineskip}

\section{Introduction}
\label{sec:intro}

Randomized experiments are widely regarded as the gold standard for evaluating treatment effects \citep{imbens2015causal}. However, conventional randomized controlled trials (RCTs) typically employ a fixed 50/50 treatment allocation throughout the experiment. This can lead to suboptimal utilization of data when outcome second moments differ across treatment arms, which is common in practice \citep[see,][]{duflo2007using}. In such settings, the optimal allocation, known as Neyman allocation \citep{neyman1992two}, assigns individuals to treatment groups proportionally to their respective standard deviations. A major challenge is that these second moments are unknown in practice, rendering the oracle Neyman allocation infeasible.

Adaptive experimental designs, also known as adaptive Neyman allocation \citep[ANA,][]{zhao2026adaptive}, address this problem by using information accumulated during the experiment to estimate the unknown second moments and guide subsequent treatment assignments, with the objective of approaching the optimal allocation \citep{hu2006theory,cai2024performance}.
Such designs are particularly relevant when participants arrive sequentially, as in online A/B testing \citep{zhao2025pigeonhole,joo2026getting}, platform operations \citep{bojinov2023design,holtz2025reducing,chen2026efficient}, digital marketing \citep{schwartz2017customer,ye2025lola}, and clinical trials \citep{bertsimas2019covariate}.
See \cite{zhao2024experimental} for a comprehensive review.

\begin{figure}[ht]
\centering
\includegraphics[width=1\textwidth]{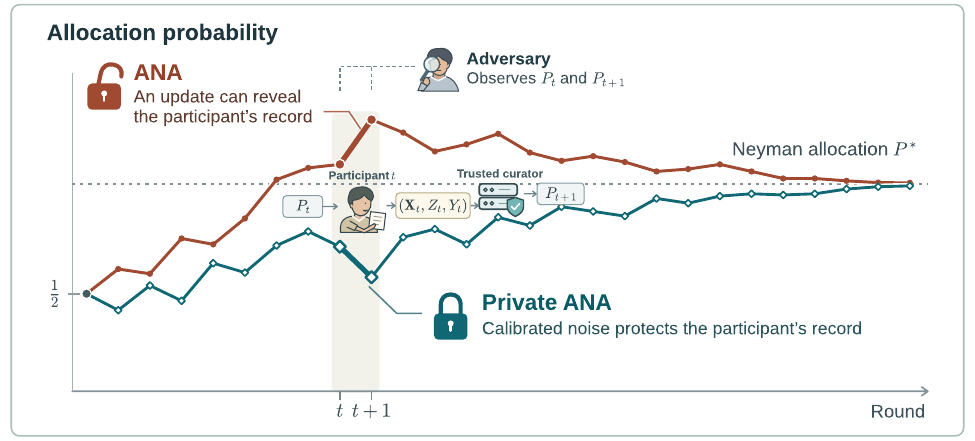}
\caption{Privacy leakage and protection in adaptive experimental designs. Under ANA, an adversary may infer sensitive information about the participant $t$’s record from released $P_t$ and $P_{t+1}$, whereas private ANA adds calibrated noise to protect privacy while learning the same oracle allocation.}
\label{fig:introduction}
\end{figure}

Despite these advances, the privacy implications in adaptive designs remain largely unexplored. Fully adaptive designs update allocation probabilities upon observing each individual record, allowing for faster learning of the oracle Neyman allocation than two-stage designs.
However, such per-round updates also raise privacy concerns, since each released allocation depends on data from previous participants. An adversary may actively participate in the experiment and infer sensitive information about previous participants from sequentially released allocation probabilities.
Figure~\ref{fig:introduction} illustrates how such risks arise and how they can be mitigated,
while Example~\ref{ex:privacy-leakage} in Section~\ref{subsec:adaptiveandprivacy} provides a concrete illustration of the underlying privacy leakage mechanism.
See also \citet{chen2022privacy,zhao2025private,li2026beyond,chen2026algorithmic,ma2026locally} for related discussions of privacy risks in sequential decision-making.

Existing literature on differentially private causal inference \citep{niu2022private,ohnishi2025locally,schroder2025differentially} has primarily focused on privatizing treatment effect estimators rather than leveraging adaptive allocation to improve efficiency under privacy constraints. The sequential nature of adaptive experimentation presents a further challenge, as a longer experiment horizon entails more allocation updates and potentially greater cumulative privacy loss. This motivates a fundamental experimental design question:

{\leftskip=3em \rightskip=3em
\noindent\itshape
\itshape
How can experimenters harness the efficiency gains of adaptive experimentation while providing rigorous privacy guarantees that do not deteriorate as the experiment horizon grows?
\par}

\begin{figure}[ht]
\centering
\includegraphics[width=1\textwidth]{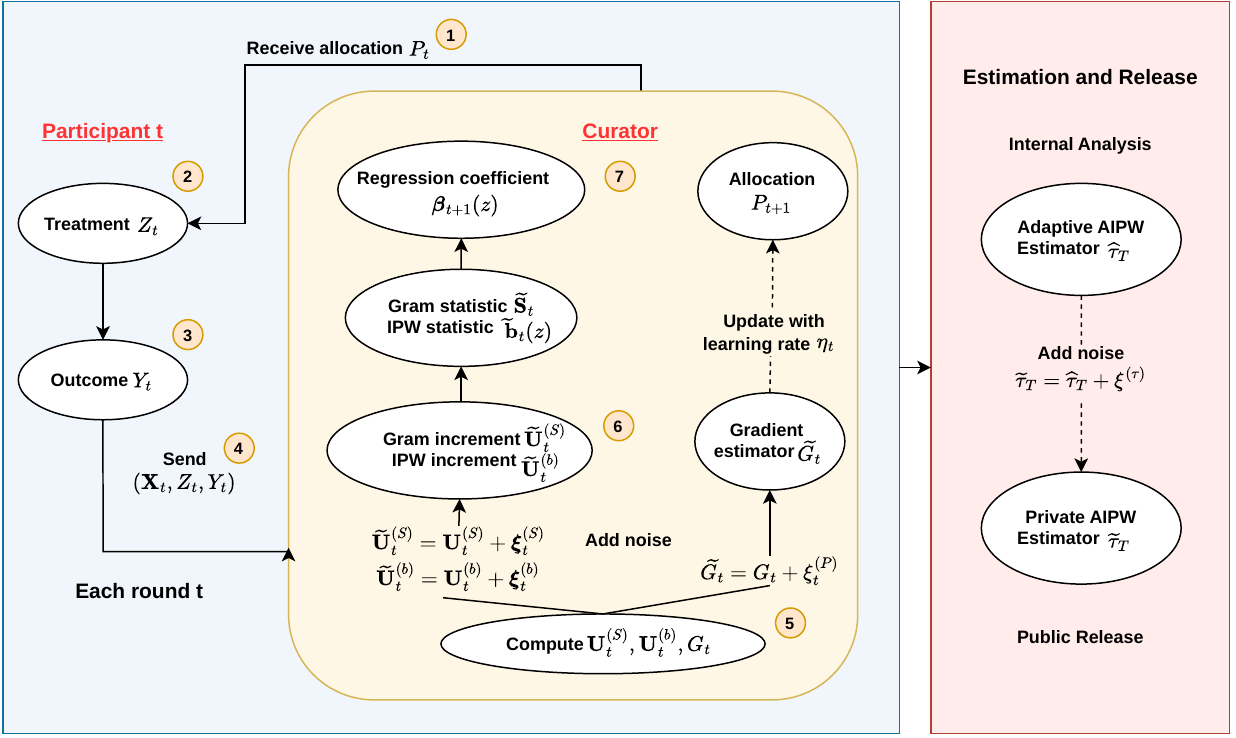}
\caption{Pipeline of the proposed regression-adjusted DP-ANA design.}
\label{fig:pipeline_new}
\end{figure}

To address this fundamental question, we propose a novel differentially private adaptive Neyman allocation (DP-ANA) within the design-based causal inference framework (i.e., potential outcomes and covariates are fixed). We develop DP-ANA both with and without regression adjustment, depending on the availability of pre-treatment covariates. Our key idea is to privatize the intermediate statistics used for adaptive design updates rather than raw individual records.
Our proposed design protects the entire allocation sequence under a fixed privacy budget, regardless of the experiment horizon. If the average treatment effect (ATE) estimate is also intended for public release, an additional noise can be added to ensure its privacy protection. Our DP-ANA can achieve asymptotic variance optimality without requiring a relaxation of privacy guarantees.
Figure~\ref{fig:pipeline_new} provides an overview of our method.

\subsection{Motivating applications}
\label{subsec:application}
In this section, we discuss two applications of adaptive experimentation in which sensitive information about earlier participants may be disclosed.

\textbf{Consumer finance}.
Financial institutions conducting experiments with customer data may share allocation probabilities with staff responsible for implementing the experiment, even when those staff are not authorized to access the underlying financial records. For example, banks use randomized experiments to evaluate how disclosures and warning messages affect indebtedness and default \citep{seira2017information}. Consider a bank that adaptively allocates customers between a repayment warning and standard communication using repayment outcomes from earlier customers. A campaign operations team implementing the randomization would receive the current allocation probabilities and customer identifiers, while individual repayment records remain confidential. If each update incorporates one customer's repayment outcome, a campaign employee could use the assignment logs to link a change in probability to that customer. This change may reveal information about the customer's repayment amount. Thus, sharing information needed to administer the experiment may inadvertently disclose confidential records across internal data access boundaries.

\textbf{Digital health}.
Healthcare providers can use digital interventions to support patients during treatment and evaluate their effectiveness through randomized experiments. For example, \citet{boutilier2022improving} used data from a randomized trial of tuberculosis treatment support to study the effect of peer outreach on next-day treatment verification. Consider an adaptive experiment that compares standard reminders with reminders supplemented by peer outreach. A healthcare provider could use patients' verification outcomes to update the allocation probabilities and send these probabilities to an external platform responsible for randomizing subsequent patients. The platform receives the information needed to implement the assignments, while the provider retains the confidential verification records.
Suppose that an update incorporates a single patient's outcome and that the platform can identify that patient from the trial's processing order. The platform may then infer whether the patient completed the verification, thereby learning sensitive treatment information.

The privacy risks illustrated above are not limited to adversaries with direct access to allocation probabilities. Even without such access, a group of external adversaries may repeatedly participate in the experiment and use the observed treatment assignments to infer the underlying allocation probabilities. This creates a design problem on how to adapt the allocation to improve estimation efficiency while protecting privacy.

\subsection{Main contributions}

This paper pioneers a systematic study of differentially private adaptive Neyman allocation for sequential experiments. We summarize our three main contributions below and discuss the practical implications of our method and theory in detail in Section~\ref{subsec:implication}.

\begin{itemize}
    \item \textbf{Methodological innovation}. We develop a novel methodological framework for differentially private adaptive designs with and without regression adjustment. Our key insight is to formulate the variance minimization as an online learning problem where each update requires only the current individual record and previously privatized statistics. For the regression-adjusted design, we address joint non-convexity challenge through an exact decomposition of the Neyman regret, leading to an algorithm that integrates stochastic gradient descent with online ridge regression.
   We further propose calibrated perturbations to the stochastic gradients for allocation learning and, when pre-treatment covariates are available, the incremental regression statistics for outcome prediction. This construction preserves the conditional unbiasedness of the stochastic gradient estimator (see Implication~(M3) in Section~\ref{subsec:implication}). By restricting direct access to each individual record to its arrival round, our mechanism leverages parallel composition and post-processing to ensure differential privacy for the entire allocation sequence under a fixed privacy budget, regardless of the experiment horizon (see Implication~(M2)).

    \item \textbf{Theoretical guarantees}. We establish a comprehensive theory characterizing the statistical efficiency of our proposed designs under privacy constraints. Our finite-sample regret bounds explicitly and respectively quantify the costs of design learning and privacy protection. These bounds also guide the choice of tuning parameters, as discussed in Implication~(T1). Under fixed privacy budgets, DP-ANA achieves near-logarithmic regret without covariates and near-$\sqrt{T}$ regret under regression adjustment, retaining the same orders as their non-private counterparts. Building on this foundation, we establish that privacy protection does not compromise asymptotic variance optimality, even when the final ATE estimator is publicly released (see Implication (T2)). Moreover, we show the consistency of the private outcome prediction and allocation probabilities, establish the asymptotic normality of the adaptive augmented inverse probability weighted (AIPW) estimator, and develop asymptotically valid inference procedures.

    \item \textbf{Managerial insights}. Our methodological and theoretical developments provide practical guidance for conducting efficient experiments under privacy constraints. By relating the potential efficiency gains from adaptive experimentation to the costs of design learning and privacy protection, we establish a quantitative criterion for determining when adaptive allocation is preferable to conventional RCTs under a prescribed privacy budget. When the experiment horizon is flexible, this criterion further informs sample size determination to ensure clear efficiency gains from adaptive experimentation. See Implications~(T3) and~(T4) in Section~\ref{subsec:implication} for detailed discussions.
\end{itemize}

\subsection{Related work}
Our work is related to the literature on adaptive experimental design and differential privacy.

\noindent\textbf{Adaptive designs for efficient treatment effect estimation}.
The existing literature on adaptive designs can be broadly divided into two lines of work. The first line focuses on adaptive designs under the superpopulation framework, where potential outcomes are treated as random draws from an underlying distribution. Studies along this line develop adaptive designs for efficient ATE estimation \citep{hahn2011adaptive,cook2024semiparametric} and establish finite-sample regret bounds \citep{neopane2025logarithmic,neopane2025optimistic}.
Other studies extend adaptive designs to incorporate fairness \citep{wei2023fair}, learn treatment effect heterogeneity \citep{wei2025adaptive}, balance participant welfare and statistical power \citep{simchi2025multi}, address treatment noncompliance \citep{oprescu2025efficient}, account for revenue and tail risk \citep{simchi2026pricing}, leverage surrogate outcomes \citep{zhang2026online}, and accommodate delayed outcomes \citep{ma2026covariate}. Beyond adaptive allocation, auxiliary information has also been exploited to estimate long-term effects from short-term experiments \citep{huang2026estimating} and to improve efficiency through joint optimization of sampling and measurement \citep{ao2026utilizing}. The second line focuses on adaptive designs under the design-based framework, where potential outcomes are fixed and randomness arises solely from treatment assignment. \citet{dai2023clip,noarov2025clipsc} formulate adaptive Neyman allocation for IPW estimators as an online convex optimization problem, linking Neyman regret to estimation efficiency. \citet{chen2026sigmoid} extend this approach to adaptive AIPW estimators by treating allocation probabilities and regression predictions as joint design components. Building on the second line of work, we develop differentially private adaptive designs for finite-population ATE estimation and establish theoretical guarantees for their statistical efficiency under privacy constraints.

\noindent\textbf{Differential privacy in  decision-making and causal inference}.
Building on the foundations of differential privacy \citep{dwork2014algorithmic,dong2021gaussian}, a growing literature studies privacy protection in operational and sequential decision-making problems, including dynamic pricing \citep{chen2023differential,zhao2026contextual}, inventory decisions \citep{zhao2025private,chen2026algorithmic,chang2026feature}, personalized recommendations \citep{fu2026privacy}, mechanism design \citep{selvi2026differential}, and contextual bandits \citep{shariff2018differentially,han2026online,ma2026locally}. In causal inference, existing studies develop private estimators for ATE \citep{ohnishi2025locally} and conditional average treatment effect (CATE) \citep{niu2022private,schroder2025differentially}. More closely related to our work, \citet{li2024privacy,li2026beyond} study privacy-preserving adaptive experiments that balance participant welfare and the accuracy of CATE estimation. Our work instead focuses on achieving the statistical efficiency of adaptive Neyman allocation under a fixed privacy budget that protects the entire sequence of publicly released allocation probabilities.

\subsection{Outline and notation}
{\it Outline of the paper}. Section \ref{sec:warmup} introduces the privacy risks of adaptive allocation and develops the DP-ANA design without covariates as a warm-up, together with its theoretical guarantees and practical implications. Building on this foundation, Section \ref{sec:reg-adjusted} further incorporates covariate information and develops the regression-adjusted DP-ANA design.
Section~\ref{sec:4} establishes finite-sample regret bounds for the regression-adjusted design under privacy constraints and develops its asymptotic theory, including asymptotically valid inference. Section \ref{sec:simulation} demonstrates the efficiency gains of our proposed methods through simulations. Section \ref{sec:conclusion} discusses future directions. All technical proofs are relegated to the supplementary material.

\textit{Notation}. $\eR^d$ denotes the $d$-dimensional Euclidean space. For a positive integer $m$, write $[m]=\{1,...,m\}$, and let $\bI_m$ denote the $m\times m$ identity matrix. For any $a,b\in\eR$, $a\vee b = \max(a,b)$ and $a\wedge b = \min(a,b)$. For a vector $\bx = (x_1,...,x_d)$, denote its $\ell_1$- and Euclidean norms by $\|\bx\|_1 = \sum_{i=1}^d |x_i|$ and $\|\bx\|_2 =\sqrt{\sum_{i=1}^d x_i^2}$, respectively. For a symmetric matrix $\bA$, let $\lambda_{\min}(\bA)$ denote its smallest eigenvalue.
For $s>0$, $\operatorname{Lap}(s)$ denotes the Laplace distribution with mean $0$ and scale $s$.
For two positive sequences $\{a_n\}$ and $\{b_n\}$, we write: (i) $a_n = O(b_n)$ or $b_n = \Omega(a_n)$ if there exists a positive constant $c$ such that $a_n/b_n \leq c$; (ii) $a_n = o(b_n)$ or $a_n \ll b_n$ or $b_n \gg a_n$ if $a_n/b_n \to 0$;
(iii) $a_n = \Theta(b_n)$ or $a_n \asymp b_n$ if $a_n = O(b_n)$ and $a_n = \Omega(b_n)$ hold simultaneously; (iv) $a_n = \widetilde{O}(b_n)$ if $a_n = O(b_n \log^k b_n)$ for some $k>0$; (v) $a_n = \widetilde{\Omega}(b_n)$ if $a_n = \Omega(b_n \log^{k} b_n)$ for some $k\in\eR$.

\section{DP-ANA without covariates: A warm-up}
\label{sec:warmup}

In this section, we introduce DP-ANA in the setting without covariates as a warm-up to illustrate the key ideas of our framework. Section~\ref{subsec:adaptiveandprivacy} examines the privacy risks of adaptive allocation and introduces the fundamental concepts and properties of differential privacy. We then develop our DP-ANA design and establish its theoretical guarantees in Sections~\ref{subsec:fullyadaptive}--\ref{subsec:pure}. Section~\ref{subsec:naive-comparison} compares DP-ANA with a naive design that directly privatizes individual records. Section~\ref{subsec:implication} discusses the practical implications of our method and theory. Specifically, we provide guidance for experimenters (e.g., companies conducting A/B tests) on how to conduct efficient experiments under privacy constraints and when to adopt adaptive allocation.
\subsection{The oracle problem}
\label{subsec:designobjectives}

Consider a finite population of $T$ participants arriving sequentially, each with fixed potential outcomes $(y_t(0),y_t(1))$ for $t\in[T]$. The finite-population ATE is then defined as $\tau:=T^{-1}\sum_{t=1}^T\{y_t(1)-y_t(0)\}.$
For each $t$, let $Z_t\in\{0,1\}$ denote the assigned treatment and let $Y_t=y_t(1)Z_t+y_t(0)(1-Z_t)$ denote the observed outcome. Let $\cF_{t-1} = \sigma(\{Z_s,Y_s\}_{s\in [t-1]})$ denote the $\sigma$-field generated by past treatment assignments and observed outcomes, and define $P_t = \eP(Z_t=1|\cF_{t-1})$ as an $\cF_{t-1}$-measurable allocation probability in $(0,1)$.
After observing $T$ participants, the (adaptive) inverse probability weighted (IPW) estimator is given by
\begin{equation}
    \label{eq:IPW}
    \widehat{\tau}_T=\frac{1}{T}\sum_{t=1}^T\Big\{\frac{Y_tZ_t}{P_t}-\frac{Y_t(1-Z_t)}{1-P_t}\Big\},
\end{equation}
which is unbiased for any (adaptive) allocation sequence $\{P_t\}_{t=1}^{T}$ \citep[see,][]{dai2023clip}.

To introduce the design objective, we first consider a Bernoulli design in which each participant is assigned to treatment with a fixed probability $P_t\equiv P$ for all $t\in[T]$. Let $V(P):=\var(\widehat{\tau}_T)$ denote the variance of the IPW estimator $\widehat{\tau}_T$ defined in \eqref{eq:IPW}. Then, we have
$$
T \cdot V(P) = S(1)^2\Big(\frac{1}{P} - 1\Big)+ S(0)^2\Big(\frac{1}{1-P} - 1\Big) + 2\rho S(1)S(0),
$$
where $S(1)^2 = T^{-1}\sum_{t=1}^T y_t(1)^2$ and $S(0)^2 = T^{-1}\sum_{t=1}^T y_t(0)^2$ denote the finite population second moments and $\rho = \big(T^{-1}\sum_{t=1}^T y_t(1) y_t(0)\big)/\big(S(1)S(0)\big)$ denotes the uncentered correlation between the potential outcomes. Minimizing $T\cdot V(P)$ over $P\in(0,1)$ yields the (oracle) Neyman allocation:
\begin{equation*}
P^* :=\argmin_{P\in(0,1)}T\cdot V(P)= \Big(1+\frac{S(0)}{S(1)}\Big)^{-1}.
\end{equation*}
The corresponding optimal Neyman variance $V_T^*$ satisfies
\begin{equation}\label{eq:vn}
    \varsigma_*^2:=T\cdot V_T^*=2(1+\rho)S(1)S(0).
\end{equation}
For notational simplicity, we suppress the dependence of $\tau$, $S(z)$, $\rho$, $P^*$, and $\varsigma_*^2$ on $T$ throughout.

For an adaptive design in which $P_t$ is $\cF_{t-1}$-measurable, the variance of the adaptive IPW
estimator $\widehat{\tau}_T$ is given by
(Proposition 2.2 of \citealp{dai2023clip}):
\begin{equation}
\label{eq:var_adaptive}
\begin{aligned}
T \cdot \var(\widehat{\tau}_T) = \frac{1}{T} \sum_{t=1}^T \Big\{y_t(1)^2\eE\Big(\frac{1}{P_t}\Big)+y_t(0)^2\eE\Big(\frac{1}{1-P_t}\Big)\Big\}-\frac{1}{T} \sum_{t=1}^T \tau_t^2,
\end{aligned}
\end{equation}
where $\tau_t= y_t(1)-y_t(0)$ denotes the individual treatment effect. The objective of adaptive Neyman allocation \citep[ANA,][]{zhao2026adaptive} is to sequentially adjust the assignment probabilities so that the resulting estimator variance approaches the Neyman variance $V_T^*$. To facilitate the analysis of the variance gap between an adaptive design and the Neyman allocation, we introduce the notion of Neyman regret \citep{dai2023clip,noarov2025clipsc}:
\begin{equation}\label{eq:neymanregret}
    \cR_T = \sum_{t=1}^T f_t(P_t)-\underset{p\in(0,1)}{\min}\sum_{t=1}^Tf_t(p),
\end{equation}
where $f_t(p):= y_t(1)^2/p + y_t(0)^2/(1-p)$ is defined as the loss function.
In general, the Neyman regret can be negative. Following \cite{dai2023clip,noarov2025clipsc}, we assume that the expected regret is asymptotically nonnegative for all adaptive designs considered in this paper.

\begin{assumption}
    \label{ass:RT}
    Given the adaptive allocation sequence $\{P_t\}_{t=1}^{T}$, $\lim\inf_{T\to\infty} \eE(\cR_T)/T\ge 0$.
\end{assumption}

Combining \eqref{eq:vn}--\eqref{eq:neymanregret}, it follows that
$T\cdot\var(\widehat{\tau}_T) =\varsigma_*^2+\eE(\cR_T)/T.
$
Therefore, minimizing the variance is equivalent to minimizing the expected Neyman regret. Moreover, under Assumption~\ref{ass:RT}, if $\eE(\cR_T)=o(T)$, then $T\cdot\var(\widehat{\tau}_T)\to \varsigma_*^2$ as $T\to\infty$, implying that any adaptive design achieving sublinear regret is asymptotically optimal in variance.

\subsection{Privacy considerations of adaptive designs}
\label{subsec:adaptiveandprivacy}

To minimize the cumulative loss $\sum_{t=1}^T f_t(P_t)$ in the regret defined in \eqref{eq:neymanregret}, existing adaptive designs \citep{dai2023clip,noarov2025clipsc} employ an online stochastic projected gradient descent principle. At each round $t$, a new allocation $P_t$ is chosen by updating the previous allocation $P_{t-1}$ in the negative (estimated) gradient direction of the previous loss $f_{t-1}(P_{t-1})$, and then projecting to an interval that continuously grows over the rounds. Specifically, it follows that $P_t = \{h_t^{-1}\vee(P_{t-1}-\eta_{t-1}G_{t-1})\}\wedge(1-h_t^{-1})$, where $\eta_t$ is a predetermined learning rate, $h_t\in[2,\infty)$ is a non-decreasing truncation parameter with $h_t\to \infty$ as $t\to \infty$, and $G_t:=Y_t^2\{-Z_t/P_t^3+(1-Z_t)/(1-P_t)^3\}$ is a conditionally unbiased estimator of the gradient $f'_t(P_t)$ given $\cF_{t-1}$, i.e., $\eE(G_t|\cF_{t-1})=f_t'(P_t)$. Hereafter, this adaptive design is referred to as ANA without covariates.

However, since the stochastic gradient $G_t$ is computed from $(Z_t,Y_t)$, observing successive allocation probabilities can reveal information about the individual record, as the following example illustrates.
\begin{example}[Information leakage through adaptive allocation probabilities]\label{ex:privacy-leakage}
Suppose that the learning rate $\eta_t>0$ is publicly known and that the projection in the update from $P_t$ to $P_{t+1}$ is inactive. Then observing $P_t$ and $P_{t+1}$ determines the gradient exactly:
\[
\frac{P_t-P_{t+1}}{\eta_t}=G_t=Y_t^2\Big\{-\frac{Z_t}{P_t^3}+\frac{1-Z_t}{(1-P_t)^3}\Big\}.
\]
When $Y_t\ne 0$, a negative $G_t$ reveals $Z_t=1$ and $|Y_t|=\sqrt{-G_tP_t^3}$, whereas a positive $G_t$ reveals $Z_t=0$ and $|Y_t|=\sqrt{G_t(1-P_t)^3}$. Thus, two consecutive released allocation probabilities can reveal a participant's treatment assignment and outcome magnitude, even when neither is directly disclosed.

\end{example}

Example~\ref{ex:privacy-leakage} motivates a privacy guarantee for the allocation sequence. We review the basic concepts of differential privacy (DP), which limits how much the distribution of a mechanism's output can change when one individual record is replaced \citep{dwork2014algorithmic}. In this paper, we work in the central differential privacy (CDP) model defined as follows. Specifically, in the setting without covariates, the private record of participant $t$ is $(Z_t,Y_t)$, and two datasets are neighboring if they differ in one such record.%

\begin{definition}\label{def:pureDP}
    A randomized algorithm $M$ satisfies $\varepsilon$-differential privacy ($\varepsilon$-DP) if for all datasets $\cD$ and $\cD'$ differing on at most one element, and all $\cS\subseteq Range(M)$, $\eP(M(\cD)\in \cS)\leq \exp(\varepsilon) \cdot {\eP(M(\cD')\in \cS)}.$
\end{definition}

In Definition~\ref{def:pureDP}, the parameter $\varepsilon$ is referred to as the privacy budget, with a smaller value corresponding to stronger privacy protection. We next introduce three important properties of DP: sequential composition, parallel composition, and invariance to post-processing.
\begin{enumerate}
    \item {\bf Sequential composition}. If $M_1$ and $M_2$ operate on the same dataset and satisfy $\varepsilon_1$-DP and $\varepsilon_2$-DP, respectively, then the joint mechanism $(M_1, M_2)$ satisfies $(\varepsilon_1+\varepsilon_2)$-DP \citep{dwork2014algorithmic}.

    \item {\bf Parallel composition}. If $M_1$ and $M_2$ operate on disjoint subsets of the data and satisfy $\varepsilon_1$-DP and $\varepsilon_2$-DP, respectively, then the joint mechanism $(M_1, M_2)$ satisfies $(\varepsilon_1\vee\varepsilon_2)$-DP \citep{mcsherry2009privacy}.

    \item {\bf Invariance to post-processing}. For any $\varepsilon$-DP mechanism $M$ with range $ \cM $, and any function $ g : \cM \rightarrow \cG $, then the composed mechanism $ g \circ M $ also satisfies $ \varepsilon $-DP \citep{dwork2014algorithmic}. Thus, when the allocation sequence is computed solely from the privatized intermediate statistics, it inherits their joint privacy guarantee by post-processing.
\end{enumerate}

In the CDP model, a trusted curator has access to the raw records and applies the privacy mechanism before release. For a query $g\colon\cD\to\eR^d$, we use the Laplace mechanism $M_{\text{Lap}}(\cD, g, \varepsilon) = g(\cD) + (L_1, L_2, \dots, L_d),$ where the $L_i$ are i.i.d. drawn from $\text{Lap}(\Delta_g / \varepsilon)$. Here $\Delta_g$ denotes the $\ell_1$-sensitivity of $g$, defined as $\Delta_g = \max_{\cD,\cD'}\|g(\cD)-g(\cD')\|_1$ with $\cD$ and $\cD'$ as in Definition~\ref{def:pureDP}. The Laplace mechanism satisfies $\varepsilon$-DP \citep{dwork2014algorithmic}.

\subsection{DP-ANA design}

\label{subsec:fullyadaptive}

Given the privacy risks discussed in Section~\ref{subsec:adaptiveandprivacy}, we now develop a novel differentially private adaptive design.
Consider a setting with a curator (or an experimenter) who sequentially releases the allocation probabilities, and participants who arrive over time and send outcomes to the curator. At each round, the curator adds calibrated noise into the gradient estimator $G_t$ to obtain the perturbed $\widetilde{G}_t$, which is the key statistic used to update $P_{t+1}$. By perturbing $G_t$, the curator privatizes the allocation sequence. Moreover, since $G_t$ is a conditionally unbiased estimator of the gradient, the perturbed $\widetilde{G}_t$ remains unbiased, thereby preserving the statistical validity of the procedure. For DP-ANA, $\cF_t$ also includes the privacy perturbations generated up to round $t$.
Initialize $P_1=0.5$. At each round $t$, the adaptive experiment proceeds as follows.

\begin{enumerate}[\bfseries Step 1.]
    \item Upon receiving $P_t$, the participant randomly assigns treatment $Z_t\sim\operatorname{Bernoulli}(P_t)$, observes the outcome $Y_t=y_t(Z_t)$, and then returns the pair $(Z_t, Y_t)$ to the curator.

    \item After receiving $(Z_t, Y_t)$, the curator computes the stochastic gradient:
    \begin{equation}\label{eq:gt}
        G_t = Y_t^2 \Big\{-\frac{Z_t}{P_t^3} + \frac{1-Z_t}{(1-P_t)^3}\Big\}.
    \end{equation}
    \item The curator adds independent noise to obtain $\widetilde{G}_t = G_t + \xi_t^{(G)}$ with $\xi_t^{(G)} \sim \operatorname{Lap}(\Delta_{G_t}/\varepsilon_{G_t})$, where $\Delta_{G_t}$ denotes the $\ell_1$-sensitivity of $G_t$ and $\varepsilon_{G_t}$ denotes the per-round privacy budget.
    \item Using the perturbed stochastic gradient $\widetilde{G}_t$, the curator updates the allocation probability for the next round as%
    \begin{equation}
        \label{eq:P_update}
        P_{t+1} = \Big\{\frac{1}{h_{t+1}} \vee (P_{t} - \eta_{t} \widetilde{G}_{t})\Big\} \wedge \Big(1-\frac{1}{h_{t+1}}\Big) .
    \end{equation}
    Here $\eta_t$ is a predetermined learning rate and $h_t\geq 2$ is a non-decreasing truncation parameter. The curator then sends $P_{t+1}$ to the next participant.
\end{enumerate}

In {\bf Step 4}, we apply a clipping procedure \citep{dai2023clip,cook2024semiparametric,neopane2025logarithmic} to prevent $P_t$ from getting arbitrarily close to 0 or 1 at early rounds. Specifically, $P_t$ is projected onto an interval that initially collapses to the treatment allocation 1/2 and then grows in width as $t$ increases, allowing for increased exploitation at later rounds.
After $T$ rounds, the curator releases the privacy-preserving allocation $P_{T+1}$ and estimates the ATE using the adaptive IPW estimator $\widehat{\tau}_T$ defined in \eqref{eq:IPW}.

\begin{remark}[Comparison with existing gradient perturbations]
    Gradient perturbation has been studied in differentially private risk minimization \citep[e.g.,][]{song2013stochastic,zhao2025private}, where the main objective is to approximate the minimizer of a given risk function. Adaptive design, however, requires controlling the cumulative loss incurred by sequential allocations. We thus employ stochastic gradient perturbation for online Neyman regret minimization, with the goal of achieving efficient ATE estimation.
\end{remark}

Under a threat model where the final ATE estimate is used solely for internal analysis and kept perfectly hidden by a trusted curator, while only the intermediate allocations are publicly released, $\widehat{\tau}_T$ may be used directly for statistical inference. If the goal is to release a privatized estimator, the curator further adds independent Laplace noise to obtain $\widetilde{\tau}_T = \widehat{\tau}_T + \xi^{(\tau)}$ with $\xi^{(\tau)} \sim \operatorname{Lap}(\Delta_{\tau}/\varepsilon_{\tau})$, where $\Delta_{\tau}$ denotes the $\ell_1$-sensitivity of $\widehat{\tau}_T$ and $\varepsilon_{\tau}$ denotes the privacy budget for this final perturbation step. The curator then releases $\widetilde{\tau}_T$ as the final privacy-preserving ATE estimate. The overall pipeline and the detailed DP-ANA procedure are illustrated in Figure~\ref{fig:pipeline} and Algorithm~\ref{algor:fully}, respectively, of the supplementary material.

The privacy guarantees follow by accounting for adaptive allocation and the final IPW release. Conditional on the privatized gradients from previous rounds, each gradient perturbation accesses only the current record. Parallel composition therefore gives an $\varepsilon_G$-DP guarantee for the gradient sequence, where $\varepsilon_G=\max_{t\in[T]}\varepsilon_{G_t}$. The allocation sequence inherits this guarantee by post-processing. For any fixed sequence of privatized gradients, the final Laplace release is $\varepsilon_\tau$-DP. Sequential composition then gives $(\varepsilon_G+\varepsilon_\tau)$-DP for the joint release of the allocation sequence and $\widetilde{\tau}_T$.

\subsection{Theoretical properties of our design}
\label{subsec:pure}

To establish theoretical guarantees, we impose the same boundedness and non-degeneracy conditions on potential outcomes as in Assumption 3.1 of \cite{noarov2025clipsc}.
Similar conditions are commonly assumed in the adaptive designs literature \citep[e.g.,][]{dai2023clip,bojinov2023design}.

\begin{assumption}\label{ass:Y}
There exist positive constants $c_y$ and $C_y$ such that the fixed potential outcomes $\{(y_t(0), y_t(1))\}_{t\in[T]}$ satisfy that: (i) $\max_{t\in[T]} |y_t(0)|\vee|y_t(1)| \leq C_y$; (ii) $\min_{t\in[T]} \big(y_t(0)^2 + y_t(1)^2\big)^{1/2}\ge c_y$; (iii) $\min_{z \in \{0,1\}} \big(T^{-1} \sum_{t=1}^{T} y_t(z)^2\big)^{1/2}\ge c_y.$
\end{assumption}

To calibrate the perturbation magnitude under differential privacy in our designs, we derive the $\ell_1$-sensitivity of both the gradient estimator $G_t$ and the adaptive IPW estimator $\widehat{\tau}_T$, as defined in Section \ref{subsec:adaptiveandprivacy}.
In particular, the following Lemma~\ref{lem:L1sen} shows that when \(C_y\) is known, the sensitivity parameters in Algorithm~\ref{algor:fully} can be set to \(\Delta_{G_t}=2C_y^2h_t^3\) and \(\Delta_{\tau}=2C_yh_T/T\).

\begin{lemma}
    \label{lem:L1sen}
    (i) Suppose that Assumption~\ref{ass:Y} holds and $h_t$ is non-decreasing. Conditional on $\cF_{t-1}$, the $\ell_1$-sensitivity of $G_t$ satisfies $\Delta_{G_t} \leq 2C_y^2h_t^3$.\\
     (ii) Moreover, conditional on the privatized gradients generated before the release of $\widetilde{\tau}_T$, with $\{P_t\}_{t=1}^T$ fixed, the sensitivity of $\widehat{\tau}_T$ satisfies $\Delta_{\tau}\le2C_yh_T/T$.%
\end{lemma}

We now establish a finite-sample bound in Theorem \ref{thm:pureDP} below for the expected Neyman regret of the proposed DP-ANA design.

\begin{theorem}\label{thm:pureDP}
    Suppose that Assumption \ref{ass:Y} holds, $h_t$ is non-decreasing with $h_1=2$ and $h_t \to \infty$ as $t \to \infty$, and $\eta_t = C_{\eta}t^{-1}$ for a sufficiently large positive constant $C_{\eta}$. Let $\varepsilon_{G_t}\equiv\varepsilon_G$ for all $t\in[T]$.
    Then, we have
    \begin{equation*}
\begin{aligned}
    \eE(\cR_T)
    \le& \underbrace{\Big\{C_y^4C_\eta h_T^5(1+\log T)
    +\frac{t^*(t^*+1)}{4C_\eta}+2C_y^2h_{t^*}t^*\Big\}}_{\textstyle=:R_T^{\mathrm{learning}}~({\rm Allocation~learning~cost})}+\underbrace{\Big\{\frac{4C_y^4C_\eta h_T^6}{\varepsilon_G^2}
    (1+\log T)
    +\frac{2C_y^2t^*h_{t^*}^2}{\varepsilon_G}\Big\}}_{\textstyle=:R_T^{\mathrm{privacy}}~({\rm Privacy~protection~cost})}\\
    =& O\Big(h_T^5\log T
    +\frac{h_T^6\log T}{\varepsilon_G^2}\Big),
\end{aligned}
\end{equation*}
    where $t^*$ denotes the smallest integer such that $h_{t^*}\ge 1+C_y/c_y$.
    In particular, if $h_t \asymp \log \log t$ and $\varepsilon_G$ is a constant independent of $T$, then we have $\eE(\cR_T) =\widetilde{O}(\log T)$.
\end{theorem}

Theorem~\ref{thm:pureDP} establishes a near-logarithmic regret bound, where $R_T^{\mathrm{learning}}$ matches the order of regret for non-private ANA established in the literature \citep[e.g.,][]{noarov2025clipsc,neopane2025logarithmic,neopane2025optimistic}, whereas $R_T^{\mathrm{privacy}}$ accounts for the additional cost of gradient perturbation. If $\varepsilon_G$ is constant and $h_T=o\bigl((T/\log T)^{1/6}\bigr)$, the regret bound is sublinear. Consequently, under Assumption~\ref{ass:RT}, $T\cdot\var(\widehat{\tau}_T)$ asymptotically attains the normalized Neyman variance. The corresponding results for the publicly released estimator and allocation probability are given in Corollaries~\ref{cor:pureNeyvar}--\ref{cor:converge1} of the supplementary material. The choice of the learning rate $\eta_t=C_\eta t^{-1}$ is motivated by the strong convexity of $f_t$.

\subsection{Comparison with direct perturbation of individual records}
\label{subsec:naive-comparison}

For comparison, we consider a naive privacy-preserving adaptive design in which the treatment assignment $Z_t$ is privatized via the randomized response mechanism \citep{warner1965randomized,ohnishi2025locally}, yielding $\widetilde{Z}_t=1-Z_t$ with probability $q_t=1/(1+\exp(\varepsilon_{Z_t}))$ and $\widetilde{Z}_t=Z_t$ with probability $1-q_t$. The observed outcome $Y_t$ is privatized by adding independent Laplace noise to obtain $\widetilde{Y}_t = Y_t + \xi_t^{(Y)}$ with $\xi_t^{(Y)} \sim \operatorname{Lap}(\Delta_{Y_t}/\varepsilon_{Y_t}).$ We set $\Delta_{Y_t}=2C_y$, $\varepsilon_{Z_t}\equiv\varepsilon_Z=\varepsilon_G/2$, and $\varepsilon_{Y_t}\equiv\varepsilon_Y=\varepsilon_G/2$ for all $t\in[T]$. By sequential composition within each round and parallel composition across rounds  (see Section~\ref{subsec:adaptiveandprivacy}), the resulting allocation sequence satisfies $\varepsilon_G$-DP. The stochastic gradient estimator is constructed from the privatized data as
\[
\widetilde{G}_t^{\NV} = \widetilde{Y}_t^2 \bigg\{ -\frac{\widetilde{Z}_t}{P_t^3} + \frac{1-\widetilde{Z}_t}{(1-P_t)^3} \bigg\}.
\]
The allocation probability is then updated according to \eqref{eq:P_update}, with $\widetilde{G}_t$ replaced by $\widetilde{G}_t^{\NV}$. Table~\ref{tab:method-comparison} summarizes the
perturbed statistics and perturbation mechanisms
of DP-ANA and the naive design.
\begin{table}[!htbp]
\centering
\renewcommand{\arraystretch}{1.3}
\caption{Comparison of privacy perturbation mechanisms between the naive method and our proposed method.}
\label{tab:method-comparison}
\begin{tabular}{lll}
  \hline
  Design & Perturbed statistic & Perturbation mechanism \\
  \hline
  DP-ANA & Gradient estimator $G_t$ & Add noise from $\operatorname{Lap}(\Delta_{G_t}/\varepsilon_{G_t})$ \\
  \multirow{2}{*}{Naive} & Treatment $Z_t$ & Flip with probability $1/(1+\exp(\varepsilon_{Z_t}))$ \\
& Outcome $Y_t$ & Add noise from $\operatorname{Lap}(\Delta_{Y_t}/\varepsilon_{Y_t})$\\
\hline
\end{tabular}
\end{table}

The theoretical analysis of the naive design is provided in Section~\ref{supsubsec:naive-design} of the supplementary material. Unlike DP-ANA, the naive design generally yields a biased stochastic gradient estimator.
Theorem~\ref{supthm:naive} of the supplementary material yields a regret bound with an additional term of order $h_T^3T/\varepsilon_G^2$, which is $o(T)$ only if $\varepsilon_G\gg h_T^{3/2}$. In contrast, under $h_T=o((T/\log T)^{1/6})$, Theorem~\ref{thm:pureDP} establishes a sublinear regret bound for DP-ANA with any fixed $\varepsilon_G>0$.
Table~\ref{tab:regret-comparison} summarizes the regret bounds of different designs.

\begin{table}[ht]
\centering
\renewcommand{\arraystretch}{1.3}
\caption{Comparison of theoretical results between the naive method and our proposed method.}
\label{tab:regret-comparison}
\begin{tabular}{lll}
  \hline
  Design & Regret bound & $\varepsilon_G$ for sublinear regret \\
  \hline
  ANA & $O(h_T^5\log T)$ & \texttt{/}\\
  DP-ANA & $O(h_T^5\log T+h_T^6\log T/\varepsilon_G^2)$ & $\varepsilon_G \asymp$ 1\\
  Naive & $O(h_T^5\log T+h_T^6\log T(1+\varepsilon_G^{-4})/\{1+\exp({\varepsilon_G/2})\}+h_T^3T/\varepsilon_G^{2})$ & $\varepsilon_G \gg h_T^{3/2}$\\
  \hline
\end{tabular}
\end{table}

\subsection{Practical implications of our method and theory}
\label{subsec:implication}

\begin{figure}[!htbp]
\centering
\includegraphics[width=\textwidth]{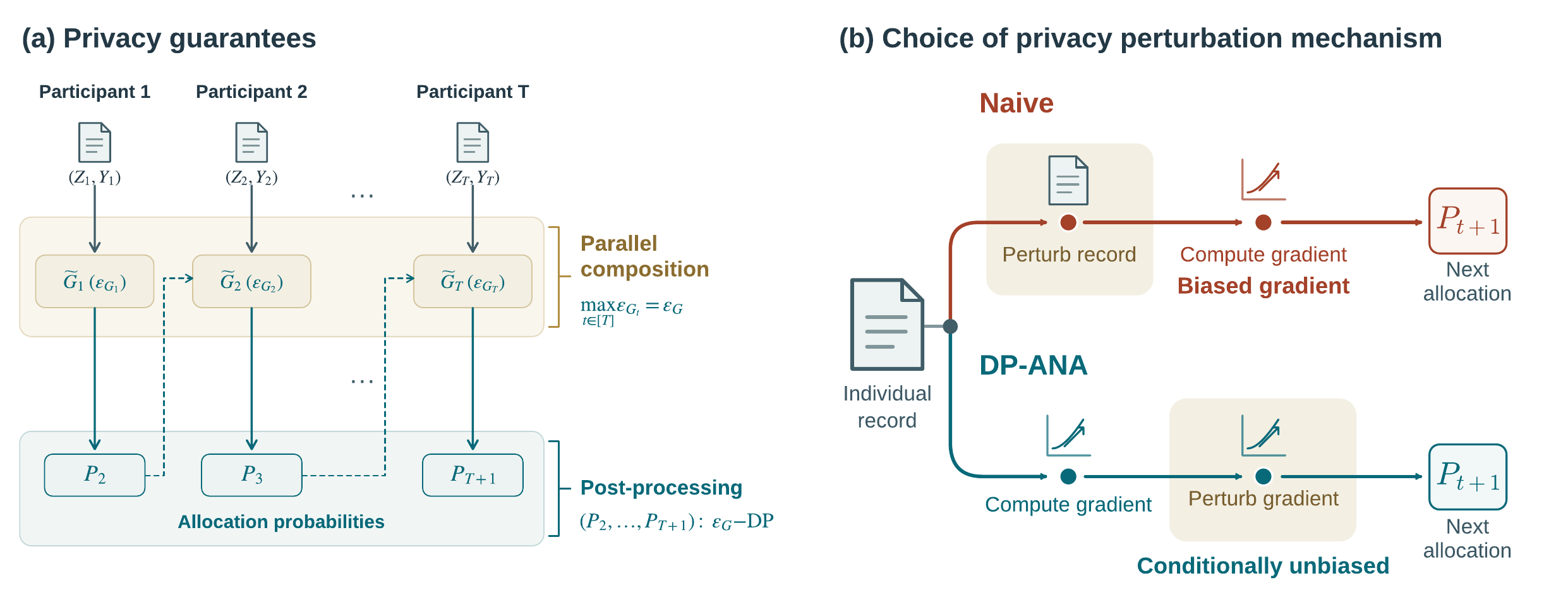}
\caption{Methodological implications of our DP-ANA.}
\label{fig:method_implications}
\end{figure}

We first discuss the practical implications of our DP-ANA design from a methodological perspective.
\begin{itemize}
\item[(M1)]\textbf{Privacy guarantees in practical experiments}.
In applications such as consumer finance and digital health discussed in Section~\ref{subsec:application}, adversaries may gain access to allocation probabilities through either public disclosure or active intrusion, even when individual records are kept confidential.
Existing privacy-preserving sequential decision-making methods \citep[e.g.,][]{shariff2018differentially,chen2022privacy,li2026beyond} often adopt anticipating or joint DP, which are particularly suitable for settings with private communication but provide weaker privacy guarantees than the standard DP considered in our method.

\item[(M2)]\textbf{Flexibility in experiment horizon and adaptation frequency}. By the parallel composition theorem, the overall privacy budget of our DP-ANA design is independent of the experiment horizon. Experimenters can therefore conduct larger-scale experiments or update allocation probabilities more frequently without increasing the overall privacy budget. See also Figure~\ref{fig:method_implications}(a) for illustration.

\item[(M3)]\textbf{Choice of perturbation mechanism}.
Perturbing individual records directly is a natural approach for privacy protection in practical applications \citep[e.g.,][]{ponte2026where}. However, using such privatized records in adaptive allocation can introduce bias, as illustrated in Section~\ref{subsec:naive-comparison}. Our method suggests that experimenters operating with a trusted curator should instead perturb the stochastic gradients used for allocation updates to preserve the efficiency gains from adaptive allocation. See also Figure~\ref{fig:method_implications}(b) for illustration.
\end{itemize}

We next discuss the theoretical implications.

\begin{figure}[!htbp]
\centering
\includegraphics[width=\textwidth]{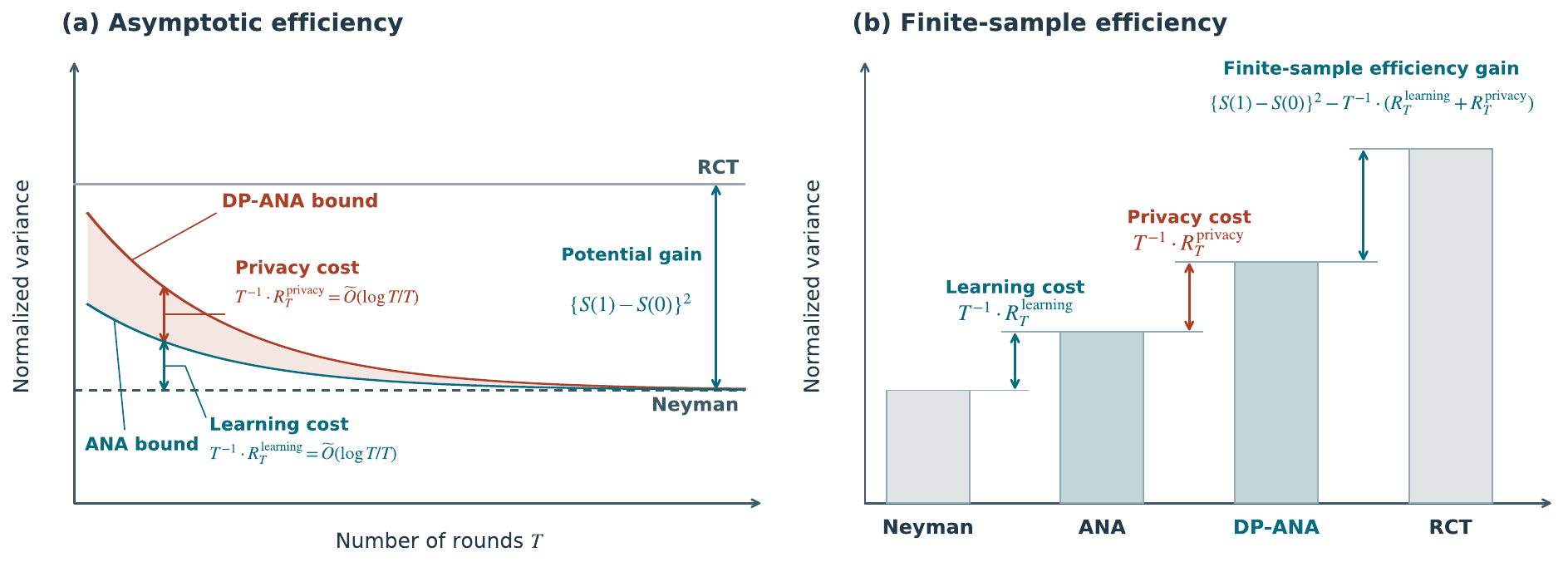}
\caption{Theoretical implications of our DP-ANA.}
\label{fig:theory_implications}
\end{figure}

\begin{itemize}
\item[(T1)]\textbf{Trade-offs in tuning parameter selection}. Lemma~\ref{lem:L1sen} and Theorem~\ref{thm:pureDP} highlight a trade-off between the convergence of allocation learning and the stability of allocation updates in the choice of $h_t$ and $\eta_t$. For a given experiment horizon and privacy budget, experimenters can use information from historical or pilot experiments to jointly select these tuning parameters, balancing the convergence of adaptation against the variability induced by privacy perturbations.

\item[(T2)]\textbf{Asymptotic efficiency under privacy constraints}. As established in Theorem~\ref{thm:pureDP} and Corollary~\ref{cor:pureNeyvar} of the supplementary material, privacy protection under our design neither compromises asymptotic variance optimality nor increases the order of the regret bound, given that $R_T^{\mathrm{learning}}=\widetilde{O}(\log T)$ and $R_T^{\mathrm{privacy}}=\widetilde{O}(\log T)$. This allows experimenters to achieve asymptotically optimal efficiency in large-scale experiments under fixed privacy budgets. See also Figure~\ref{fig:theory_implications}(a) for illustration.

\item[(T3)]\textbf{Practical guidance for design selection}. With limited experimental resources under privacy constraints, experimenters need to evaluate whether adopting an adaptive design can improve the realized efficiency relative to the conventional RCT, which is non-adaptive and incurs no privacy loss. The finite-sample regret bound in Theorem~\ref{thm:pureDP} provides a criterion for this decision by accounting for the costs of allocation learning and privacy protection. Note that the efficiency gain of Neyman allocation over RCT is given by $\{S(1)-S(0)\}^2$. Thus, DP-ANA achieves a lower variance than RCT for internal analysis whenever
\begin{equation}
\label{eq:eff_gain}
R_T^{\mathrm{learning}}+R_T^{\mathrm{privacy}}<T\cdot\{S(1)-S(0)\}^2.
\end{equation}%
As long as the outcome bounds $C_y$ and $c_y$ are known, the regret bound on the left-hand side of \eqref{eq:eff_gain} can be computed exactly, while the right-hand side can be estimated from historical or pilot experiments, or directly specified as an experimental target. Then, experimenters can evaluate the benefits of adaptive allocation and decide whether to adopt our DP-ANA rather than RCT.
See also Figure~\ref{fig:theory_implications}(b) for illustration.

\item[(T4)]\textbf{Experiment horizon selection for clear efficiency gains}. Experiment horizon determination is a key practical consideration, particularly in online A/B testing \citep{feit2019test,simester2025sample}. According to \eqref{eq:eff_gain}, our finite-sample regret bound provides a quantitative criterion for selecting an experiment horizon that ensures a clear efficiency gain over RCT under a fixed privacy budget.

\end{itemize}

Analogous discussions apply to the regression-adjusted DP-ANA design developed in Sections~\ref{sec:reg-adjusted}--\ref{sec:4}.

\section{Regression-adjusted adaptive Neyman allocation}
\label{sec:reg-adjusted}
This section extends the framework in Section~\ref{sec:warmup} to incorporate pre-treatment covariate information.

\subsection{The oracle problem}
\label{subsec:orcale_covariate}

For each participant $t\in[T]$, let $\bX_t\in\mathbb R^d$ denote the pre-treatment covariates and let $\bbeta_t(z)\in\mathbb R^d$ denote the regression coefficients for predicting $y_t(z)$, $z\in\{0,1\}$. A regression-adjusted adaptive design is specified by $\{(P_t,\bbeta_t(0),\bbeta_t(1))\}_{t=1}^T$, where $P_t\in(0,1)$ and $\bbeta_t(z)$ are $\cF_{t-1}$-measurable, with $\cF_{t-1}:=\sigma(\{\bX_s,Z_s,Y_s\}_{s\in[t-1]})$. Following \citet{chen2026sigmoid}, we define the linear-regression-adjusted adaptive augmented inverse probability weighted \citep[AIPW,][]{robins1994estimation} estimator as
\begin{equation}
\label{eq:AIPW}
\begin{aligned}
    \widehat{\tau}_T = \frac{1}{T} \sum_{t=1}^{T} \Big \{  \bX_t^{\T}\bbeta_t(1) - \bX_t^{\T}\bbeta_t(0) + \frac{(Y_t -\bX_t^{\T}\bbeta_t(1))Z_t}{P_t} - \frac{( Y_t - \bX_t^{\T}\bbeta_t(0))(1-Z_t)}{1 - P_t}  \Big\},
    \end{aligned}
\end{equation}
which is unbiased for any (adaptive) allocation sequence $\{P_t\}_{t=1}^T$ with variance
\begin{equation}\label{eq:var_adaptive_AIPW}
\begin{aligned}
T \cdot \var(\widehat{\tau}_T) = \eE \Big[
\frac{1}{T} \sum_{t=1}^{T}
\Big\{
(y_t(1) - \bX_t^{\T}\bbeta_t(1))\cdot \sqrt{\frac{1 - P_t}{P_t}} +
( y_t(0) - \bX_t^{\T}\bbeta_t(0) ) \cdot \sqrt{\frac{P_t}{1 - P_t}}
\Big\}^2 \Big].
\end{aligned}
\end{equation}
Consider a fixed design with allocation probability $P$ and regression coefficients $(\bbeta(0),\bbeta(1))$. By \citet{chen2026sigmoid}, a solution to the joint variance minimization problem is given by the oracle regression coefficients:
\begin{equation*}
     \bbeta^*(z) = \argmin_{\bbeta(z) \in \eR^d} \Big\{ \frac{1}{T} \sum_{t=1}^T \Big( y_t(z) - \bX_t^{\T}\bbeta(z) \Big)^2 \Big\}^{1/2},\quad z\in\{0,1\},
\end{equation*}
with the closed-form solution $\bbeta^*(z) =\big(\sum_{t=1}^T\bX_t\bX_t^{\T}\big)^{-1}\big(\sum_{t=1}^T\bX_ty_t(z)\big)$ if $\sum_{t=1}^T\bX_t\bX_t^{\T}$ is invertible, and the oracle allocation probability follows that
\begin{equation*}
    P^*= \Big(1 + \frac{\cE(0)}{\cE(1)}\Big)^{-1},
\end{equation*}
where $\cE^2(z) := {T}^{-1} \sum_{t=1}^T \big( y_t(z) - \bX_t^{\T}\bbeta^*(z) \big)^2 $ denotes the average of the squared residuals
evaluated at $\bbeta^*(z)$ over all $T$ participants. The corresponding Neyman variance $V_T^*$ satisfies
\begin{equation}\label{eq:varNeyman_AIPW}
    \varsigma_*^2:=T\cdot V_T^* =2(1+\varrho)\cE(0)\cE(1),
\end{equation}
where $\varrho = \cE(0)^{-1} \cE(1)^{-1}T^{-1} \sum_{t=1}^T \big( y_t(1) - \bX_t^{\T}\bbeta^*(1)\big) \big( y_t(0) - \bX_t^{\T}\bbeta^*(0) \big)$ denotes the uncentered residual correlation. For notational simplicity, we suppress the dependence of $\bbeta^*(z)$, $\cE(z)$, $P^*$, $\varrho$, and $\varsigma_*^2$ on $T$. Hereafter, $V_T^*$ and $\varsigma_*^2$ refer to the optimal (Neyman) variance and its normalized counterpart.

Analogous to the setting without covariates, we define the Neyman regret \citep[see also,][]{chen2026sigmoid} by:
\begin{equation}\label{eq:Neymanregret_AIPW}
\begin{aligned}
    \cR_T := \sum_{t=1}^Tf_t\big(P_t,\bbeta_t(1),\bbeta_t(0)\big)-\underset{p\in(0,1),\bbeta(1),\bbeta(0)\in\eR^d}{\min}\sum_{t=1}^Tf_t\big(p,\bbeta(1),\bbeta(0)\big),
\end{aligned}
\end{equation}
where the loss function $f_t:(0,1)\times\eR^{d}\times\eR^{d}\to\eR_+$ is defined as
\begin{equation}
    \label{eq:loss_regression}
    f_t\big(p,\bbeta(1),\bbeta(0)\big):= \Big\{\big(y_t(1) - \bX_t^{\T}\bbeta(1)\big)\sqrt{\frac{1-p}{p}}+\big(y_t(0) - \bX_t^{\T}\bbeta(0)\big)\sqrt{\frac{p}{1-p}}\Big\}^2.
\end{equation}
For the regression-adjusted setting, we also impose Assumption~\ref{ass:RT} on the Neyman regret $\cR_T$ defined in~\eqref{eq:Neymanregret_AIPW}. Combining \eqref{eq:var_adaptive_AIPW}--\eqref{eq:Neymanregret_AIPW} gives
\begin{equation}
    \label{eq:variance-regret}
    T\cdot\var(\widehat{\tau}_T) =\varsigma_*^2+\eE(\cR_T)/T.
\end{equation}
Thus, under Assumption~\ref{ass:RT}, any adaptive design with $\eE(\cR_T)=o(T)$ achieves asymptotic variance optimality: $T\cdot\var(\widehat{\tau}_T)\to\varsigma_*^2$ as $T\to\infty$.

The online optimization of $f_t$ in \eqref{eq:loss_regression} presents three main challenges for methodological development.
\begin{enumerate}
\item \textbf{Joint non-convexity}. Although $f_t$ is convex in $p$ for fixed $\big(\bbeta(1),\bbeta(0)\big)$ and convex in $\big(\bbeta(1),\bbeta(0)\big)$ for fixed $p$, it is not jointly convex in $\big(p,\bbeta(1),\bbeta(0)\big)$ \citep[see,][]{chen2026sigmoid}, precluding a direct application of standard online convex optimization. To overcome this difficulty, Section~\ref{subsec:non-privateANA} introduces an exact decomposition of the Neyman regret into prediction and allocation components in \eqref{eq:decomposition}. The loss functions underlying the two regret components are then optimized separately in an online fashion.

\item\textbf{Unstable regression estimates}. At early rounds, the Gram matrix formed from previously observed covariates may be singular or ill-conditioned, motivating the use of ridge regularization in \eqref{eq:ANA_beta} below.

\item \textbf{Unbounded gradients}. The magnitude of the gradient of $f_t$ with respect to $p$ can become arbitrarily large as $p$ approaches $0$ or $1$, motivating the probability truncation in \eqref{eq:update_p} below.
\end{enumerate}

\subsection{Non-private ANA design}
\label{subsec:non-privateANA}

We first present the exact decomposition of the Neyman regret underlying the regression-adjusted ANA design. For the $\cF_{t-1}$-measurable regression coefficients $(\bbeta_t(0),\bbeta_t(1))$, we define the allocation loss function as
$$
q_t(p):=\frac{\big(y_t(1) - \bX_t^{\T}\bbeta_t(1)\big)^2}{p}+\frac{\big(y_t(0) - \bX_t^{\T}\bbeta_t(0)\big)^2}{1-p},
$$
which quantifies how effectively a treatment assignment probability $p$ balances the squared residuals at round $t$. Then the associated allocation regret is defined as
\begin{equation}
\label{eq:allocation_regret}
\cR_T^{(p)} = \sum_{t=1}^{T}q_t(P_t) - \sum_{t=1}^{T}q_t(P^*).
\end{equation}
Next, we define the prediction loss function
$$
r_t(\bbeta(1),\bbeta(0)) :=  \bigg\{\big(y_t(1) - \bX_t^{\T}\bbeta(1)\big)\sqrt{\frac{\cE(0)}{\cE(1)}}+\big(y_t(0) - \bX_t^{\T}\bbeta(0)\big)\sqrt{\frac{\cE(1)}{\cE(0)}}\bigg\}^2,
$$
which measures the prediction error for potential outcomes at round $t$. The associated prediction regret is
\begin{equation}
\label{eq:prediction_regret}
\cR_T^{(\beta)} = \sum_{t=1}^{T}r_t(\bbeta_t(1),\bbeta_t(0))-\sum_{t=1}^Tr_t(\bbeta^*(1),\bbeta^*(0)).
\end{equation}
Note that the regrets \(\cR_T^{(p)}\) in \eqref{eq:allocation_regret} and \(\cR_T^{(\beta)}\) in \eqref{eq:prediction_regret} respectively quantify the cumulative excess allocation loss of the adaptive design $(P_t,\bbeta_t(0),\bbeta_t(1))$ relative to the candidate design $(P^*,\bbeta_t(0),\bbeta_t(1))$, and the cumulative excess prediction loss of the candidate design $(P^*,\bbeta_t(0),\bbeta_t(1))$ relative to the oracle design $(P^*,\bbeta^*(0),\bbeta^*(1))$.
Therefore, this decomposes the joint optimization problem in \eqref{eq:Neymanregret_AIPW} into two separate optimization problems, successfully addressing the joint non-convexity challenge.
Our proposed method below uses a conditionally unbiased stochastic gradient of \(q_t\) for allocation update, while the regression coefficients are updated via online ridge regression, with \(r_t\) serving as a measure of prediction error.

Accordingly, it can be shown that the Neyman regret admits the following decomposition:
\begin{equation}
\label{eq:decomposition}
\cR_T = \cR_T^{(p)}+\cR_T^{(\beta)}.
\end{equation}
Therefore, it suffices to establish $\eE(\cR_T^{(p)})=o(T)$ and $\eE(\cR_T^{(\beta)})=o(T)$, which together imply $\eE(\cR_T)=o(T)$ and also guarantee the asymptotic variance optimality of the resulting adaptive AIPW estimator in \eqref{eq:AIPW}.

Rather than minimizing a cumulative loss as in \citet{chen2026sigmoid}, we develop a new online learning scheme in which $P_t$ and $(\bbeta_t(0),\bbeta_t(1))$ are adaptively updated using only the newly observed individual record and previously computed statistics. This updating scheme enables the application of parallel composition in the privacy mechanism, as discussed in Implication (M2) of Section~\ref{subsec:implication}.
Specifically, let
\begin{equation}
    \label{eq:regression_statistics}
    \bS_t = \sum_{s=1}^t\bX_s\bX_s^\T,\quad \bbb_t(1) = \sum_{s=1}^t\frac{\bX_sZ_sY_s}{P_s},\quad \bbb_t(0) = \sum_{s=1}^t\frac{\bX_s(1-Z_s)Y_s}{1-P_s},
\end{equation}
with $\bS_0=\boldsymbol{0}_{d\times d}$ and $\bbb_0(0)= \bbb_0(1)=\boldsymbol{0}$. Given a ridge parameter $\lambda_t>0$, the curator calculates
\begin{equation}
    \label{eq:ANA_beta}
    \bbeta_t(z)=(\bS_{t-1}+\lambda_t\bI_d)^{-1}\bbb_{t-1}(z),
\end{equation}
where the ridge regularization serves a similar stabilizing role to the probability clipping introduced in Section~\ref{subsec:fullyadaptive} by controlling fluctuations at early rounds. Under Assumption~\ref{ass:prefix_new} below, its contribution relative to the Gram matrix becomes asymptotically negligible when $\lambda_t=o(t)$. Equivalently, we have
\begin{equation*}
    \begin{aligned}
   \bbeta_t(1)=&\argmin_{\bbeta \in \eR^d} \Big\{ \sum_{s<t} \Big( \frac{Z_sY_s}{P_s} - \bX_s^{\T}\bbeta \Big)^2 +\lambda_t\|\bbeta\|_2^2\Big\},\\
   \bbeta_t(0)=&\argmin_{\bbeta \in \eR^d} \Big\{ \sum_{s<t} \Big( \frac{(1-Z_s)Y_s}{1-P_s} - \bX_s^{\T}\bbeta \Big)^2 +\lambda_t\|\bbeta\|_2^2\Big\}.
    \end{aligned}
\end{equation*}

Thus, after observing $(\bX_t,Z_t,Y_t)$, the curator performs two updates based on the current record.
\begin{enumerate}
    \item For the prediction component, the cumulative regression statistics are updated as $\bS_t = \bS_{t-1}+\bX_t\bX_t^\T$, $\bbb_t(1)=\bbb_{t-1}(1)+\bX_tZ_tY_t/P_t$ and $\bbb_t(0)=\bbb_{t-1}(0)+\bX_t(1-Z_t)Y_t/(1-P_t)$. The updated statistics are used to compute the regression coefficients according to \eqref{eq:ANA_beta} at the beginning of round $t+1$.

    \item For the allocation component, using the current $\bbeta_t(1)$ and $\bbeta_t(0)$, which are $\cF_{t-1}$-measurable, the curator constructs the stochastic gradient $G_t:=-Z_t(Y_t-\bX_t^{\T}\bbeta_t(1))^2/P_t^3+(1-Z_t)(Y_t-\bX_t^{\T}\bbeta_t(0))^2/(1-P_t)^3$. Given the predetermined learning rate $\eta_t$ and truncation parameter $h_t\in[2,\infty)$, the curator then updates the allocation probability according to $P_{t+1}=\{h_{t+1}^{-1}\vee(P_t-\eta_tG_t)\}\wedge(1-h_{t+1}^{-1})$.
\end{enumerate}
Since $P_t$, $\bbeta_t(1)$, and $\bbeta_t(0)$ are $\cF_{t-1}$-measurable, $G_t$ is a conditionally unbiased estimator of the gradient of the allocation loss at $P_t$, namely, $\eE(G_t|\cF_{t-1})=q_t'(P_t)$. The regret bounds for this non-private design, hereafter referred to as ANA, and their proofs are provided in Section~\ref{supsec:benchmark} of the supplementary material.

\subsection{DP-ANA design}
\label{subsec:dp_X}
\begin{figure}[ht]
\centering
\includegraphics[width=1\textwidth]{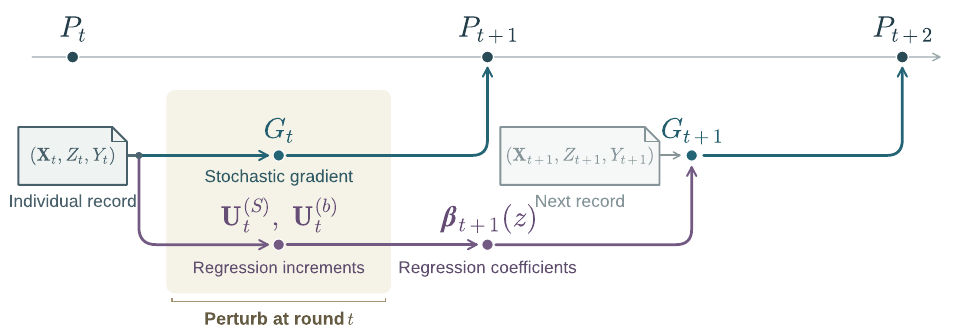}
\caption{Two paths through which individual data affect future allocation probabilities. $\bU_t^{(S)}$ and $\bU_t^{(b)}$ are the regression increments for prediction updates as respectively defined in \eqref{eq:U^S} and \eqref{eq:U^b} below.}
\label{fig:path}
\end{figure}

Based on the regression-adjusted ANA design developed in Section~\ref{subsec:non-privateANA}, we now introduce our privacy-preserving perturbations for both its prediction and allocation components.
The experimental procedure follows that in Section~\ref{subsec:fullyadaptive}, with the additional collection of covariates $\bX_t$. To protect the covariates together with the treatment assignment and observed outcome, we define neighboring datasets as those differing in one individual record $(\bX_t,Z_t,Y_t)$. Unlike in the setting without covariates, each record $(\bX_t,Z_t,Y_t)$ now affects the publicly released allocation probabilities through both the prediction and allocation updates, as illustrated in Figure~\ref{fig:path}. Perturbing only the stochastic gradient is thus insufficient, as sensitive information may still be disclosed through subsequent allocation updates based on the regression estimates. We thus additionally perturb the per-round increments of the Gram-matrix and IPW statistics defined in \eqref{eq:regression_statistics}.

\begin{remark}[Comparison with existing private online regressions]
    Perturbing increments of regression statistics has been studied in differentially private online learning \citep{zheng2020locally,han2021generalized}. However, our setting involves interdependent prediction and allocation updates, where the allocation probabilities enter the regression statistics and the regression coefficients enter the stochastic gradients. We therefore need to develop a joint perturbation mechanism tailored to Neyman regret minimization.
\end{remark}

At each round \(t\), we evaluate the sensitivities conditional on the previous privatized regression increments and stochastic gradients. Let $\Delta_{S,t}$, $\Delta_{b,t}$, and $\Delta_{P,t}$ denote the $\ell_1$-sensitivities of the Gram-matrix increment, the IPW increment, and the stochastic gradient, respectively, with corresponding per-round privacy budgets $\varepsilon_{S,t}$, $\varepsilon_{b,t}$, and $\varepsilon_{P,t}$.
For a fixed $\lambda>0$, define $\lambda_1=\lambda$ and, for $t\ge 2$, set the ridge parameter as
\begin{equation}
\label{eq:spectral-ridge}
\lambda_t:=\lambda+\max\{0,-\lambda_{\min}(\widetilde \bS_{t-1})\},
\end{equation}
where $\widetilde \bS_{t-1}$ denotes the perturbed Gram-matrix statistic as defined in {\bf Step 4} below.
This choice ensures that $\widetilde \bS_{t-1}+\lambda_t \bI_d$ has minimum eigenvalue at least $\lambda>0$.
For $z\in\{0,1\}$, define the private regression coefficient as
\begin{equation}
\label{eq:beta_convention}
\bbeta_t(z):=(\widetilde \bS_{t-1}+\lambda_t \bI_d)^{-1}\widetilde {\bbb}_{t-1}(z).
\end{equation}
Initialize $P_1=0.5$, $\bbeta_1(1)=\bbeta_1(0)=\boldsymbol{0}$, $\widetilde{\bS}_0=\boldsymbol{0}_{d\times d}$ and $\widetilde{\bbb}_0(1)
=\widetilde{\bbb}_0(0)=\boldsymbol{0}$. At each round $t$, the experiment proceeds as follows.

\begin{enumerate}[\bfseries Step 1.]

\item Upon receiving $P_t$, the participant randomly assigns treatment $Z_t\sim\operatorname{Bernoulli}(P_t)$, observes the outcome $Y_t=y_t(Z_t)$, and then returns $(\bX_t,Z_t,Y_t)$ to the curator.

\item After receiving $(\bX_t,Z_t,Y_t)$, the curator constructs
the stochastic gradient and regression increments based on the
current record. For the allocation component, the curator calculates
\begin{equation}
\label{eq:gt_p}
\begin{aligned}
G_t=-\frac{Z_t\big(Y_t-\bX_t^{\T}\bbeta_t(1)\big)^2}{P_t^3}+
\frac{(1-Z_t)\big(Y_t-\bX_t^{\T}\bbeta_t(0)
\big)^2}{(1-P_t)^3}.
\end{aligned}
\end{equation}
For the Gram-matrix statistic, the curator constructs the (vectorized) Gram-matrix increment as
\begin{equation}
    \label{eq:U^S}
    \bU_t^{(S)}=\operatorname{vech}(\bX_t\bX_t^{\T})\in\eR^{d(d+1)/2},
\end{equation}
where, for a symmetric matrix $\bA$, $\operatorname{vech}(\bA)$ stacks its lower-triangular entries, including the diagonal, and $\operatorname{vech}^{-1}$ reconstructs the corresponding symmetric matrix. For the IPW statistic, the curator constructs the arm-specific IPW increments as
\begin{equation}
    \label{eq:U^b}
    \bU_t^{(b,1)}=\frac{Z_tY_t\bX_t}{P_t},
    \quad
    \bU_t^{(b,0)}=\frac{(1-Z_t)Y_t\bX_t}{1-P_t},
\end{equation}
and forms the IPW increment  $\bU_t^{(b)}=\big((\bU_t^{(b,1)})^{\T},(\bU_t^{(b,0)})^{\T}\big)^{\T}$.

\item The curator adds independent noise to the stochastic gradient and regression increments: (i) $\widetilde{G}_t= G_t+\xi_t^{(P)}$, where $\xi_t^{(P)}\sim\operatorname{Lap}(\Delta_{P,t}/\varepsilon_{P,t})$; (ii) $\widetilde \bU_t^{(S)}=\bU_t^{(S)}+\bxi_t^{(S)}$, where the coordinates of $\bxi_t^{(S)}$ are independently drawn from $\operatorname{Lap}(\Delta_{S,t}/\varepsilon_{S,t})$; (iii) $\widetilde{\bU}_t^{(b)}=\bU_t^{(b)}+\bxi_t^{(b)}$, where the coordinates of $\bxi_t^{(b)}$ are independently drawn from $\operatorname{Lap}(\Delta_{b,t}/\varepsilon_{b,t})$. Let $\widetilde{\bU}_t^{(b,z)}$ denote the block of $\widetilde{\bU}_t^{(b)}$ for arm $z$.

\item The curator updates the allocation probability for the next round as
\begin{equation}
\label{eq:update_p}
P_{t+1} = \Big\{ \frac{1}{h_{t+1}} \vee \big(P_{t}-\eta_{t} \widetilde{G}_{t}\big) \Big\} \wedge \Big(1-\frac{1}{h_{t+1}}\Big),
\end{equation}
and then updates the perturbed regression statistics as $\widetilde \bS_t = \widetilde \bS_{t-1}+\operatorname{vech}^{-1}\big(\widetilde \bU_t^{(S)}\big)$ and $\widetilde{\bbb}_t(z)=\widetilde{\bbb}_{t-1}(z)+\widetilde{\bU}_t^{(b,z)}$ for $z\in\{0,1\}$. Using these updated statistics, the curator computes $\lambda_{t+1}$ and $\bbeta_{t+1}(z)$ according to \eqref{eq:spectral-ridge}--\eqref{eq:beta_convention} with $t$ replaced by $t+1$. The curator then sends $P_{t+1}$ to participant $t+1$.

\end{enumerate}
Our design uses probability projection together with ridge regularization to stabilize the private updates. First, restricting $P_t$ to $[h_t^{-1},1-h_t^{-1}]$ prevents excessively unbalanced assignments.
Second, the ridge parameter $\lambda_t$ ensures that the regularized perturbed Gram-matrix statistic is positive definite.
These operations are post-processing of privatized quantities and incur no additional privacy cost. Moreover, it is noteworthy that perturbing regression increments follows a principle similar to stochastic gradient perturbation. To see this, consider $z=1$, $\nabla_{\bbeta}\{(Z_tY_t/P_t-\bX_t^{\T}\bbeta)^2/2\}=(\bX_t\bX_t^{\T})\bbeta-Z_tY_t\bX_t/P_t$. Thus, the Gram-matrix and IPW increments jointly determine the gradient of the squared loss in online ridge regression with respect to $\bbeta$.

As in Section~\ref{subsec:fullyadaptive}, we distinguish between two release scenarios. In the internal analysis scenario, the adaptive AIPW estimator $\widehat{\tau}_T$ is used only by the trusted curator, while the allocation sequence is publicly released. In the public release scenario, the curator additionally releases
\begin{equation}
    \label{eq:tilde_tau}
    \widetilde{\tau}_T=\widehat{\tau}_T+\xi^{(\tau)}\quad{\rm with}\quad\xi^{(\tau)} \sim \operatorname{Lap}(\Delta_\tau/\varepsilon_\tau),
\end{equation}
where $\Delta_\tau$ and $\varepsilon_\tau$ denote the sensitivity and privacy budget of the adaptive AIPW estimator, respectively.
The proposed adaptive design is summarized in Algorithm~\ref{algor:regression}.
The following proposition establishes the privacy guarantees for our design under the two release scenarios.

\begin{algorithm}[!ht]
\caption{Regression-adjusted DP-ANA design}
\label{algor:regression}
\vskip6pt
\small
\begin{algorithmic}[1]
\setlength{\baselineskip}{15pt}
\State \textbf{Input}: Learning rates $\{\eta_t\}_{t=1}^{T}$, truncation parameters
$\{h_t\}_{t=1}^{T+1}$, a regularization parameter $\lambda>0$,
per-round privacy budgets
$\{\varepsilon_{S,t}\}_{t=1}^{T}$, $\{\varepsilon_{b,t}\}_{t=1}^{T}$, and
$\{\varepsilon_{P,t}\}_{t=1}^{T}$, AIPW privacy budget $\varepsilon_\tau$,
per-round sensitivities $\{\Delta_{S,t}\}_{t=1}^{T}$,
$\{\Delta_{b,t}\}_{t=1}^{T}$, and $\{\Delta_{P,t}\}_{t=1}^{T}$,
and AIPW sensitivity $\Delta_\tau$.

\State \textbf{Initialization}:
$P_1\gets 0.5$, $\bbeta_1(1)=\bbeta_1(0)\gets \boldsymbol{0}$,
$\widetilde{\bS}_0\gets \boldsymbol{0}_{d\times d}$, and
$\widetilde{\bbb}_0(1)=\widetilde{\bbb}_0(0)\gets \boldsymbol{0}$.
\For{$t=1$ \textbf{to} $T$}
    \State \textbf{Participant}:
    \State \textbf{Step 1: Data collection}
    \State Receive $P_t$, draw $Z_t\sim\operatorname{Bernoulli}(P_t)$, and observe $Y_t=y_t(Z_t)$.
    \State Send $(\bX_t,Z_t,Y_t)$ to the curator.
    \State \textbf{Curator}:
    \State \textbf{Step 2: Stochastic gradient and increment constructions}
    \State Receive $(\bX_t,Z_t,Y_t)$ and construct the stochastic gradient $G_t$ using \eqref{eq:gt_p}.
    \State Construct the Gram-matrix increment $\bU_t^{(S)}$ using \eqref{eq:U^S}.
    \State Construct the arm-specific IPW increments $\bU_t^{(b,1)}$ and $\bU_t^{(b,0)}$ using \eqref{eq:U^b}.
    \State \textbf{Step 3: Privacy perturbation}
    \State Form $\widetilde{G}_t\gets G_t+\xi_t^{(P)}$, where $\xi_t^{(P)} \sim\operatorname{Lap}(\Delta_{P,t}/\varepsilon_{P,t})$. \State Form $\widetilde \bU_t^{(S)}\gets \bU_t^{(S)}+\bxi_t^{(S)}$, where the coordinates of $\bxi_t^{(S)}$ are independently drawn from $\operatorname{Lap}(\Delta_{S,t}/\varepsilon_{S,t})$.
    \State Form $\widetilde \bU_t^{(b)}\gets \bU_t^{(b)}+\bxi_t^{(b)}$, where the coordinates of $\bxi_t^{(b)}$ are independently drawn from $\operatorname{Lap}(\Delta_{b,t}/\varepsilon_{b,t})$, and let $\widetilde{\bU}_t^{(b,z)}$ denote the block of $\widetilde{\bU}_t^{(b)}$ for arm $z$.
    \State \textbf{Step 4: Allocation and prediction updates}
    \State Update the allocation probability $P_{t+1}$ using \eqref{eq:update_p}.
    \State Update the perturbed regression statistics $\widetilde{\bS}_t \gets \widetilde{\bS}_{t-1} +\operatorname{vech}^{-1}(\widetilde \bU_t^{(S)})$ and $\widetilde{\bbb}_t(z) \gets \widetilde{\bbb}_{t-1}(z) +\widetilde{\bU}_t^{(b,z)}$, $z\in\{0,1\}$.
    \State Compute $\lambda_{t+1}$ and $\bbeta_{t+1}(z)$, $z\in\{0,1\}$, using \eqref{eq:spectral-ridge}--\eqref{eq:beta_convention} with $t$ replaced by $t+1$.

    \State Send $P_{t+1}$ to the next participant.
\EndFor

\State \textbf{Curator}:
\State Form estimates of ATE $\widehat{\tau}_T$ using \eqref{eq:AIPW}, and $\widetilde{\tau}_T$ using \eqref{eq:tilde_tau}.
\State \textbf{Output}:
\State \quad The adaptive AIPW estimator $\widehat{\tau}_T$ for internal analysis by a trusted curator;
\State \quad The privatized adaptive AIPW estimator $\widetilde{\tau}_T$ for public release.
\end{algorithmic}
\end{algorithm}

\begin{proposition}
\label{prop:privacy}
Consider a DP-ANA design of experiment horizon $T$, per-round privacy budgets $(\varepsilon_{S,t},\varepsilon_{b,t},\varepsilon_{P,t})$ for $t\in[T]$, and Laplace noise calibrated to the corresponding $\ell_1$-sensitivities.
Define $\varepsilon_{\mathrm{adapt}}:=\max_{t\in[T]}\{\varepsilon_{S,t}+\varepsilon_{b,t}+\varepsilon_{P,t}\}$. Then, we have:\\
(i) the released allocation sequence $(P_1,\ldots,P_{T+1})$ satisfies $\varepsilon_{\mathrm{adapt}}$-DP;\\
(ii) if $\widetilde{\tau}_T$ is additionally released with privacy budget $\varepsilon_\tau$, then the joint release $(P_1,\ldots,P_{T+1},\widetilde{\tau}_T)$ satisfies $(\varepsilon_{\mathrm{adapt}}+\varepsilon_\tau)$-DP.
\end{proposition}

Proposition~\ref{prop:privacy} shows that the privacy cost of adaptive design is bounded by the maximum per-round privacy budget rather than the sum across rounds. During adaptive experiment, each individual record is directly accessed only once, allowing the application of parallel composition. In contrast, existing approaches based on direct variance estimation \citep[e.g.,][]{ cook2024semiparametric,neopane2025logarithmic, neopane2025optimistic,wei2025adaptive,ma2026covariate} typically use all individual records observed up to round $t-1$ to update the allocation probability at round $t$. Directly privatizing these repeated estimates would incur cumulative privacy costs.

\section{Theoretical results}
\label{sec:4}

\subsection{Regret analysis under privacy constraints}
\label{subsec:newupdate}

To establish finite-sample regret guarantees for the proposed regression-adjusted DP-ANA design, we impose the following regularity conditions.

\begin{assumption}
\label{ass:XY_new}
    There exist positive constants $c_E$, $C_y$, $C_X$ and $C_\beta$ such that the fixed potential outcomes and covariates $\{(y_t(0),y_t(1),\bX_t)\}_{t\in[T]}$ satisfy that:
    (i) $\max_{t\in[T],z\in\{0,1\}}|y_t(z)|\le C_y$ and $\max_{t\in[T]}\|\bX_t\|_2\le C_X$;
    (ii) $\min_{z\in\{0,1\}}\big\{T^{-1}\sum_{t=1}^T \big(y_t(z) - \bX_t^{\T}\bbeta^*(z)\big)^2\big\}^{1/2}\ge c_E$; (iii) $\max_{z\in\{0,1\}}\|\bbeta^*(z)\|_2 \le C_\beta$.
\end{assumption}

\begin{assumption}
\label{ass:prefix_new}
There exist an
integer $t_0\ge d$ and a positive constant $c_X$ such that $\lambda_{\min}\big(t^{-1}\sum_{s=1}^t \bX_s\bX_s^{\T}\big)\ge c_X$ for $t\in\{t_0,\ldots,T\}.$
\end{assumption}

\begin{remark}[Justification of the assumptions]
\label{rmk:bound}
(i) Assumption~\ref{ass:XY_new} extends the standard boundedness and non-degeneracy conditions for non-covariate adaptive designs \citep{dai2023clip,noarov2025clipsc} to the regression-adjusted setting and is consistent with Assumptions 1 and 3
of \citet{chen2026sigmoid}. \\
(ii) Assumption~\ref{ass:prefix_new} imposes a covariate regularity condition similar to Assumption 2 of \citet{chen2026sigmoid}, under which the minimum eigenvalue of the normalized Gram matrix is bounded away from zero after a finite number of initial rounds. The choice of the ridge parameter in \eqref{eq:spectral-ridge} ensures that the perturbed regularized Gram matrix $\widetilde{\bS}_{t-1}+\lambda_t\bI_d$ is invertible and that the operator norm of its inverse is bounded by $\lambda^{-1}$. \\%We quantify the effect of privacy perturbations by comparing the private regression coefficients with their unperturbed counterparts computed using a fixed $\lambda$.\\
(iii) The constants in Assumptions~\ref{ass:XY_new}--\ref{ass:prefix_new} are assumed to be independent of $T$ for simplicity of the regret bound. This requirement can be relaxed to accommodate horizon-dependent constants. For example, let $h_t=2+C_h\log t$ with fixed $C_h>0$ and suppose that $C_{y,T}\vee C_{X,T}\vee C_{\beta,T}=O\big((\log T)^a\big)$, $c_{E,T}^{-1}\vee c_{X,T}^{-1}=O\big((\log T)^b\big)$ for some $a,b\ge0$ with  $a+b<1$. Then, under the remaining conditions of Theorem~\ref{thm:dpnew}, the expected regret retains the $\widetilde O(\sqrt T)$ bound.
\end{remark}

Let $\cG_{t-1}:=\sigma\big(\cF_{t-1}, \{\bxi_s^{(S)}, \bxi_s^{(b)}, \xi_s^{(P)}\}_{s=1}^{t-1}\big)$ denote the enlarged filtration generated by $\cF_{t-1}$ together with all privacy perturbations up to round $t-1$. Then $P_t$, $\bbeta_t(1)$, $\bbeta_t(0)$ are $\cG_{t-1}$-measurable. To calibrate the perturbation magnitudes in the regression-adjusted DP-ANA design, we first derive the $\ell_1$-sensitivities of the three statistics $\bU_t^{(S)}$, $\bU_t^{(b)}$ and $G_t$ privatized at each round, and the sensitivity of $\widehat{\tau}_T$.
\begin{lemma}
\label{lem:sensitivity}
    (i) Suppose that Assumption~\ref{ass:XY_new}(i) holds and $h_t$ is non-decreasing. Conditional on $\cG_{t-1}$, the $\ell_1$-sensitivities of $\bU_t^{(S)}$, $\bU_t^{(b)}$ and $G_t$ satisfy: $\Delta_{S,t}\le (d+1)C_X^2$, $\Delta_{b,t}\le 2\sqrt{d}C_XC_yh_t$, and $\Delta_{P,t}\le2(C_y+C_X\max_{z\in\{0,1\}}\|\bbeta_t(z)\|_2)^2h_t^3$, respectively. \\
    (ii) Moreover, conditional on the privatized statistics generated before the release of $\widetilde{\tau}_T$, with $\{P_t,\bbeta_t(1), \bbeta_t(0)\}_{t=1}^T$ fixed, the sensitivity of $\widehat{\tau}_T$ satisfies $\Delta_{\tau}\le2(C_y+C_X\max_{t\in[T], z\in\{0,1\}}\|\bbeta_t(z)\|_2)h_T/T$.
\end{lemma}

We now establish two finite-sample bounds in Propositions~\ref{prop:dpnew2}--\ref{prop:dpnew1} below for expected prediction and allocation regrets, respectively, and then obtain the bound in Theorem~\ref{thm:dpnew} for the expected Neyman regret given the decomposition in \eqref{eq:decomposition}.
The following proposition gives a finite-sample bound on $\eE(\cR_T^{(\beta)})$.

\begin{proposition}
Suppose that Assumptions~\ref{ass:XY_new}--\ref{ass:prefix_new} hold, $h_t$ is non-decreasing with $h_1=2$ and $h_t\to\infty$, and $\lambda_t$ is given by \eqref{eq:spectral-ridge} for a positive constant $\lambda$.
Let $\varepsilon_{b,t}\equiv\varepsilon_b>0$ and $\varepsilon_{S,t}\equiv\varepsilon_S>0$ for all $t\in[T]$. Then, we have
\label{prop:dpnew2}
\begin{equation*}
\begin{aligned}
\eE(\cR_T^{(\beta)})=&O\Big(h_T^2\log(\lambda+T)+\lambda+\Big(1+\frac{1}{\varepsilon_S^2}\Big)\Big(\frac{1}{\varepsilon_b}+\frac{1}{\varepsilon_S}\Big)h_T^2\sqrt{T}+\Big(1+\frac{1}{\varepsilon_S^2}\Big)^2\Big(\frac{1}{\varepsilon_b}+\frac{1}{\varepsilon_S}\Big)^2h_T^2(1+\log T)\Big),
\end{aligned}
\end{equation*}
where the explicit expressions of the constants are
provided in equation~\eqref{eq:dp_pred_final} of the supplementary material.
\end{proposition}

The following proposition then bounds $\eE(\cR_T^{(p)})$.%

\begin{proposition}
\label{prop:dpnew1}
    Suppose that the conditions of Proposition~\ref{prop:dpnew2} hold, $\eta_t=C_\eta t^{-1/2}$ for a positive constant $C_\eta$, and  $\varepsilon_{P,t}\equiv\varepsilon_P>0$ for all $t\in[T]$. Then, we have
    \begin{equation*}
    \begin{aligned}
     \eE(\cR_T^{(p)})=&O\Big(h_T^9\sqrt T+\frac{h_T^{10}\sqrt T}{\varepsilon_P^2}+\Big\{\Big(1+\frac{1}{\varepsilon_S^2}\Big)\Big(\frac{1}{\varepsilon_b}+\frac{1}{\varepsilon_S}\Big)+\Big(1+\frac{1}{\varepsilon_S^2}\Big)^4\Big(\frac{1}{\varepsilon_b}+\frac{1}{\varepsilon_S}\Big)^4\Big\}\Big(h_T^9+\frac{h_T^{10}}{\varepsilon_P^2}\Big)(1+\log T)\Big),
    \end{aligned}
    \end{equation*}
    where the explicit expressions of the constants
    are provided in equation~\eqref{eq:prob-regret-explicit-final} of the supplementary material.
\end{proposition}

\begin{remark}[Trade-offs in tuning parameter selection]
\label{rmk:lambda}
The discussion of tuning parameter selection in Implication (T1) of Section~\ref{subsec:implication} also applies to the regression-adjusted design, which additionally requires the choice of the parameter $\lambda$. An excessively small $\lambda$ may amplify the effects of privacy perturbations through matrix inversion, leading to unstable regression estimates. Conversely, excessive regularization may compromise prediction accuracy and reduce the finite-sample efficiency gains from regression adjustment. Experimenters should therefore balance the stability of regression updates against prediction accuracy, with stronger regularization potentially needed under stricter privacy constraints.
\end{remark}

Theorem~\ref{thm:dpnew} combines Propositions~\ref{prop:dpnew2}--\ref{prop:dpnew1} to obtain a finite-sample bound on the expected Neyman regret.

\begin{theorem}
\label{thm:dpnew}
    Suppose that the conditions of Proposition~\ref{prop:dpnew1} hold.
    Then, we have
    \begin{equation*}
    \begin{aligned}
       \eE(\cR_T)=&O\Big(h_T^9\sqrt T+h_T^2\log(\lambda+T)+\lambda+\frac{h_T^{10}\sqrt T}{\varepsilon_P^2}+\Big(1+\frac{1}{\varepsilon_S^2}\Big)\Big(\frac{1}{\varepsilon_b}+\frac{1}{\varepsilon_S}\Big)h_T^2\sqrt{T}\\&+\Big\{\Big(1+\frac{1}{\varepsilon_S^2}\Big)\Big(\frac{1}{\varepsilon_b}+\frac{1}{\varepsilon_S}\Big)+\Big(1+\frac{1}{\varepsilon_S^2}\Big)^4\Big(\frac{1}{\varepsilon_b}+\frac{1}{\varepsilon_S}\Big)^4\Big\}\Big(h_T^9+\frac{h_T^{10}}{\varepsilon_P^2}\Big)(1+\log T)\Big),
    \end{aligned}
    \end{equation*}
    where the explicit expressions of the constants are
    provided in equation~\eqref{eq:dp_total_final} of the supplementary material. In particular, if $h_t=O(\log t)$
    and $\varepsilon_P$, $\varepsilon_b$, $\varepsilon_S$ are constants independent of $T$, then we have $\eE(\cR_T)=\widetilde{O}(\sqrt{T})$.
\end{theorem}

Theorem~\ref{thm:dpnew} establishes a near-$\sqrt{T}$ regret bound for the proposed regression-adjusted DP-ANA design. In contrast to the setting without covariates, the allocation loss need not be uniformly strongly convex under Assumptions~\ref{ass:XY_new}--\ref{ass:prefix_new}, motivating the choice of learning rate $\eta_t=C_\eta t^{-1/2}$. Relative to the non-private result in Theorem~\ref{thm:new} of the supplementary material, the additional terms explicitly characterize the effects of the three privacy perturbations on the expected regret. In particular, under fixed privacy budgets and $h_t=O(\log t)$, the regret bound retains the same polynomial order as that of non-private ANA.
Moreover, while Section~\ref{subsec:naive-comparison} compares regret bounds of DP-ANA and Naive in the setting without covariates, regret bounds alone do not determine their relative finite-sample efficiency. Thus, for the regression-adjusted setting, we refrain from directly comparing the regret bounds and instead compare through simulations in Section~\ref{sec:simulation}.

\subsection{Asymptotic properties}
Building on the finite-sample regret bound in Theorem~\ref{thm:dpnew} and the variance-regret relationship in \eqref{eq:variance-regret}, we establish the asymptotic variance optimality of the proposed design together with consistency guarantees for its private prediction and allocation components.

\begin{corollary}
\label{cor:dp}
    (i) Suppose that the conditions of Theorem~\ref{thm:dpnew} and Assumption~\ref{ass:RT} hold, $h_t=O(\log t)$ and $\varepsilon_P$, $\varepsilon_b$, $\varepsilon_S$ are constants independent of $T$. Then, we have $\eE(\cR_T)=o(T)$, which implies that
    $$
    T \cdot \var(\widehat{\tau}_T) \to \varsigma_*^2\quad{\text{as}}\quad T\to\infty.
    $$
    (ii) Moreover, if $\varepsilon_\tau$ is a constant independent of $T$, then $T \cdot \var(\widetilde{\tau}_T) \to \varsigma_*^2$ as $T\to\infty$.
\end{corollary}

Corollary~\ref{cor:dp} establishes the asymptotic variance optimality of our design under fixed privacy budgets. The adaptive AIPW estimator remains asymptotically efficient under the internal analysis scenario, while the additional perturbation required for public release contributes only an asymptotically negligible term. Thus, privacy protection does not affect the asymptotic efficiency of our design under either application scenario.

\begin{corollary}
\label{cor:beta-consistency}
Under the conditions of Corollary~\ref{cor:dp}, for each $z\in\{0,1\}$, we have
$$
\eE\|\bbeta_{T+1}(z)-\bbeta^*(z)\|_2^2\to 0 \quad{\text{as}}\quad T\to\infty.
$$
\end{corollary}
Corollary~\ref{cor:beta-consistency} establishes mean-square convergence of the private regression coefficients to their oracle counterparts under fixed privacy budgets.

\begin{corollary}\label{cor:allocation-consistency}
(i) Suppose that the conditions of Corollary~\ref{cor:dp} hold, and there exists a positive constant $c_P$ such that $T^{-1}\sum_{t=1}^T\eP\big\{\sum_{z\in\{0,1\}}(y_t(z)-\bX_t^{\T}\bbeta_t(z))^2<c_P^2\big\}\to0$ as $T\to\infty$. Then, we have $T^{-1}\sum_{t=1}^T\eE(P_t-P^*)^2\to0$ as $T\to\infty$.\\
(ii) Suppose that the conditions of (i) hold, except that the learning rate $\eta_t=C_\eta t^{-1/2}$ is replaced by $\eta_t=C_\eta t^{-1}$ for a sufficiently large constant $C_\eta$.
Then, we have $\eE(P_{T+1}-P^*)^2\to 0$ as $T\to\infty$.
\end{corollary}

Corollary~\ref{cor:allocation-consistency} characterizes the consistency of the allocation probabilities under an additional condition, which requires the proportion of rounds with small squared residuals to vanish asymptotically.
Under the learning rate used in Theorem~\ref{thm:dpnew}, Corollary~\ref{cor:allocation-consistency}(i) establishes time-averaged mean-square convergence.
Corollary~\ref{cor:allocation-consistency}(ii) further yields mean-square convergence of the terminal allocation probability under the learning rate $\eta_t=C_\eta t^{-1}$, which enables the use of strong convexity in the convergence analysis.

\subsection{Asymptotically valid inference}
\label{subsec:inference}
We next develop the inference procedure for the internal-analysis estimator $\widehat{\tau}_T$, with the publicly released estimator $\widetilde{\tau}_T$ discussed in Remark~\ref{rmk:public}. For this purpose, we first impose the following non-degeneracy and variance-stability conditions.
\begin{assumption}
\label{ass:normality}
(i) $\liminf_{T\to\infty}(1+\varrho)>0$, where $\varrho$ is the uncentered residual correlation given in \eqref{eq:varNeyman_AIPW};
(ii) $T^{-1}\sum_{t=1}^T\big[f_t(P_t,\bbeta_t(1),\bbeta_t(0))-\eE\big\{f_t(P_t,\bbeta_t(1),\bbeta_t(0))\big\}\big]\xrightarrow{p}0$ as $T\to\infty$.
\end{assumption}

Assumption~\ref{ass:normality}(i), which is also imposed in Assumption 4 of \citet{chen2026sigmoid},
together with the residual lower bound in Assumption~\ref{ass:XY_new}(ii), guarantees that the normalized optimal Neyman variance $\varsigma_*^2$ remains bounded away from zero. Assumption~\ref{ass:normality}(ii) controls the aggregate fluctuation of the predictable conditional variances around their expectations; see also Condition 3(i) of \citet{li2026}. This condition
ensures the variance stability required for the martingale central limit theorem. Section~\ref{supsec:E} of the supplementary material provides a sufficient condition to justify Assumption~\ref{ass:normality}(ii).

\begin{theorem}
\label{thm:normality}
    Suppose that the conditions of Corollary~\ref{cor:dp} and Assumption~\ref{ass:normality} hold. Then, for the adaptive AIPW estimator $\widehat{\tau}_T$ defined in \eqref{eq:AIPW}, as $T\to\infty$,
    $$
    \frac{\sqrt{T}\big(\widehat{\tau}_T-\tau\big)}{
\varsigma_*}\xrightarrow{d}\cN(0,1),
    $$
    where $\varsigma_*^2$ is defined in \eqref{eq:varNeyman_AIPW}.
\end{theorem}

Theorem~\ref{thm:normality} establishes the asymptotic normality of the adaptive AIPW estimator with the optimal Neyman variance despite the adaptive allocation and privacy perturbations.
However, under the design-based potential outcomes framework, $\varsigma_*^2$ cannot be consistently estimated without further assumptions, since it depends on the correlation $\varrho$ between the two potential residuals. This correlation is not consistently estimable from the observed data, as only one of the two potential outcomes is observed for each participant \citep[see also][]{harshaw2026optimized}.
A common approach in the literature \citep[e.g.,][]{li2026,chen2026sigmoid} is to estimate a feasible upper bound on $\varsigma_*^2$.
Specifically, considering that $\varrho\leq 1$, we have
\begin{equation*}
\varsigma_*^2=T\cdot V_T^*\leq 4\cE(1)\cE(0)=: T\cdot V_{T,B}.
\end{equation*}
Unlike $V_T^*$, its upper bound $V_{T,B}$ depends only on the arm-specific residual second moments $\cE^2(1)$ and $\cE^2(0)$, which can be consistently estimated from the observed data.

To construct a consistent estimator of $V_{T,B}$, we first estimate $\cE(0)$ and $\cE(1)$. Specifically, let
\begin{equation*}
\begin{aligned}
\widehat{\cE}^{2}(1)=&\frac{1}{T}\sum_{t=1}^{T}
Q_{t,t}Y_t^2\frac{Z_t}{P_t}+\frac{1}{T}\sum_{t=1}^{T}\sum_{s\neq t}Q_{t,s}Y_tY_s\frac{Z_tZ_s}{P_tP_s},
\\
\widehat{\cE}^2(0)=&\frac{1}{T}\sum_{t=1}^{T}
Q_{t,t}Y_t^2\frac{1-Z_t}{1-P_t}+\frac{1}{T}\sum_{t=1}^{T}\sum_{s\neq t}
Q_{t,s}Y_tY_s\frac{(1-Z_t)(1-Z_s)}{(1-P_t)(1-P_s)},
\end{aligned}
\end{equation*}
where $\bQ:=\bI_T-\bX(\bX^{\T}\bX)^{-1}\bX^\T=(Q_{t,s})_{T\times T}$ with $\bX:=(\bX_1,...,\bX_T)^{\T}$.
Since $\widehat{\cE}^2(z)$ may take negative values in finite samples, we define $\widehat{\cE}(z):=\big\{\widehat{\cE}^2(z)\vee0\big\}^{1/2}$ for $z\in\{0,1\}$. Under the conditions of Corollary~\ref{cor:dp}, $\widehat{\cE}^2(z)$ is unbiased for $\cE^2(z)$ and has variance $o(1)$. Hence, by the continuous mapping theorem, $\widehat{\cE}(z)-\cE(z)=o_p(1)$ for $z\in\{0,1\}$. We then estimate the variance upper bound $V_{T,B}$ by
\begin{equation}
\label{eq:hat_V_B}
\widehat{V}_{T,B}:=4\widehat{\cE}(1)\widehat{\cE}(0)/T.
\end{equation}
Furthermore, if prior knowledge on the residual correlation is available, for example, from external datasets, and yields a consistent estimator $\widehat{\varrho}_T$ of $\varrho$, we can construct a consistent estimator of the Neyman variance $V_T^*$ as $\widehat{V}_{T,B}^{*}:=2(1+\widehat{\varrho}_T)\widehat{\cE}(1)\widehat{\cE}(0)/T.$
The resulting test can asymptotically attain the nominal type-I error rate. In contrast, the test based on $\widehat{V}_{T,B}$ is conservative but remains asymptotically valid.

\begin{corollary}
\label{cor:inference}
(i) Under the conditions of Theorem~\ref{thm:normality}, it follows that $T\cdot \widehat{V}_{T,B}-T\cdot V_{T,B}=o_p(1)$. Thus, for any $\alpha\in(0,1)$, the Wald-type confidence interval $\widehat{\tau}_T\pm z_{1-\alpha/2}\sqrt{\widehat{V}_{T,B}}$ satisfies
$$
\liminf_{T\to\infty}\eP\Big(\big|\widehat{\tau}_T-\tau\big|\leq z_{1-\alpha/2}\sqrt{\widehat{V}_{T,B}}\Big)\geq 1-\alpha,
$$
where $z_{1-\alpha/2}$ denotes the $(1-\alpha/2)$-quantile of the standard Gaussian distribution.\\
(ii) Moreover, if an estimator $\widehat{\varrho}_T\in[-1,1]$ of $\varrho$ is available and satisfies that $\widehat{\varrho}_T-\varrho=o_p(1)$, then $T\cdot\widehat{V}_{T,B}^{*}-T\cdot V_T^{*}=o_p(1)$, and $\lim_{T\to\infty}\eP\Big(|\widehat{\tau}_T-\tau|\leq z_{1-\alpha/2}\sqrt{\widehat{V}_{T,B}^{*}}\Big)=1-\alpha.$
\end{corollary}

\begin{remark}[Inference for publicly released estimator]
\label{rmk:public}
For the publicly released $\widetilde{\tau}_T$, under the conditions of Theorem~\ref{thm:normality} and a fixed privacy budget $\varepsilon_\tau$, it can be shown that the additional perturbation satisfies that $\eE(\widetilde{\tau}_T-\widehat{\tau}_T)^2=o(T^{-1})$. Therefore, Slutsky's theorem yields that $\sqrt{T}(\widetilde{\tau}_T-\tau)/\varsigma_* \overset{d}{\to}\cN(0,1)$. Similar Wald-type inference can be developed by constructing a differentially private variance estimator $\widetilde{V}_{T,B}$ satisfying $T\cdot\widetilde{V}_{T,B}-T\cdot V_{T,B}=o_p(1)$.
\end{remark}

\section{Simulations}
\label{sec:simulation}
This section evaluates the numerical performance of our regression-adjusted DP-ANA design. Additional simulations for DP-ANA without covariates are provided in Section~\ref{supsec:supsimu} of the supplementary material.

\subsection{Setup}
Consider a finite population of $T_{\max}=50{,}000$ participants with pre-treatment covariates $\bX_t=(1,W_t)^\T$, where $W_t\overset{\mathrm{i.i.d.}}{\sim}\mathrm{Uniform}[-1,1]$. The potential outcomes are generated as $y_t(0)=-0.2-0.3W_t+0.5E_{0,t},$ and $y_t(1)=0.2+0.4W_t+1.2E_{1,t},$ where $(E_{0,t},E_{1,t})$ are i.i.d. across participants, independent of the covariates. Their joint distribution is specified by a Gaussian copula with $\mathrm{Uniform}[-1,1]$ marginals and Pearson correlation $\rho_E=0.5$ \citep[see Theorem~7.42 of][]{mcneil2015quantitative}.
Within the design-based framework, we hold the generated covariates and potential outcomes fixed across repetitions and regenerate only treatment assignments and privacy perturbations. For each experiment horizon $T\le T_{\max}$, we use the first $T$ participants from this fixed population.

We compare DP-ANA with the non-private regression-adjusted ANA design developed in Section~\ref{subsec:non-privateANA}, a Naive method that directly privatizes the observed records as described in Section~\ref{supsubsec:naive-regression} of the supplementary material, and two non-adaptive allocation competing methods, including RCT and Neyman. Specifically, RCT uses a fixed allocation probability $P_t=0.5$ together with non-private online ridge adjustment, while the Neyman design uses the oracle allocation $P^*=12/17\approx 0.706$ and true regression coefficients $\bbeta^*(0)=(-0.2,-0.3)^\T$ and $\bbeta^*(1)=(0.2,0.4)^\T$. These superpopulation oracle quantities
approximate the corresponding finite-population oracle quantities and provide a common reference across experiment horizons.

For practical implementation, we set the truncation parameter and learning rate as $(h_t,\eta_t)=(2+0.2\log t,0.0025t^{-1/2})$ for the ANA, DP-ANA, and Naive designs. For the online ridge regression, we set $\lambda=3{,}000$, with $\lambda_t\equiv\lambda$ for ANA, Naive, and RCT, and $\lambda_t$ given by \eqref{eq:spectral-ridge} for DP-ANA.
The relatively large value of $\lambda$ is chosen to stabilize private regression estimation, particularly at early rounds. Additional simulations in Section~\ref{supsubsec:burnin} of the supplementary material demonstrate that DP-ANA can retain its efficiency gains with a substantially smaller ridge parameter.
We consider two scenarios corresponding to internal analysis and public release. For internal analysis, we evaluate the adaptive AIPW estimator $\widehat{\tau}$ with $\varepsilon_{\mathrm{adapt}}\in\{2,4,8,16\}$. For public release, we evaluate the privatized adaptive AIPW estimator $\widetilde{\tau}$ defined in \eqref{eq:tilde_tau}, fixing $\varepsilon_{\mathrm{adapt}}=8$ and varying the privacy budget for perturbing the adaptive AIPW estimator over $\varepsilon_\tau\in\{0.5,1,2,4\}$. In both scenarios, DP-ANA allocates $(\varepsilon_{S,t},\varepsilon_{b,t},\varepsilon_{P,t}) =(0.10,0.70,0.20)\varepsilon_{\mathrm{adapt}}$ at each round to the Gram-matrix increment, the IPW increment, and the stochastic gradient, respectively. In calibrating the Laplace noise, we further exploit the support of the covariates and potential outcomes to sharpen the $\ell_1$-sensitivity bounds in Lemma~\ref{lem:sensitivity}(i). The resulting $\ell_1$-sensitivities are derived in Section~\ref{supsubsec:calibration} of the supplementary material.
The naive design splits $\varepsilon_{\mathrm{adapt}}$ equally across $\bX_t$, $Z_t$, and $Y_t$. Each simulation is repeated $50{,}000$ times.

\subsection{Results}

\begin{figure}[htbp!]
\centering
\includegraphics[width=1\textwidth]{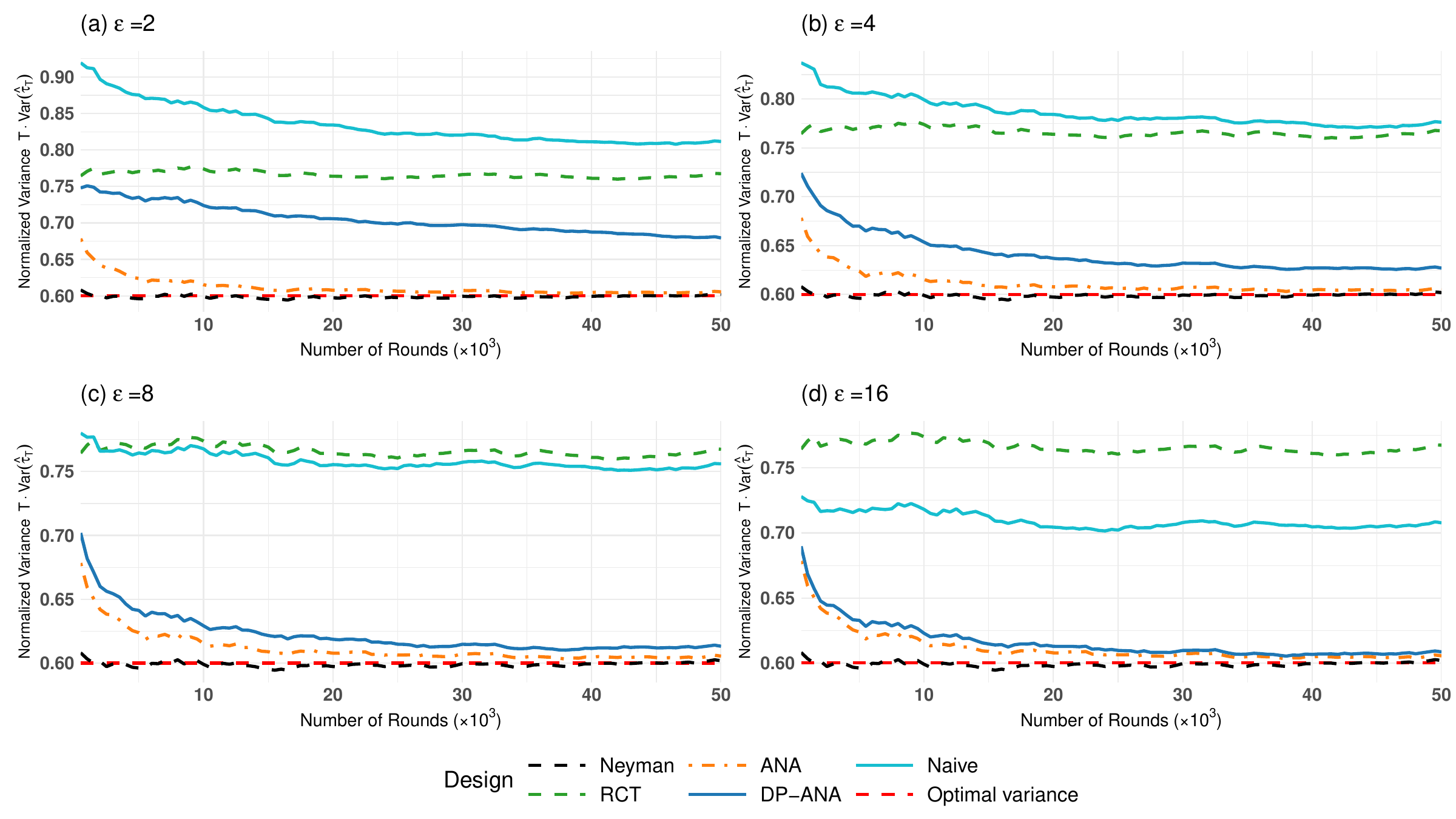}
\caption{Normalized variances of the (adaptive) AIPW estimator $\widehat{\tau}$ across different designs and privacy budgets.}
\label{fig:internal}
\end{figure}

\begin{figure}[htbp!]
\centering
\includegraphics[width=1\textwidth]{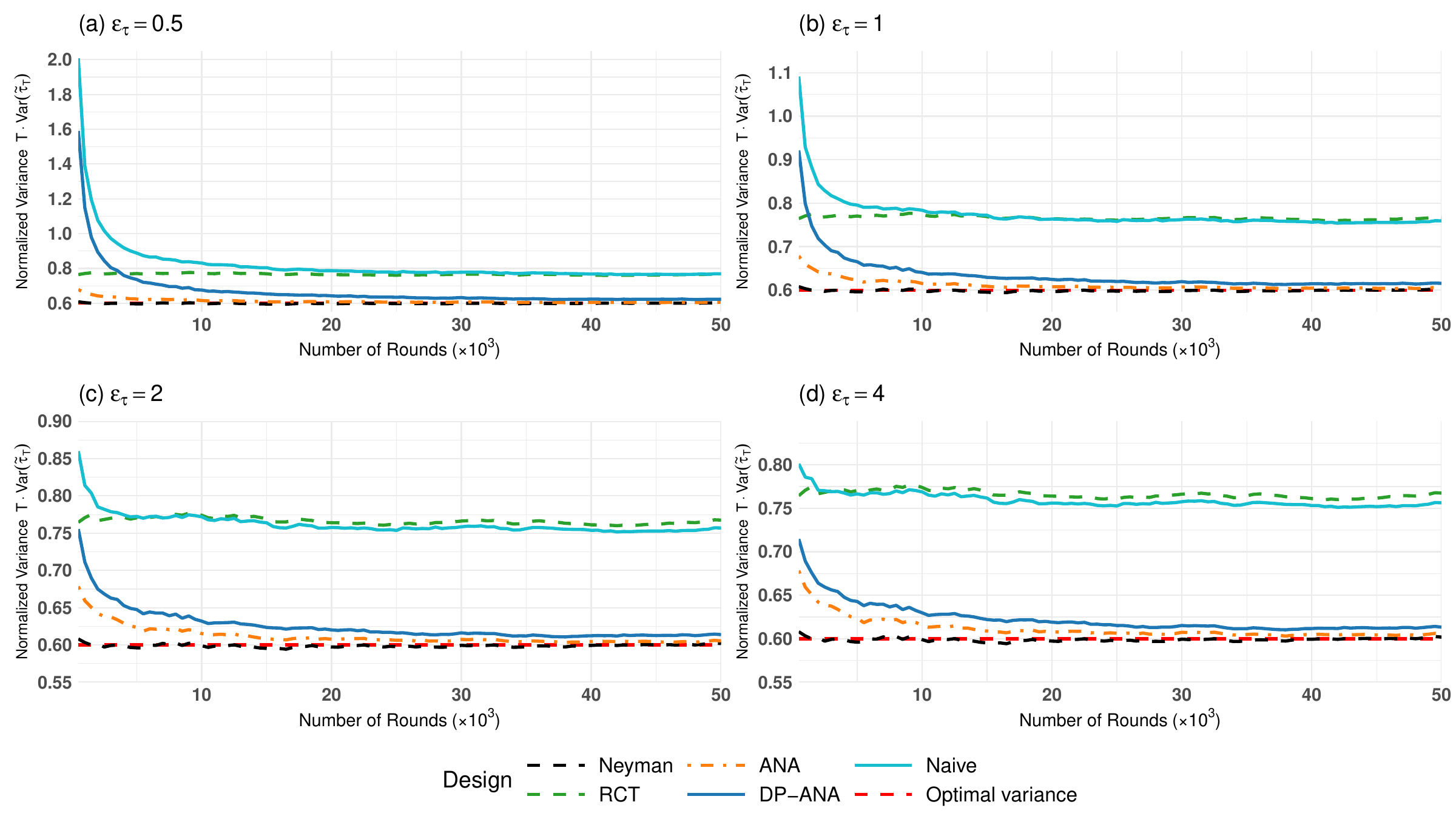}
\caption{Normalized variances of the privatized (adaptive) AIPW estimator $\widetilde{\tau}$ across different designs and privacy budgets.}
\label{fig:public}
\end{figure}

Figures~\ref{fig:internal} and~\ref{fig:public} plot the normalized variances $T\cdot\var(\widehat{\tau})$ and $T\cdot\var(\widetilde{\tau})$, respectively, against the experiment horizon $T$ for each design across different privacy budgets. Several patterns emerge. First, as $T$ increases, both ANA and DP-ANA outperform RCT and approach the optimal variance. This corroborates Corollary~\ref{cor:dp}(i) and illustrates Implications (M2) and (T2) in Section~\ref{subsec:implication}, highlighting the efficiency gains under fixed privacy budgets for large $T$.
Second, DP-ANA also achieves efficiency gains in finite samples. For $\varepsilon_{\mathrm{adapt}}\in\{8,16\}$, its normalized variance closely matches that of its non-private counterpart, consistent with Theorem~\ref{thm:dpnew} and Implication (T3) in Section~\ref{subsec:implication}.
Third, Naive performs poorly: it fails to approach the optimal variance and even underperforms RCT under internal analysis when $\varepsilon_{\mathrm{adapt}}\in\{2,4\}$. This supports Implication (M3) in Section~\ref{subsec:implication}, suggesting that perturbing the statistics used for adaptive updates rather than individual records better preserves the efficiency gains from adaptive allocation.
Finally, Figures~\ref{fig:internal}(c) and~\ref{fig:public} show that the additional perturbation for public release inflates the normalized variance primarily in the early rounds, particularly when $\varepsilon_\tau\in\{0.5,1\}$. This finding is consistent with Corollary~\ref{cor:dp}(ii), which establishes that this perturbation does not compromise the asymptotic efficiency of DP-ANA under fixed privacy budgets.

\begin{figure}[!htbp]
\centering
\includegraphics[width=1\textwidth]{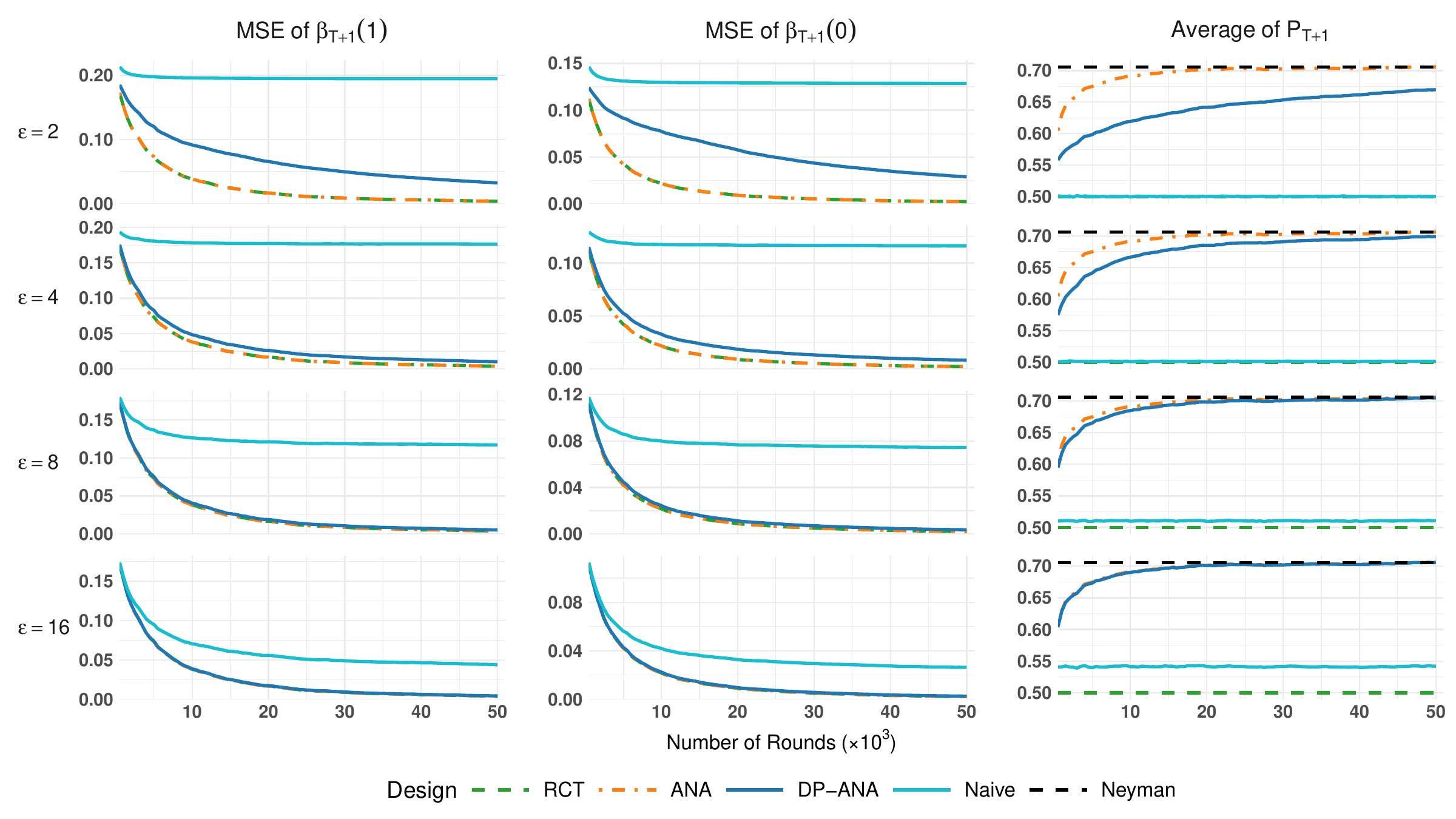}
\caption{MSEs of regression coefficients and averages of allocation probabilities across different designs and privacy budgets.}
\label{fig:mse}
\end{figure}

Figure~\ref{fig:mse} presents the MSEs of regression coefficients and the averages of allocation probabilities under the privacy budgets $\varepsilon_{\mathrm{adapt}}\in\{2,4,8,16\}$.  Several conclusions can be drawn. First, as $T$ increases, the MSEs of regression coefficients of DP-ANA decrease in both treatment arms, corroborating Corollary~\ref{cor:beta-consistency}. Moreover, the gap in MSE between DP-ANA and ANA narrows as the privacy budget increases. Second, the averages of allocation probabilities of DP-ANA approach the oracle Neyman allocation as $T$ increases.
Finally, Naive performs poorly in both respects: it exhibits substantially larger MSEs, and its averages of allocation probabilities remain far below the oracle Neyman allocation throughout the experiment.

\begin{table}[htbp!]
\centering
\caption{Empirical sizes and powers (\%) of the Wald tests at the nominal level $\alpha=0.05$. The two entries in each cell report the empirical sizes or powers based on $\widehat{V}_{T,B}$ as defined in \eqref{eq:hat_V_B} and $\widehat{V}_{T,B}^{*}$, respectively. The latter variance estimator incorporates residual correlation information with $\widehat{\varrho}_T=0.5$, consistent with the data-generating process. For RCT, the corresponding variance estimators are given in Section~\ref{supsubsec:rct}.}
\label{tab:testing}
\footnotesize
\setlength{\tabcolsep}{3pt}
\begin{tabular}{@{}lc ccc@{\hspace{10pt}}ccc@{}}
\toprule
& & \multicolumn{6}{c}{$\widehat{V}_{T,B}/\widehat{V}_{T,B}^{*}$} \\
\cmidrule(lr){3-8}
& & \multicolumn{3}{c}{$\tau_{H_0}=\tau$}
  & \multicolumn{3}{c}{$\tau_{H_0}=0.9\tau$} \\
\cmidrule(lr){3-5}\cmidrule(lr){6-8}
Design &
& $T=3{,}000$ & $T=5{,}000$ & $T=8{,}000$
& $T=3{,}000$ & $T=5{,}000$ & $T=8{,}000$ \\
\midrule
Neyman & &
2.31/4.93 & 2.22/4.90 & 2.34/5.05 &
66.02/76.65 & 91.91/95.59 & 99.12/99.63 \\
RCT & &
2.72/5.01 & 2.72/5.02 & 2.81/5.04 &
56.77/66.09 & 84.86/89.93 & 97.17/98.41 \\
ANA & &
2.82/5.69 & 2.59/5.45 & 2.60/5.37 &
65.61/75.66 & 91.35/95.15 & 99.04/99.60 \\
\midrule
\multirow{4}{*}{DP-ANA} & $\varepsilon_{\mathrm{adapt}}=2$ &
4.00/7.69 & 4.06/7.51 & 3.98/7.62 &
64.59/74.14 & 89.51/93.65 & 98.38/99.23 \\
& $\varepsilon_{\mathrm{adapt}}=4$ &
3.34/6.54 & 3.15/6.27 & 3.14/6.16 &
65.17/75.03 & 90.67/94.44 & 98.78/99.46 \\
& $\varepsilon_{\mathrm{adapt}}=8$ &
2.90/5.93 & 2.79/5.82 & 2.79/5.63 &
65.36/75.47 & 91.07/94.90 & 98.92/99.54 \\
& $\varepsilon_{\mathrm{adapt}}=16$ &
2.83/5.80 & 2.68/5.66 & 2.65/5.58 &
65.60/75.69 & 91.23/94.99 & 99.01/99.52 \\
\addlinespace[4pt]
\multirow{4}{*}{Naive} & $\varepsilon_{\mathrm{adapt}}=2$ &
6.19/10.55 & 6.08/10.32 & 5.90/10.13 &
63.27/72.22 & 87.52/91.93 & 97.65/98.73 \\
& $\varepsilon_{\mathrm{adapt}}=4$ &
5.08/9.16 & 5.09/8.99 & 5.08/9.05 &
64.03/73.38 & 88.54/92.83 & 97.95/98.96 \\
& $\varepsilon_{\mathrm{adapt}}=8$ &
4.54/8.10 & 4.37/8.22 & 4.45/8.26 &
64.37/74.02 & 89.22/93.48 & 98.24/99.14 \\
& $\varepsilon_{\mathrm{adapt}}=16$ &
3.64/7.18 & 3.71/7.27 & 3.72/7.26 &
64.84/74.63 & 89.85/93.96 & 98.58/99.33 \\
\bottomrule
\end{tabular}
\end{table}

Table~\ref{tab:testing} presents the empirical sizes and powers of the Wald tests at the nominal level $\alpha=0.05$ for $T\in\{3{,}000,5{,}000,8{,}000\}$. We test $H_0:\tau=\tau_{H_0}$ against the two-sided alternative, setting $\tau_{H_0}=\tau$ and $\tau_{H_0}=0.9\tau$ to assess the size and power, respectively.
For each variance estimator $\widehat{V}_T$, the Wald test rejects $H_0$ if $|\widehat{\tau}_T-\tau_{H_0}|>z_{1-\alpha/2}\sqrt{\widehat{V_T}}$. Empirical sizes and powers are computed as the rejection frequencies over $50{,}000$ simulation repetitions.
Three observations emerge. First, for DP-ANA, the empirical sizes based on $\widehat{V}_{T,B}$ remain below the nominal level across all reported settings, while their powers increase with $T$, supporting the validity of the proposed inference procedure. Second, incorporating residual correlation information through $\widehat{V}_{T,B}^{*}$ improves power, with the empirical sizes approaching the nominal level as the privacy budget increases.
These results are consistent with the asymptotic normality established in Theorem~\ref{thm:normality} and the inference guarantees in Corollary~\ref{cor:inference}. Finally, consistent with the variance comparisons in Figures~\ref{fig:internal}--\ref{fig:public}, DP-ANA achieves higher power than RCT under both variance estimators and closely matches ANA for $\varepsilon_{\mathrm{adapt}}\in\{8,16\}$. Naive exhibits lower power than DP-ANA and inflated empirical sizes when using $\widehat{V}_{T,B}^{*}$.

Additional simulations for the regression-adjusted DP-ANA design are presented in Section~\ref{supsubsec:simu} of the supplementary material. DP-ANA maintains its efficiency gains across different residual correlations and is robust to different choices of the tuning parameters in Algorithm~\ref{algor:regression}. Meanwhile, inference based on $\widehat{V}_{T,B}^{*}$ is sensitive to misspecification of the residual correlation and may lead to overly conservative inference or size inflation. Moreover, incorporating a burn-in period allows DP-ANA to retain its efficiency gains with substantially smaller ridge regularization. Finally, our design remains efficient with uninformative covariates and, with suitable prior knowledge, under unbounded Gaussian residuals.
\section{Discussion}
\label{sec:conclusion}

We discuss several directions for future research.
First, extending the proposed adaptive design from the CDP model to the local differential privacy (LDP) model \citep{ohnishi2025locally} remains open. The main challenge is whether efficient ATE estimation can still be achieved under the stronger privacy guarantees of the LDP model.
Second, our analysis is conducted under a design-based potential outcomes framework. It is interesting to extend the proposed differentially private adaptive design to the superpopulation setting \citep[e.g.,][]{cook2024semiparametric,zhao2026adaptive}, and establish the corresponding asymptotic and non-asymptotic theory.
Third, many practical adaptive experiments involve sequential testing procedures. Under differential privacy constraints, it is also of interest to develop valid sequential testing procedures, such as confidence sequences \citep{waudbysmith2024estimating,waudby2024time}, while properly accounting for the cumulative privacy cost induced by repeated statistical releases throughout the experiment.
Finally, another important direction is to investigate the optimal allocation of the per-round privacy budget across the perturbation mechanisms applied to the Gram-matrix increment, the IPW increment, and the stochastic gradient in the regression-adjusted DP-ANA design.
These questions lie beyond the scope of this paper and are left for future research.

\linespread{1.3}\selectfont
\bibliographystyle{dcu}
\bibliography{ref}

\clearpage
\appendix
\linespread{1.5}\selectfont
\setcounter{page}{1}
\pdfbookmark[0]{Supplementary material}{supplement}
\begin{center}
{\noindent \bf \large Supplementary material to ``Differentially Private Adaptive Neyman Allocation for Sequential Experiments''}\\
\end{center}
\begin{center}
{\noindent Yaqi Zhou, Zihan Wang, Xinghao Qiao and Dong Li}
\end{center}
\bigskip

\setcounter{section}{0}
\renewcommand{\thesection}{\Alph{section}}
\setcounter{lemma}{0}
\renewcommand{\thelemma}{S.\arabic{lemma}}
\setcounter{equation}{0}
\renewcommand{\theequation}{S.\arabic{equation}}
\setcounter{theorem}{0}
\renewcommand{\thetheorem}{S.\arabic{theorem}}
\setcounter{remark}{0}
\renewcommand{\theremark}{S.\arabic{remark}}
\setcounter{definition}{0}
\renewcommand{\thedefinition}{S.\arabic{definition}}
\setcounter{proposition}{0}
\renewcommand{\theproposition}{S.\arabic{proposition}}
\setcounter{figure}{0}
\renewcommand{\thefigure}{S.\arabic{figure}}
\setcounter{table}{0}
\renewcommand{\thetable}{S.\arabic{table}}
\setcounter{condition}{0}
\renewcommand{\thecondition}{S.\arabic{condition}}
\setcounter{assumption}{0}
\renewcommand{\theassumption}{S.\arabic{assumption}}
\setcounter{corollary}{0}
\renewcommand{\thecorollary}{S.\arabic{corollary}}
\setcounter{algorithm}{0}
\renewcommand{\thealgorithm}{S.\arabic{algorithm}}

This supplementary material is organized as follows. Section~\ref{supsec:A} contains all technical proofs of the theoretical results in the main paper. Section~\ref{supsec:B} presents additional methodological and theoretical results for DP-ANA without covariates. Section~\ref{supsec:method} develops the theoretical guarantees for the non-private regression-adjusted ANA, and provides further details on inference procedure and the regression-adjusted naive design.
Section~\ref{supsec:supsimu-total} presents the sensitivity calibration, additional experiments for the regression-adjusted setting, and simulation results for the setting without covariates. Throughout, $I(\cdot)$ denotes the indicator function. For a matrix $\bA$, let $\|\bA\|$ denote its operator norm induced by the Euclidean norm, and $\|\bA\|_F$ denote its Frobenius norm.
Let $\boldsymbol{1}_m$ denote the vector of ones in $\eR^m$, with the subscript omitted when the dimension is clear.

\section{Proofs of theoretical results in the main paper}
\label{supsec:A}

\subsection{Proof of Lemma~\ref{lem:L1sen}}
\label{supsubsec:lem}

\noindent(i) Consider two neighboring datasets $\cD$ and $\cD'$ that differ only in the individual data $(Z_t, Y_t)$ at round $t$. Hold the privatized gradients from rounds $1,\ldots,t-1$ fixed,
so that $P_t$ is the same under both datasets. When $Z_t = 1$, $G_t = -Y_t^2 / P_t^3$; when $Z_t = 0$, $G_t = Y_t^2 / (1-P_t)^3$. By considering all possible changes in $(Y_t,Z_t)$, including both cases where the action $Z_t$ remains unchanged and where it flips, the change in $G_t$ is bounded by $\Delta_{G_t} \le (2C_y^2 / P_t^3)\vee\{2C_y^2 / (1-P_t)^3\}\vee\{C_y^2/P_t^3 + C_y^2 / (1-P_t)^3\}$.  Applying $P_t \in [1/h_t, 1 - 1/h_t]$ yields $1/P_t\le h_t$ and $1/(1-P_t)\le h_t$, and hence $1/P_t^3\le h_t^3$ as well as $1/(1-P_t)^3\le h_t^3$. Together with Assumption~\ref{ass:Y} that $|Y_t| \leq C_y$, taking the supremum over all cases gives $\Delta_{G_t} \le 2C_y^2 h_t^3.$ Thus, the $\ell_1$-sensitivity of $G_t$ is bounded above by $2C_y^2 h_t^3$.

\noindent(ii) For the IPW estimator, hold the full sequence of privatized gradients fixed, so that $P_1,\ldots,P_T$ are the same under both datasets. Write $\widehat{\tau}=T^{-1}\sum_{t=1}^T\psi_t$, where $\psi_t:=Y_tZ_t/P_t-Y_t(1-Z_t)/(1-P_t)$. When $Z_t=1$, we have $\psi_t = Y_t / P_t$; when $Z_t = 0$, we have $\psi_t = -Y_t / (1-P_t)$. By considering all possible changes in $(Y_t,Z_t)$, we obtain $\Delta_{\psi_t}\le (2C_y / P_t)\vee\{2C_y / (1-P_t)\}\vee\{C_y/P_t + C_y / (1-P_t)\}$. Applying $P_t \in [1/h_t, 1 - 1/h_t]$ as well as Assumption~\ref{ass:Y}, taking the supremum over all cases yields $\Delta_{\psi_t}\le 2C_yh_t$. Since replacing one individual record affects only a single summand, and the truncation parameter $h_t$ is non-decreasing, the $\ell_1$-sensitivity of $\widehat{\tau}_T$ satisfies
$\Delta_{\tau}\le2C_yh_T/T$. The proof is complete. \hfill\qedsymbol

\subsection{Proof of Theorem~\ref{thm:pureDP}}
\label{supsubsec:thm1}

To show Theorem~\ref{thm:pureDP}, we first introduce the following technical lemmas.

\begin{lemma}\label{lem:mom1}
    Under Assumption~\ref{ass:Y}, we have
    \[
    \eE(\widetilde{G}_t^2) \leq 2C_y^4h_t^5 + \frac{8C_y^4h_t^6}{\varepsilon_{G_t}^2}, \quad \eE|\widetilde{G}_t| \leq 2C_y^2h_t^2 + \frac{2C_y^2h_t^3}{\varepsilon_{G_t}}.
    \]
\end{lemma}

\begin{proof}
    By Claim 3 in Appendix B.1 of \citet{noarov2025clipsc}, rewriting their bounds in terms of $h_t$ gives $\eE(G_t^2) \leq 2C_y^4h_t^5$, $\eE|G_t| \leq 2C_y^2h_t^2$. By the definition of $\widetilde{G}_t$, we obtain
    \begin{align*}
        \eE(\widetilde{G}_t^2) &= \eE\{G_t^2+2G_t\xi_t^{(G)}+(\xi_t^{(G)})^2\} = \eE(G_t^2) + \var(\xi_t^{(G)}) \leq 2C_y^4h_t^5 + \frac{8C_y^4h_t^6}{\varepsilon_{G_t}^2},\\
         \eE|\widetilde{G}_t| &= \eE|G_t+\xi_t^{(G)}| \leq \eE|G_t| + \eE|\xi_t^{(G)}| \leq 2C_y^2h_t^2 + \frac{2C_y^2h_t^3}{\varepsilon_{G_t}},
    \end{align*}
    where the cross term vanishes because $G_t$ is measurable with respect to $\cF_{t-1}\vee\sigma(Z_t,Y_t)$ and $\eE[\xi_t^{(G)}\mid\cF_{t-1}\vee\sigma(Z_t,Y_t)]=0$. The same bounds hold conditionally on $\cF_{t-1}$, since $P_t$ is $\cF_{t-1}$-measurable, $Z_t\mid\cF_{t-1}\sim\mathrm{Bernoulli}(P_t)$, and $\xi_t^{(G)}$ is independent of $(Z_t,Y_t)$ conditional on $\cF_{t-1}$.
\end{proof}

\begin{lemma}\label{lem:convex}
(Strong Convexity) Suppose that Assumption~\ref{ass:Y} holds. For $t \ge 1$ and $p, p' \in (0, 1)$, the function $f_t(p)$ satisfies:
\[
f_t(p) - f_t(p') \leq f_t'(p) (p - p') - c_y^2 (p - p')^2.
\]
\end{lemma}
\begin{proof}
    The proof follows the same argument as Claim 4 in Appendix B.1 of \citet{noarov2025clipsc}. By the definition of $c_y$ in Assumption~\ref{ass:Y}, we have $f_t^{''}(p)\geq 2c_y^2$. Hence, by the definition of strong convexity, we obtain the desired result.
\end{proof}

\begin{lemma}\label{lem:inequal}
Under Assumption~\ref{ass:Y}, for each $ t \in [T] $, it follows that
$$
|P_{t+1} - P^*| \le |(P_t - \eta_t\widetilde{G}_t)-P^*| + h_t^{-1}\cdot I(P^* \notin [1/h_t,1-1/h_t]).
$$
\end{lemma}
\begin{proof}
    Following the proof of Lemma C.1 of \citet{dai2023clip}, it suffices to replace the original non-private $G_t$ with the privatized gradient estimator $\widetilde{G}_t$.
\end{proof}

We are now ready to prove Theorem~\ref{thm:pureDP}.
Under Assumption~\ref{ass:Y}, if $t \geq t^*$, then it can be shown that $P^* \in [1/h_t,1-1/h_t]$, where $t^*$ is the smallest integer such that $h_{t^*}\ge 1 + C_y/c_y$. The result follows immediately from Claims 1-2 in Appendix B.1 of \citet{noarov2025clipsc} as well as Lemma C.2 of \citet{dai2023clip}. Then, squaring both sides of Lemma~\ref{lem:inequal}, we obtain
\begin{align}
&(P_{t+1}-P^*)^2\nonumber\\
\leq &\{(P_t - \eta_t\widetilde{G}_t)-P^*\}^2 + h_t^{-2} \cdot I(t \leq t^*) + 2h_t^{-1}|(P_t - \eta_t\widetilde{G}_t)-P^*|\cdot I(t \leq t^*)\nonumber\\
\leq &(P_t - P^*)^2 + \eta_t^2\widetilde{G}_t^2 - 2 \eta_t\widetilde{G}_t(P_t - P^*) + h_t^{-2} \cdot I(t \leq t^*) + 2h_t^{-1}\cdot I(t \leq t^*)(1-1/h_t + \eta_t|\widetilde{G}_t|)\nonumber\\
\leq &(P_t - P^*)^2 + \eta_t^2\widetilde{G}_t^2 - 2 \eta_t\widetilde{G}_t(P_t - P^*) + 2h_t^{-1}\cdot I(t \leq t^*)(1 + \eta_t|\widetilde{G}_t|),\label{eq:prfthm1-1}
\end{align}
where the second inequality follows from $|(P_t - \eta_t\widetilde{G}_t)-P^*| \leq |P_t - P^*| + \eta_t|\widetilde{G}_t| \leq 1 - 1/h_t + \eta_t|\widetilde{G}_t|$, which, in turn, follows from the fact that $P_t \in [1/h_t,1-1/h_t]$ and $P^*\in(0,1)$.
Then, by \eqref{eq:prfthm1-1}, simple algebraic calculations yield that
\begin{equation}\label{eq:naive1}
    \widetilde{G}_t(P_t - P^*) \leq \frac{1}{2\eta_t}\{(P_t - P^*)^2 - (P_{t+1}-P^*)^2\} + \frac{\eta_t}{2}\widetilde{G}_t^2 + I(t \leq t^*)\Big(\frac{1}{\eta_th_t} + \frac{|\widetilde{G}_t|}{h_t}\Big).
\end{equation}
Taking conditional expectation given $\cF_{t-1}$ and applying Lemma~\ref{lem:mom1}, we obtain
\begin{equation}
\label{eq:prfthm1-2}
\begin{aligned}
(P_t - P^*)f_t'(P_t) \leq &\frac{1}{2\eta_t}[(P_t - P^*)^2 - \eE\{(P_{t+1}-P^*)^2|\cF_{t-1}\}] + \frac{\eta_t}{2}\eE(\widetilde{G}_t^2|\cF_{t-1})\\
&+ I(t \leq t^*)\Big(\frac{1}{\eta_th_t} + \frac{\eE(|\widetilde{G}_t||\cF_{t-1})}{h_t}\Big)\\
 \leq &\frac{1}{2\eta_t}[(P_t - P^*)^2 - \eE\{(P_{t+1}-P^*)^2|\cF_{t-1}\}] +\eta_t\Big(C_y^4h_t^5 + \frac{4C_y^4h_t^6}{\varepsilon_{G_t}^2}\Big)  \\&+I(t \leq t^*)\Big(\frac{1}{\eta_th_t} + 2C_y^2h_t + \frac{2C_y^2h_t^2}{\varepsilon_{G_t}}\Big),
\end{aligned}
\end{equation}
where the first inequality follows from the definition of the gradient estimator $\eE\{\widetilde{G}_t(P_t - P^*)|\cF_{t-1}\} = (P_t - P^*)\eE(\widetilde{G}_t|\cF_{t-1}) = (P_t - P^*)f_t'(P_t)$.

From Lemma~\ref{lem:convex}, where $p = P_t$, $p' = P^*$, it follows that $f_t(P_t) - f_t(P^*) \leq f_t'(P_t) (P_t - P^*) - c_y^2 (P_t - P^*)^2$. Taking expectations on both sides, we obtain
\begin{equation}
\label{eq:prfthm1-3}
\begin{aligned}
\eE\{f_t(P_t) - f_t(P^*)\} \leq &\eE f_t'(P_t) (P_t - P^*) - c_y^2 \eE(P_t - P^*)^2\\
\leq &\frac{1}{2\eta_t}\{\eE(P_t - P^*)^2 - \eE(P_{t+1}-P^*)^2\} + \eta_t\Big(C_y^4h_t^5 + \frac{4C_y^4h_t^6}{\varepsilon_{G_t}^2}\Big) \\
&+ I(t \leq t^*)\Big(\frac{1}{\eta_th_t} + 2C_y^2h_t + \frac{2C_y^2h_t^2}{\varepsilon_{G_t}}\Big) - c_y^2\eE(P_t - P^*)^2,
\end{aligned}
\end{equation}
where the second inequality follows from the result by taking expectations on both sides of \eqref{eq:prfthm1-2}.
Next, summing the inequality in \eqref{eq:prfthm1-3} for $t\in[T]$, we obtain
\begin{align}
\eE(\cR_T) = &\sum_{t=1}^T \eE(f_t(P_t) - f_t(P^*)) \nonumber\\
\leq & \sum_{t=1}^T\Big(\frac{1}{2\eta_t}-c_y^2\Big)\eE(P_t - P^*)^2-\sum_{t=1}^T\frac{1}{2\eta_t}\eE(P_{t+1}-P^*)^2+\sum_{t=1}^T\eta_t\Big(C_y^4h_t^5 + \frac{4C_y^4h_t^6}{\varepsilon_{G_t}^2}\Big)\nonumber\\
& +\sum_{t=1}^{t^*}\Big(\frac{1}{\eta_th_t} + 2C_y^2h_t + \frac{2C_y^2h_t^2}{\varepsilon_{G_t}}\Big)\nonumber\\
= &\Big(\frac{1}{2\eta_1}-c_y^2\Big)\eE(P_1 - P^*)^2-\frac{1}{2\eta_T}\eE(P_{T+1} - P^*)^2+\sum_{t=2}^{T} \Big(\frac{1}{2\eta_t}-\frac{1}{2\eta_{t-1}}-c_y^2\Big)\eE(P_t - P^*)^2\nonumber\\
&+\sum_{t=1}^T\eta_t\Big(C_y^4h_t^5 + \frac{4C_y^4h_t^6}{\varepsilon_{G_t}^2}\Big) +\sum_{t=1}^{t^*}\Big(\frac{1}{\eta_th_t} + 2C_y^2h_t + \frac{2C_y^2h_t^2}{\varepsilon_{G_t}}\Big)\nonumber\\
\leq& -\frac{T}{2C_\eta}\eE(P_{T+1}-P^*)^2+\sum_{t=1}^T\Big(\frac{C_y^4C_\eta h_t^5}{t} + \frac{4C_y^4C_\eta h_t^6}{\varepsilon_{G_t}^2t}\Big) +\sum_{t=1}^{t^*}\Big(\frac{t}{C_\eta h_t} + 2C_y^2h_t + \frac{2C_y^2h_t^2}{\varepsilon_{G_t}}\Big),\label{eq:prfthm1-4}
\end{align}
where the second inequality follows from
choosing $\eta_t = C_\eta t^{-1}$ with a sufficiently large positive constant $C_\eta$, and $t^*$ denotes the smallest integer such that $h_{t^*}\ge 1+C_y/c_y$.

We observe that the first term, $- T\eE(P_{T+1}-P^*)^2/(2C_\eta)$, in \eqref{eq:prfthm1-4} is non-positive. As for the second and third terms in \eqref{eq:prfthm1-4}, we optimize them with respect to $\varepsilon_{G_t}$ under the constraint $\varepsilon_{G_t} \le \varepsilon_G$. Since both terms are decreasing functions of $\varepsilon_{G_t}$, the minimum is attained at the boundary $\varepsilon_{G_t} = \varepsilon_G$, $t\in[T]$.

With these choices, we are now ready to derive an upper bound for $\eE(\cR_T)$. Substituting the resulting privacy budget into \eqref{eq:prfthm1-4}, we obtain
    \begin{equation}
    \label{eq:prfthm1-6}
    \begin{aligned}
        \eE(\cR_T)\le& \sum_{t=1}^T\Big(\frac{C_y^4C_\eta h_t^5}{t} + \frac{4C_y^4C_\eta h_t^6}{\varepsilon_G^2 t}\Big) +\sum_{t=1}^{t^*}\Big(\frac{t}{C_\eta h_t} + 2C_y^2h_t + \frac{2C_y^2h_t^2}{\varepsilon_G}\Big)\\
        \le &\Big(C_y^4C_\eta h_T^5+\frac{4C_y^4C_\eta h_T^6}{\varepsilon_G^2}\Big)\sum_{t=1}^T\frac{1}{t}+\frac{t^*(t^*+1)}{4C_{\eta}} + 2C_y^2h_{t^*}t^*+\frac{2C_y^2t^*h_{t^*}^2}{\varepsilon_G}\\
        \le& \Big(C_y^4C_\eta h_T^5+\frac{4C_y^4C_\eta h_T^6}{\varepsilon_G^2}\Big)(1 + \log T) +\frac{t^*(t^*+1)}{4C_{\eta}} + 2C_y^2h_{t^*}t^*+\frac{2C_y^2t^*h_{t^*}^2}{\varepsilon_G}\\
        =& O\Big(h_T^5\log T + \frac{h_T^6\log T}{\varepsilon_G^2}\Big),
    \end{aligned}
    \end{equation}
where the second inequality follows from the fact that truncation parameter $h_t$ is
non-decreasing as well as $h_1 = 2$, and the third inequality follows from the facts that $\sum_{t=1}^Tt^{-1}\le1 + \log T$. The proof is complete. \hfill\qedsymbol

\subsection{Proof of Proposition~\ref{prop:privacy}}
\label{app:proof-privacy}

Consider neighboring datasets $\cD$ and $\cD'$ differing only in record $s$. For any fixed realization of the privatized statistics $\big\{\widetilde \bU_t^{(S)},\widetilde \bU_t^{(b)}, \widetilde G_t\big\}_{t=1}^T$, let $q_\cD$ denote their joint density under $\cD$, and let $q_{\cD,t}$ denote the conditional density at round $t$ given the privatized statistics from rounds $1,\ldots,t-1$. All densities below are evaluated at this same realization.

With the privatized history held fixed, the allocation probabilities, regression coefficients, and noise scales agree under $\cD$ and $\cD'$. Denote $\bD_t=(\bX_t,Z_t,Y_t)$. Since $\bD_t=\bD'_t$ for $t\neq s$, the Laplace mechanism and within-round sequential composition give $q_{\cD,t}=q_{\cD',t}$ for $t\neq s$, and $q_{\cD,s}/q_{\cD',s}\le \exp\{\varepsilon_{S,s}+\varepsilon_{b,s}+\varepsilon_{P,s}\}$. Consequently,
\[
\frac{q_\cD}{q_{\cD'}}=\prod_{t=1}^T\frac{q_{\cD,t}}{q_{\cD',t}}=\frac{q_{\cD,s}}{q_{\cD',s}}\le\exp\{\varepsilon_{S,s}+\varepsilon_{b,s}+\varepsilon_{P,s}\}\le \exp(\varepsilon_{\mathrm{adapt}}).
\]
Thus, the privatized adaptive statistics jointly satisfy $\varepsilon_{\mathrm{adapt}}$-DP, and then part~(i) follows by post-processing.

For the final release, let $q_\cD^{\tau}$ denote the conditional density of $\widetilde{\tau}_T$ defined in \eqref{eq:tilde_tau} given the fixed privatized adaptive statistics, evaluated at the same released value under both datasets. The conditional sensitivity calibration yields $q_\cD^{\tau}/q_{\cD'}^{\tau}\le\exp(\varepsilon_\tau)$ and $\{q_\cD q_\cD^{\tau}\}/\{q_{\cD'}q_{\cD'}^{\tau}\}\le\exp(\varepsilon_{\mathrm{adapt}}+\varepsilon_\tau)$. Then part (ii) follows by post-processing. The proof is complete. \hfill\qedsymbol

\subsection{Proof of Lemma~\ref{lem:sensitivity}}
\noindent(i) Consider two neighboring datasets $\cD$ and $\cD'$ that differ only in the individual data $(\bX_t,Z_t,Y_t)$ at round $t$. Conditional on the privatized history before round $t$, we have $P_t$ and $\bbeta_t(z)$ fixed, where $z\in\{0,1\}$. By the triangle inequality, we obtain
$$
\|\bU_t^{(S)}\|_1=\sum_{i\ge j}|X_{ti}X_{tj}|=\frac{1}{2}(\|\bX_t\|_1^2+\|\bX_t\|_2^2)\le\frac{d+1}{2}C_X^2,
$$
where the inequality follows from Assumption~\ref{ass:XY_new}(i) as well as the fact that $\|\bX_t\|_1\le \sqrt{d}\|\bX_t\|_2$; hence, the $\ell_1$-sensitivity of the Gram-matrix increment $\bU_t^{(S)}$ satisfies $\Delta_{S,t}\le (d+1)C_X^2$.

Next, recall that $\bU_t^{(b)}=\big((\bU_t^{(b,1)})^{\T},(\bU_t^{(b,0)})^{\T}\big)^{\T}\in\eR^{2d}$, where $\bU_t^{(b,1)}=Z_tY_t\bX_t/P_t$ and $\bU_t^{(b,0)}=(1-Z_t)Y_t\bX_t/(1-P_t)$. Since $Z_t\in\{0,1\}$, at most one of the two arm-specific blocks is nonzero, and together with Assumption~\ref{ass:XY_new}(i), it follows that
$$
\|\bU_t^{(b)}\|_1=\|\bU_t^{(b,1)}\|_1+\|\bU_t^{(b,0)}\|_1=|Y_t|\|\bX_t\|_1\Big(\frac{Z_t}{P_t}+\frac{1-Z_t}{1-P_t}\Big)\le\sqrt{d}C_XC_yh_t,
$$
where the inequality follows from the fact that $P_t\in[h_t^{-1},1-h_t^{-1}]$. Consequently, the $\ell_1$-sensitivity of $\bU_t^{(b)}$ satisfies $\Delta_{b,t}\le 2\sqrt{d}C_XC_yh_t$.

Then, since $\bbeta_t(z)$ is fixed conditional on the privatized history, Assumption~\ref{ass:XY_new}(i) gives $|Y_t-\bX_t^\T\bbeta_t(z)| \le C_y+C_X\max_{z\in\{0,1\}} \|\bbeta_t(z)\|_2$. Together with $P_t\in[h_t^{-1},1-h_t^{-1}]$, this implies that $|G_t|\le(C_y+C_X\max_{z\in\{0,1\}} \|\bbeta_t(z)\|_2)^2h_t^3$. Hence the $\ell_1$-sensitivity of $G_t$ satisfies $\Delta_{P,t}\le2(C_y+C_X\max_{z\in\{0,1\}} \|\bbeta_t(z)\|_2)^2h_t^3$.

\noindent(ii) Conditional on the privatized statistics generated before the final release, the absolute value of the $t$-th summand in $\widehat{\tau}_T$ is bounded by
$(C_y+C_X\max_{z\in\{0,1\}} \|\bbeta_t(z)\|_2)h_t$. Since replacing one individual record affects only a single summand, taking the supremum over neighboring records and using the monotonicity of $h_t$ yields $\Delta_\tau\le2(C_y+C_X\max_{t\in[T], z\in\{0,1\}}\|\bbeta_t(z)\|_2)h_T/T.$
The proof is complete. \hfill\qedsymbol

\subsection{Proof of Proposition~\ref{prop:dpnew2}}
\label{supsubsec:propdp2}

We first introduce the following technical
lemmas for the proofs of Propositions~\ref{prop:dpnew2}--\ref{prop:dpnew1}.
\begin{lemma}
\label{lem:bound}
    Under Assumptions~\ref{ass:XY_new}--\ref{ass:prefix_new}, let $\{h_t\}$ and $\{\lambda_t\}$ be deterministic positive non-decreasing sequences.
    For any adaptive allocation sequence with $P_t\in[1/h_t,1-1/h_t]$, the unperturbed ridge coefficients satisfy, for $t\in[T]$ and $z\in\{0,1\}$,
    $$
    \|\bbeta_t(z)\|_2\le K_\lambda h_t,
    $$
    where $K_\lambda:=(c_X^{-1}\vee t_0\lambda_1^{-1})C_XC_y$.
\end{lemma}

\begin{proof}
  At $t=1$, $\bbeta_1(z)=\boldsymbol{0}$ for $z\in\{0,1\}$, so the bound is immediate. We therefore consider $t\ge2$. According to Assumption~\ref{ass:XY_new}, we have $\|\bbb_{t-1}(z)\|_2\le C_XC_y\sum_{s=1}^{t-1}h_s\le C_XC_y(t-1)h_{t-1}$, which follows from the fact that $P_t\in[1/h_t,1-1/h_t]$ and the monotonicity of truncation parameter $\{h_t\}$. Since $\bS_{t-1}+\lambda_t\bI_d$ is positive definite, it follows that
  $$
  \{\lambda_t+\lambda_{\min}(\bS_{t-1})\}\|\bbeta_t(z)\|_2^2\le \bbeta_t(z)^\T \bbb_{t-1}(z)\le\|\bbeta_t(z)\|_2\|\bbb_{t-1}(z)\|_2,
  $$
  where the first inequality follows from the fact that $\{\lambda_t+\lambda_{\min}(\bS_{t-1})\}\|\bbeta_t(z)\|_2^2\le\bbeta_t(z)^\T(\bS_{t-1}+\lambda_t\bI_d)\bbeta_t(z)$ and the second inequality follows from the Cauchy–Schwarz inequality. Consequently,
  \begin{equation}
  \label{eq:propnew-1}
       \|\bbeta_t(z)\|_2\le\frac{\|\bbb_{t-1}(z)\|_2}{\{\lambda_t+\lambda_{\min}(\bS_{t-1})\}}\le\frac{C_XC_y(t-1)h_{t-1}}{\{\lambda_t+\lambda_{\min}(\bS_{t-1})\}}.
  \end{equation}
  If $t-1\ge t_0$, according to Assumption~\ref{ass:prefix_new}, we have $\lambda_{\min}(\bS_{t-1})\ge(t-1)c_X$. Thus
  $$
  \|\bbeta_t(z)\|_2\le\frac{C_XC_y(t-1)h_{t-1}}{\{\lambda_t+(t-1)c_X\}}\le\frac{C_XC_y}{c_X}h_t.
  $$
  If $t-1<t_0$, then \eqref{eq:propnew-1} gives
  $$
  \|\bbeta_t(z)\|_2\le \frac{C_XC_y(t-1)h_{t-1}}{\{\lambda_t+\lambda_{\min}(\bS_{t-1})\}}\le \frac{C_XC_yt_0h_{t-1}}{\lambda_t}\le \frac{C_XC_yt_0h_t}{\lambda_1},
  $$
  which completes the proof.
\end{proof}

\begin{lemma}
\label{lem:dpmom}
    Suppose that Assumptions~\ref{ass:XY_new}--\ref{ass:prefix_new} hold, $\{h_t\}$ is positive and non-decreasing, and $\{\lambda_t\}$ is chosen according to \eqref{eq:spectral-ridge} with a fixed $\lambda>0$.
    Let $\varepsilon_{b,t}\equiv\varepsilon_b>0$ and $\varepsilon_{S,t}\equiv\varepsilon_S>0$. Then, for every $t\ge2$,\\
    (i) for $\bbeta_t^{\mathrm{np}}(z)=(\bS_{t-1}+\lambda \bI_d)^{-1}\bbb_{t-1}(z)$ computed along the DP-ANA allocation sequence, we have, for $z\in\{0,1\}$ ,
    \begin{align*}
    \Big(\eE\|\bbeta_t(z)-\bbeta_t^{\mathrm{np}}(z)\|_2^4\Big)^{1/4}\le \frac{K_{\beta}h_t}{\sqrt{t-1}};
\end{align*}
    (ii) If additionally $\varepsilon_{P,t}\equiv\varepsilon_P>0$, the private gradient estimator satisfies
    \begin{align*}
    \eE(\widetilde G_t^2)\le&2\Big(h_t^5+\frac{4h_t^6}{\varepsilon_P^2}\Big)\Big(C_y+C_XK_\lambda h_t+\frac{\sqrt[4]{2}C_XK_{\beta}h_t}{\sqrt{t-1}}\Big)^4,\\
\eE|\widetilde G_t|\le&2\Big(h_t^2+\frac{h_t^3}{\varepsilon_P}\Big)\Big(C_y+C_XK_\lambda h_t+\frac{\sqrt[4]{2}C_XK_{\beta}h_t}{\sqrt{t-1}}\Big)^2.
    \end{align*}
Here $K_\lambda$ is defined in Lemma~\ref{lem:bound} with $
\lambda_1=\lambda$, and
$$
K_\beta:=4dK_\lambda\Big(\frac{1}{\varepsilon_b}+\frac{C_XK_\lambda (d+1)}{C_y\varepsilon_S}\Big)\Big(\sqrt[4]{4!}+\frac{2\sqrt[4]{12!}C_X^3K_\lambda d^2(d+1)^2}{\lambda C_y\varepsilon_S^2}\Big).
$$
\end{lemma}
\begin{proof}
(i) Following the proof of Lemma~\ref{lem:bound}, we have $\lambda_{\min}(\bS_{t-1}+\lambda\bI_d)\ge C_XC_y(t-1)/K_\lambda$. Since $\|(\widetilde{\bS}_{t-1}+\lambda_t\bI_d)^{-1}\|=\{\lambda_{\min}(\widetilde{\bS}_{t-1}+\lambda_t\bI_d)\}^{-1}$, we bound the minimum eigenvalue by considering two cases. When
$\|\widetilde{\bS}_{t-1}-\bS_{t-1}\|
\le C_XC_y(t-1)/(2K_\lambda)$, Weyl's inequality \citep[Theorem 4.3.1]{horn2013matrix} gives
$$
\lambda_{\min}(\widetilde{\bS}_{t-1}+\lambda_t\bI_d)
\ge
\lambda_{\min}(\bS_{t-1}+\lambda\bI_d)
-\|\widetilde{\bS}_{t-1}-\bS_{t-1}\|
\ge
\frac{C_XC_y(t-1)}{2K_\lambda}.
$$
When $\|\widetilde{\bS}_{t-1}-\bS_{t-1}\|> C_XC_y(t-1)/(2K_\lambda)$, the adjustment in \eqref{eq:spectral-ridge} ensures that
\begin{align*}
\lambda_{\min}(\widetilde{\bS}_{t-1}+\lambda_t\bI_d)\ge\lambda\ge\frac{\lambda C_X^2C_y^2(t-1)^2}{4K_\lambda^2\|\widetilde{\bS}_{t-1}-\bS_{t-1}\|^2}.
\end{align*}
Combining the two cases yields
\begin{align}
\|(\widetilde{\bS}_{t-1}+\lambda_t\bI_d)^{-1}\|\le{}&\frac{2K_\lambda}{C_XC_y(t-1)}+\frac{4K_\lambda^2\|\widetilde{\bS}_{t-1}-\bS_{t-1}\|^2}{\lambda C_X^2C_y^2(t-1)^2}.
\label{eq:dp_inverse_bound}
\end{align}

By the definitions of the regression coefficients, \eqref{eq:dp_inverse_bound}, and Lemma~\ref{lem:bound}, we derive the following upper bound:
\begin{equation}
\begin{aligned}
&\|\bbeta_t(z)-\bbeta_t^{\mathrm{np}}(z)\|_2\\
\le{}&\Big\{\frac{2K_\lambda}{C_XC_y(t-1)}+\frac{4K_\lambda^2\|\widetilde{\bS}_{t-1}-\bS_{t-1}\|^2}{\lambda C_X^2C_y^2(t-1)^2}\Big\}\Big(\|\widetilde{\bbb}_{t-1}(z)-\bbb_{t-1}(z)\|_2+2K_\lambda h_t\|\widetilde{\bS}_{t-1}-\bS_{t-1}\|
\Big),
\label{eq:dp_coef_bound}
\end{aligned}
\end{equation}
where the inequality follows from the fact that $0\le\lambda_t-\lambda=\max\{0,-\lambda_{\min}(\widetilde{\bS}_{t-1})\}
\le\|\widetilde{\bS}_{t-1}-\bS_{t-1}\|$. Then to prove (i), it remains to bound the moments of the terms on the right-hand side of \eqref{eq:dp_coef_bound}. Fix $t\ge 2$ and let $D_s$ be any coordinate of either regression perturbation at round $s<t$. Conditional on $\cG_{s-1}$, $D_s$ follows a zero-mean Laplace distribution with scale bounded by a deterministic constant $B$. Let $M_n=\sum_{s=1}^n D_s$ and $M_0=0$. By the conditional moments of the Laplace distribution and the binomial expansion, for $1\le n<t$ and $m\ge1$,
\[
\frac{\eE M_n^{2m}}{(2m)!}\le \sum_{j=0}^m B^{2j}\frac{\eE M_{n-1}^{2(m-j)}}{\{2(m-j)\}!}\le \binom{n+m-1}{m}B^{2m}\le n^mB^{2m},
\]
where the second inequality follows by induction on $n$. Taking $n=t-1$ and $k=2m\in\{4,12\}$, it follows from Lemma~\ref{lem:sensitivity}(i) and Minkowski's inequality that
\begin{equation}
\begin{aligned}
\Big(\eE\|\widetilde{\bbb}_{t-1}(z)-\bbb_{t-1}(z)\|_2^k\Big)^{1/k}
\le{}&(k!)^{1/k}\frac{2dC_XC_yh_t\sqrt{t-1}}{\varepsilon_b},
\\
\Big(
\eE\|\widetilde{\bS}_{t-1}-\bS_{t-1}\|^k
\Big)^{1/k}
\le{}&
(k!)^{1/k}
\frac{d(d+1)C_X^2\sqrt{t-1}}{\varepsilon_S},
\label{eq:dp_noise_moments}
\end{aligned}
\end{equation}
where we use the monotonicity of $h_t$ and bound the spectral norm by the Frobenius norm. Expanding the product in \eqref{eq:dp_coef_bound} gives two linear and two cubic terms in the perturbations.
The linear terms are controlled by the fourth-moment bounds in \eqref{eq:dp_noise_moments}.
For the cubic terms, H\"older's inequality with exponents $3/2$ and $3$ gives
\begin{align*}
\Big(\eE\|\widetilde{\bS}_{t-1}-\bS_{t-1}\|^8\|\widetilde{\bbb}_{t-1}(z)-\bbb_{t-1}(z)\|_2^4\Big)^{1/4}
\le
\Big(\eE\|\widetilde{\bS}_{t-1}-\bS_{t-1}\|^{12}\Big)^{1/6}\Big(\eE\|\widetilde{\bbb}_{t-1}(z)-\bbb_{t-1}(z)\|_2^{12}\Big)^{1/12},
\end{align*}
while the remaining cubic term is controlled directly by the twelfth moment of the Gram perturbation.
Thus, applying Minkowski's inequality to
\eqref{eq:dp_coef_bound} and substituting
\eqref{eq:dp_noise_moments}, we obtain
\[
\Big(\eE\|\bbeta_t(z)-\bbeta_t^{\mathrm{np}}(z)\|_2^4\Big)^{1/4}\le \frac{K_\beta h_t}{\sqrt{t-1}}.
\]

(ii) Conditional on $\cG_{t-1}$, the coefficients $\bbeta_t(z)$ and the allocation probability $P_t$ are fixed. By the definition of $G_t$, the truncation of $P_t$, and the noise calibration in Lemma~\ref{lem:sensitivity}, we have
\begin{align*}
\eE(\widetilde G_t^2\mid\cG_{t-1})
={}&\eE(G_t^2\mid\cG_{t-1})+\eE\big\{(\xi_t^{(P)})^2\mid\cG_{t-1}\big\}\le{}2\Big(h_t^5+\frac{4h_t^6}{\varepsilon_P^2}\Big)\Big(C_y+C_X\max_{z\in\{0,1\}}\|\bbeta_t(z)\|_2\Big)^4,
\\
\eE(|\widetilde G_t|\mid\cG_{t-1})\le{}&\eE(|G_t|\mid\cG_{t-1})+\eE(|\xi_t^{(P)}|\mid\cG_{t-1})\le{}2\Big(h_t^2+\frac{h_t^3}{\varepsilon_P}\Big)\Big(C_y+C_X\max_{z\in\{0,1\}}\|\bbeta_t(z)\|_2\Big)^2,
\end{align*}
where the equality follows from  $\eE(G_t\xi_t^{(P)}|\cG_{t-1})=0$, and the inequalities follow from the fact that $|y_t(z)-\bX_t^\T\bbeta_t(z)|\le C_y+C_X\|\bbeta_t(z)\|_2$. By part (i), Minkowski's inequality, and
Lemma~\ref{lem:bound}, we further obtain
\begin{align*}
\Big\{\eE\Big(C_y+C_X\max_{z\in\{0,1\}}\|\bbeta_t(z)\|_2\Big)^4\Big\}^{1/4}
\le{}&
C_y+C_XK_\lambda h_t+C_X\Big(\sum_{z\in\{0,1\}}\eE\|\bbeta_t(z)-\bbeta_t^{\mathrm{np}}(z)\|_2^4\Big)^{1/4}
\\
\le{}&
C_y+C_XK_\lambda h_t
+\frac{\sqrt[4]{2}C_XK_\beta h_t}{\sqrt{t-1}}.
\end{align*}
Taking expectations in the conditional bounds above and using
\[
\eE\Big(C_y+C_X\max_{z\in\{0,1\}}\|\bbeta_t(z)\|_2\Big)^2
\le
\Big\{\eE\Big(C_y+C_X\max_{z\in\{0,1\}}\|\bbeta_t(z)\|_2\Big)^4\Big\}^{1/2},
\]
which follows from the Cauchy-Schwarz inequality, gives the two
bounds in (ii).
\end{proof}

We are now ready to prove Proposition~\ref{prop:dpnew2}. Let $\bbeta_t^{\mathrm{np}}(z)$ be the auxiliary coefficients defined in Lemma~\ref{lem:dpmom}(i). Adding and subtracting the prediction loss evaluated at $\bbeta_t^{\mathrm{np}}(1)$ and $\bbeta_t^{\mathrm{np}}(0)$, we obtain
\begin{equation}
\label{eq:dp_pred_decomp}
\begin{aligned}
\cR_T^{(\beta)}=&\sum_{t=1}^T\big\{r_t(\bbeta_t(1),\bbeta_t(0))-r_t(\bbeta_t^{\mathrm{np}}(1),\bbeta_t^{\mathrm{np}}(0))\big\}\\&+\sum_{t=1}^T\big\{r_t(\bbeta_t^{\mathrm{np}}(1),\bbeta_t^{\mathrm{np}}(0))-r_t(\bbeta^*(1),\bbeta^*(0))\big\}.
\end{aligned}
\end{equation}
We first consider the second term in
\eqref{eq:dp_pred_decomp}.
Since $P_t$ is $\cG_{t-1}$-measurable and satisfies $P_t\in[h_t^{-1},1-h_t^{-1}]$, the proof of Proposition~\ref{prop:new2} applies to the auxiliary coefficients with the fixed $\lambda$. Therefore,
\begin{equation}
\label{eq:dp_pred_nonprivate}
\begin{aligned}
&\eE\sum_{t=1}^T\big\{r_t(\bbeta_t^{\mathrm{np}}(1),\bbeta_t^{\mathrm{np}}(0))-r_t(\bbeta^*(1),\bbeta^*(0))\big\}\\\le& d\kappa_E^2(C_y+2C_XK_\lambda)^2h_T^2
\log\Big(\frac{\lambda+TC_X^2/d}{\lambda}\Big)+4\kappa_E^2C_\beta^2\lambda,
\end{aligned}
\end{equation}
where $\kappa_E:=\sqrt{\cE(0)/\cE(1)}\vee
\sqrt{\cE(1)/\cE(0)}$ and $K_\lambda$ is defined in Lemma~\ref{lem:bound} with $\lambda_1=\lambda$.

It remains to control the first term in \eqref{eq:dp_pred_decomp}. At $t=1$, both coefficient sequences are initialized at $\boldsymbol{0}$, so their prediction losses coincide. For $t\ge2$, Lemma~\ref{lem:dpmom}(i) and the Cauchy-Schwarz inequality give, for $z\in\{0,1\}$,
\begin{align*}
\eE\|\bbeta_t(z)-\bbeta_t^{\mathrm{np}}(z)\|_2\le&\Big(\eE\|\bbeta_t(z)-\bbeta_t^{\mathrm{np}}(z)\|_2^4\Big)^{1/4}\le\frac{K_\beta h_t}{\sqrt{t-1}},
\\
\eE\|\bbeta_t(z)-\bbeta_t^{\mathrm{np}}(z)\|_2^2\le&\Big(\eE\|\bbeta_t(z)-\bbeta_t^{\mathrm{np}}(z)\|_2^4\Big)^{1/2}\le\frac{K_\beta^2h_t^2}{t-1}.
\end{align*}
By the definition of $r_t$, expanding the difference of the squared residuals and applying Lemma~\ref{lem:bound} yields
\begin{equation}
\label{eq:dp_pred_perturbation}
\begin{aligned}
\eE\big|
r_t(\bbeta_t(1),\bbeta_t(0))-r_t(\bbeta_t^{\mathrm{np}}(1),\bbeta_t^{\mathrm{np}}(0))\big|
\le&4\kappa_E^2C_X(C_y+C_XK_\lambda h_t)
\sum_{z\in\{0,1\}}\eE\|\bbeta_t(z)-\bbeta_t^{\mathrm{np}}(z)\|_2
\\&+2\kappa_E^2C_X^2\sum_{z\in\{0,1\}}\eE\|\bbeta_t(z)-\bbeta_t^{\mathrm{np}}(z)\|_2^2
\\\le&\frac{8\kappa_E^2C_XK_\beta h_t(C_y+C_XK_\lambda h_t)}{\sqrt{t-1}}+\frac{4\kappa_E^2C_X^2K_\beta^2h_t^2}{t-1},
\end{aligned}
\end{equation}
where the first inequality follows from the fact that $\|\bX_t\|_2\le C_X$, $|y_t(z)-\bX_t^\T\bbeta_t^{\mathrm{np}}(z)|\le C_y+C_XK_\lambda h_t$, and the second inequality follows from the moment bounds derived from Lemma~\ref{lem:dpmom}(i).

Combining \eqref{eq:dp_pred_decomp}--
\eqref{eq:dp_pred_perturbation} and noting that the prediction loss difference vanishes at $t=1$, we obtain
\begin{equation}
\label{eq:dp_pred_final}
\begin{aligned}
&\eE(\cR_T^{(\beta)})\\\le&d\kappa_E^2(C_y+2C_XK_\lambda)^2h_T^2\log\Big(\frac{\lambda+TC_X^2/d}{\lambda}\Big)+4\kappa_E^2C_\beta^2\lambda+8\kappa_E^2C_XK_\beta\sum_{t=2}^T\frac{h_t(C_y+C_XK_\lambda h_t)}{\sqrt{t-1}}
\\&+4\kappa_E^2C_X^2K_\beta^2\sum_{t=2}^T\frac{h_t^2}{t-1}
\\
\le&d\kappa_E^2(C_y+2C_XK_\lambda)^2h_T^2
\log\Big(\frac{\lambda+TC_X^2/d}{\lambda}\Big)+16\kappa_E^2C_XK_\beta h_T(C_y+C_XK_\lambda h_T)\sqrt T
\\&+4\kappa_E^2C_\beta^2\lambda+4\kappa_E^2C_X^2K_\beta^2h_T^2(1+\log T)
\\=&O\Bigg(h_T^2\log(\lambda+T)+\lambda+\Big(1+\frac{1}{\varepsilon_S^2}\Big)\Big(\frac{1}{\varepsilon_b}+\frac{1}{\varepsilon_S}\Big)h_T^2\sqrt T+
\Big(1+\frac{1}{\varepsilon_S^2}\Big)^2
\Big(\frac{1}{\varepsilon_b}+\frac{1}{\varepsilon_S}\Big)^2
h_T^2(1+\log T)
\Bigg),
\end{aligned}
\end{equation}
where the second inequality follows from the monotonicity of $h_t$ and the standard bounds $\sum_{t=2}^T(t-1)^{-1/2}\le2\sqrt T$ and $\sum_{t=2}^T(t-1)^{-1}\le1+\log T$.
This completes the proof. \hfill\qedsymbol

\subsection{Proof of Proposition~\ref{prop:dpnew1}}
\label{supsubsec:propdp1}

By Assumption~\ref{ass:XY_new}, we have $\cE(z)\in[c_E,C_y]$, where the upper bound follows from the fact that $\bbeta^*(z)$ minimizes the full-sample squared prediction loss. By the definition of $P^*$, $P^*\in[h_t^{-1},1-h_t^{-1}]$ for $t\ge t_p^*$, where $t_p^*$ is the smallest integer such that $h_{t_p^*}\ge1+C_y/c_E$.

Since $P_{t+1}$ is projected onto $[h_{t+1}^{-1},1-h_{t+1}^{-1}]$, proceeding as in the proof of Proposition~\ref{prop:new1} gives
\begin{equation*}
\begin{aligned}
    \widetilde{G}_t(P_t - P^*) \leq \frac{1}{2\eta_t}\{(P_t - P^*)^2 - (P_{t+1}-P^*)^2\} + \frac{\eta_t}{2}\widetilde{G}_t^2 + I(t \leq t_p^*)\Big(\frac{1}{\eta_th_t} + \frac{|\widetilde{G}_t|}{h_t}\Big).
\end{aligned}
\end{equation*}
Since $\eE(\xi_t^{(P)}\mid\cG_{t-1})=0$,
the definition of $G_t$ implies $
\eE(\widetilde G_t\mid\cG_{t-1})=\eE(G_t\mid\cG_{t-1})=q_t'(P_t).$ Taking expectations in the projection inequality and using the conditional unbiasedness of $\widetilde G_t$ and the convexity of $q_t$ gives
\begin{equation}
\label{eq:propnew3-2}
    \eE\{q_t(P_t)-q_t(P^*)\}\le\frac{1}{2\eta_t}\{\eE(P_t - P^*)^2 - \eE(P_{t+1}-P^*)^2\}+ \frac{\eta_t}{2}\eE(\widetilde G_t^2)+I(t \leq t_p^*)\Big(\frac{1}{\eta_th_t} +\frac{\eE|\widetilde G_t|}{h_t}\Big).
\end{equation}
Summing \eqref{eq:propnew3-2} over $t\in[T]$ gives
\begin{equation}
\label{eq:prob-regret-explicit}
\begin{aligned}
\eE(\cR_T^{(p)})
\le&\frac{\sqrt T}{2C_\eta}+\frac{C_\eta}{2}\sum_{t=1}^T\frac{\eE(\widetilde G_t^2)}{\sqrt t}+\sum_{t=1}^T I(t\le t_p^*)\Big(\frac{\sqrt t}{C_\eta h_t}
+\frac{\eE|\widetilde G_t|}{h_t}\Big),
\end{aligned}
\end{equation}
where the inequality follows from $\eta_t=C_\eta t^{-1/2}$ and $(P_t-P^*)^2\le1$.

We next bound the two sums in
\eqref{eq:prob-regret-explicit}.
For $t\ge2$, we apply Lemma~\ref{lem:dpmom}(ii). At $t=1$, $\bbeta_1(z)=\boldsymbol{0}$,
and the same conditional moment calculations give $\eE(\widetilde G_1^2)
\le2C_y^4(h_1^5+4h_1^6/\varepsilon_P^2\Big)$ and $\eE|\widetilde G_1|\le2C_y^2(h_1^2+h_1^3/\varepsilon_P)$. Using $(a+b)^4\le a^4+15(a^3b+b^4)$ for $a,b\ge0$ and the monotonicity of $h_t$, we obtain
\begin{equation*}
\begin{aligned}
\frac{C_\eta}{2}\sum_{t=1}^T\frac{\eE(\widetilde G_t^2)}{\sqrt t}\le{}&
C_\eta\Big(h_T^5+\frac{4h_T^6}{\varepsilon_P^2}\Big)\Bigg\{(C_y+C_XK_\lambda h_T)^4\sum_{t=1}^T\frac{1}{\sqrt t}+30C_X^4K_\beta^4h_T^4\sum_{t=2}^T\frac{1}{\sqrt t(t-1)^2}
\\&+15\sqrt[4]{2}C_XK_\beta h_T(C_y+C_XK_\lambda h_T)^3\sum_{t=2}^T\frac{1}{\sqrt{t(t-1)}}\Bigg\}
\\
\le{}&C_\eta\Big(h_T^5+\frac{4h_T^6}{\varepsilon_P^2}\Big)\Big\{2(C_y+C_XK_\lambda h_T)^4\sqrt T+5\pi^2C_X^4K_\beta^4h_T^4\\&+15\sqrt[4]{2}C_XK_\beta h_T(C_y+C_XK_\lambda h_T)^3(1+\log T)\Big\},
\end{aligned}
\end{equation*}
where the last inequality follows from $\sum_{t=1}^T t^{-1/2}\le2\sqrt T$, $\sum_{t=2}^T\{t(t-1)\}^{-1/2}\le1+\log T$, and $\sum_{t=2}^T t^{-1/2}(t-1)^{-2}\le\pi^2/6$. For the sum of the initial period, we obtain
\begin{align*}
\sum_{t=1}^T I(t\le t_p^*)\Big(\frac{\sqrt t}{C_\eta h_t}+\frac{\eE|\widetilde G_t|}{h_t}\Big)\le{}&\frac{1}{2C_\eta}\sum_{t=1}^{t_p^*}\sqrt t+4t_p^*
\Big(h_{t_p^*}+\frac{h_{t_p^*}^2}{\varepsilon_P}\Big)
(C_y+C_XK_\lambda h_{t_p^*})^2
\\
&+
4\sqrt2 C_X^2K_\beta^2h_{t_p^*}^2
\Big(h_{t_p^*}+\frac{h_{t_p^*}^2}{\varepsilon_P}\Big)
\sum_{t=2}^{t_p^*}\frac{1}{t-1}
\\
\le{}&
\frac{(t_p^*+1)^{3/2}}{2C_\eta}
+
4t_p^*
\Big(h_{t_p^*}+\frac{h_{t_p^*}^2}{\varepsilon_P}\Big)
(C_y+C_XK_\lambda h_{t_p^*})^2
\\
&+
4\sqrt2 C_X^2K_\beta^2h_{t_p^*}^2
\Big(h_{t_p^*}+\frac{h_{t_p^*}^2}{\varepsilon_P}\Big)
(1+\log t_p^*),
\end{align*}
where the first inequality follows from $h_t\ge2$ and the monotonicity
of $h_t$, and the second inequality follows from the standard bounds $\sum_{t=1}^{t_p^*}\sqrt t\le(t_p^*+1)^{3/2}$ and $\sum_{t=2}^{t_p^*}(t-1)^{-1}\le1+\log t_p^*$. Substituting these bounds into
\eqref{eq:prob-regret-explicit} yields
\begin{equation}
\label{eq:prob-regret-explicit-final}
\begin{aligned}
&\eE(\cR_T^{(p)})\\
\le{}&\frac{\sqrt T}{2C_\eta}+2C_\eta(C_y+C_XK_\lambda h_T)^4\Big(h_T^5+\frac{4h_T^6}{\varepsilon_P^2}\Big)\sqrt T+5\pi^2C_\eta C_X^4K_\beta^4h_T^4
\Big(h_T^5+\frac{4h_T^6}{\varepsilon_P^2}\Big)
\\
&+15\sqrt[4]{2}C_\eta C_XK_\beta h_T(C_y+C_XK_\lambda h_T)^3\Big(h_T^5+\frac{4h_T^6}{\varepsilon_P^2}\Big)(1+\log T)+\frac{(t_p^*+1)^{3/2}}{2C_\eta}
\\
&+4t_p^*\Big(h_{t_p^*}+\frac{h_{t_p^*}^2}{\varepsilon_P}\Big)(C_y+C_XK_\lambda h_{t_p^*})^2+4\sqrt2 C_X^2K_\beta^2h_{t_p^*}^2\Big(h_{t_p^*}+\frac{h_{t_p^*}^2}{\varepsilon_P}\Big)
(1+\log t_p^*)
\\
={}&O\Big(h_T^9\sqrt T+\frac{h_T^{10}\sqrt T}{\varepsilon_P^2}+\Big\{\Big(1+\frac{1}{\varepsilon_S^2}\Big)\Big(\frac{1}{\varepsilon_b}+\frac{1}{\varepsilon_S}\Big)+\Big(1+\frac{1}{\varepsilon_S^2}\Big)^4\Big(\frac{1}{\varepsilon_b}+\frac{1}{\varepsilon_S}\Big)^4\Big\}\Big(h_T^9+\frac{h_T^{10}}{\varepsilon_P^2}\Big)(1+\log T)\Big)
\end{aligned}
\end{equation}
where the equality follows from the definition of $K_\beta$, inequalities $K_\beta^2\le K_\beta+K_\beta^4$ and $\varepsilon_P^{-1}\le1+\varepsilon_P^{-2}$, and the fact that $t_p^*$ and $h_{t_p^*}$ are fixed constants independently of $T$ and the privacy budgets. This completes the proof. \hfill\qedsymbol

\subsection{Proof of Theorem~\ref{thm:dpnew}}
By the decomposition in \eqref{eq:decomposition} and the explicit bounds established in the proofs of Propositions~\ref{prop:dpnew2}--\ref{prop:dpnew1} in Sections~\ref{supsubsec:propdp2}--\ref{supsubsec:propdp1}, we have
\begin{equation}
\label{eq:dp_total_final}
\begin{aligned}
\eE(\cR_T)
=&\eE(\cR_T^{(p)})+\eE(\cR_T^{(\beta)})
\\\le&\frac{\sqrt T}{2C_\eta}+2C_\eta(C_y+C_XK_\lambda h_T)^4\Big(h_T^5+\frac{4h_T^6}{\varepsilon_P^2}\Big)\sqrt T+5\pi^2C_\eta C_X^4K_\beta^4h_T^4\Big(h_T^5+\frac{4h_T^6}{\varepsilon_P^2}\Big)
\\
&+15\sqrt[4]{2}C_\eta C_XK_\beta h_T(C_y+C_XK_\lambda h_T)^3\Big(h_T^5+\frac{4h_T^6}{\varepsilon_P^2}\Big)(1+\log T)+\frac{(t_p^*+1)^{3/2}}{2C_\eta}
\\&+4t_p^*\Big(h_{t_p^*}+\frac{h_{t_p^*}^2}{\varepsilon_P}\Big)(C_y+C_XK_\lambda h_{t_p^*})^2+4\sqrt2 C_X^2K_\beta^2h_{t_p^*}^2\Big(h_{t_p^*}+\frac{h_{t_p^*}^2}{\varepsilon_P}\Big)(1+\log t_p^*)
\\&+d\kappa_E^2(C_y+2C_XK_\lambda)^2h_T^2\log\Big(\frac{\lambda+TC_X^2/d}{\lambda}\Big)+16\kappa_E^2C_XK_\beta h_T(C_y+C_XK_\lambda h_T)\sqrt T\\&+4\kappa_E^2C_\beta^2\lambda+4\kappa_E^2C_X^2K_\beta^2h_T^2(1+\log T)
\\=&O\Bigg(h_T^9\sqrt T+h_T^2\log(\lambda+T)+\lambda+\frac{h_T^{10}\sqrt T}{\varepsilon_P^2}+\Big(1+\frac{1}{\varepsilon_S^2}\Big)\Big(\frac{1}{\varepsilon_b}+\frac{1}{\varepsilon_S}\Big)h_T^2\sqrt T
\\&+
\Big\{\Big(1+\frac{1}{\varepsilon_S^2}\Big)\Big(\frac{1}{\varepsilon_b}+\frac{1}{\varepsilon_S}\Big)+\Big(1+\frac{1}{\varepsilon_S^2}\Big)^4\Big(\frac{1}{\varepsilon_b}+\frac{1}{\varepsilon_S}\Big)^4\Big\}\Big(h_T^9+\frac{h_T^{10}}{\varepsilon_P^2}\Big)(1+\log T)\Bigg),
\end{aligned}
\end{equation}
where $K_\lambda$ and $K_\beta$ are defined in Lemmas~\ref{lem:bound}--\ref{lem:dpmom}, $\kappa_E$ is defined in Proposition~\ref{prop:new2}, and $t_p^*$ is defined in the proof of Proposition~\ref{prop:dpnew1}. The final equality follows from the bounds established in Sections~\ref{supsubsec:propdp2}--\ref{supsubsec:propdp1}, with the term $K_\beta^2h_T^2(1+\log T)$ absorbed using $K_\beta^2\le K_\beta+K_\beta^4$ and $h_T\ge2$. This completes the proof. \hfill\qedsymbol

\subsection{Proof of Corollary~\ref{cor:dp}}
Since $\varepsilon_P$, $\varepsilon_b$, and $\varepsilon_S$ are constants independent of $T$,  Theorem~\ref{thm:dpnew} yields
$$
\eE(\cR_T)
=O\Big(h_T^{10}\sqrt T+h_T^2\log(\lambda+T)+\lambda\Big).
$$
Under the condition $h_t=O(\log t)$, we have $h_T^{10}\sqrt T=o(T)$ and $h_T^2\log(\lambda+T)=o(T)$. Consequently, $\limsup_{T\to\infty}\eE(\cR_T)/T\le0$. Together with Assumption~\ref{ass:RT}, which gives that $\lim\inf_{T\to\infty} \eE(\cR_T)/T\ge 0$, we conclude that $\eE(\cR_T)=o(T).$ The variance-regret relationship in \eqref{eq:variance-regret} then yields $T \cdot \var(\widehat{\tau}_T) \to \varsigma_*^2$ as $T\to\infty.$

Further, for the public release scenario, recall that $\widetilde{\tau}_T=\widehat{\tau}_T+\xi^{(\tau)}$ in Section~\ref{subsec:dp_X}.
Since $\xi^{(\tau)}\mid\cG_T\sim \operatorname{Lap}(\Delta_\tau/\varepsilon_\tau)$ and $\widehat{\tau}_T$ is $\cG_T$-measurable, we have $\operatorname{Cov}(\widehat{\tau}_T,\xi^{(\tau)})=0$ and $\operatorname{Var}(\xi^{(\tau)}) =2\eE(\Delta_\tau^2)/\varepsilon_\tau^2$.
By Lemma~\ref{lem:sensitivity}, $\eE(\Delta_\tau^2)\le4h_T^2\eE\Big(C_y+C_X\max_{t\in[T],z\in\{0,1\}}\|\bbeta_t(z)\|_2\Big)^2/T^2$. It therefore remains to bound the expectation. By the Cauchy-Schwarz inequality and Lemma~\ref{lem:dpmom}(i), we obtain that
\begin{align*}
\eE\max_{t\in[T],z\in\{0,1\}}\|\bbeta_t(z)-\bbeta_t^{\mathrm{np}}(z)\|_2^2
\le&\Big\{\sum_{t=2}^T\sum_{z\in\{0,1\}}\eE\|\bbeta_t(z)-\bbeta_t^{\mathrm{np}}(z)\|_2^4\Big\}^{1/2}
\\
\le&\Big\{2K_\beta^4h_T^4\sum_{t=2}^T\frac{1}{(t-1)^2}\Big\}^{1/2}\le\frac{\pi}{\sqrt3}K_\beta^2h_T^2,
\end{align*}
where the first inequality follows from $\bbeta_1(z)=\bbeta_1^{\mathrm{np}}(z)=\boldsymbol{0}$, the monotonicity of $h_t$, and $\sum_{t=2}^T(t-1)^{-2}\le\pi^2/6$.
Applying Minkowski's inequality and Lemma~\ref{lem:bound} further gives
\begin{align*}
\Big\{
\eE\Big(C_y+C_X\max_{t\in[T],z\in\{0,1\}}\|\bbeta_t(z)\|_2\Big)^2\Big\}^{1/2}\le&C_y+C_XK_\lambda h_T+C_X\Big\{\eE\max_{t\in[T],z\in\{0,1\}}\|\bbeta_t(z)-\bbeta_t^{\mathrm{np}}(z)\|_2^2\Big\}^{1/2}
\\\le&C_y+C_XK_\lambda h_T+\sqrt[4]{\frac{\pi^2}{3}}C_XK_\beta h_T.
\end{align*}
These bounds finally yield
\begin{align*}
0\le&T\cdot\operatorname{Var}(\widetilde{\tau}_T)-T\cdot\operatorname{Var}(\widehat{\tau}_T)=\frac{2T\eE(\Delta_\tau^2)}{\varepsilon_\tau^2}\le\frac{8h_T^2}{T\varepsilon_\tau^2}\Big(C_y+C_XK_\lambda h_T+\sqrt[4]{\frac{\pi^2}{3}}C_XK_\beta h_T\Big)^2=o(1),
\end{align*}
where the last equality follows from the fact that privacy budgets are independent of $T$ as well as $h_T=O(\log T)$.
Together with $T\cdot\operatorname{Var}(\widehat{\tau}_T)\to\varsigma_*^2$, it follows that $T\cdot \operatorname{Var}(\widetilde{\tau}_T)\to\varsigma_*^2$ as $T\to\infty$.
This completes the proof. \hfill\qedsymbol

\subsection{Proof of Corollary~\ref{cor:beta-consistency}}

Fix $z\in\{0,1\}$ and let $\bbeta_t^{\mathrm{np}}(z)$ be the auxiliary coefficients defined in Lemma~\ref{lem:dpmom}(i). By simple calculations, we obtain
\begin{equation}
\label{eq:dp_coef_consistency_decomp}
\eE\|\bbeta_{T+1}(z)-\bbeta^*(z)
\|_2^2\le2\eE\|\bbeta_{T+1}(z)-\bbeta_{T+1}^{\mathrm{np}}(z)\|_2^2+2\eE\|\bbeta_{T+1}^{\mathrm{np}}(z)-\bbeta^*(z)\|_2^2.
\end{equation}

For the first term, the Cauchy-Schwarz inequality and Lemma~\ref{lem:dpmom}(i) give
\begin{equation}
\label{eq:dp_coef_consistency_noise}
\begin{aligned}
\eE\|\bbeta_{T+1}(z)-\bbeta_{T+1}^{\mathrm{np}}(z)\|_2^2\le&\Big(\eE\|\bbeta_{T+1}(z)-\bbeta_{T+1}^{\mathrm{np}}(z)\|_2^4\Big)^{1/2}
\le\frac{K_\beta^2h_{T+1}^2}{T}.
\end{aligned}
\end{equation}
We next control the second term in
\eqref{eq:dp_coef_consistency_decomp}. By the definitions of the unperturbed IPW statistics,
\begin{align*}
\eE\Big\|\bbb_T(1)-\sum_{t=1}^T\bX_ty_t(1)\Big\|_2^2
=&
\sum_{t=1}^T\eE\Big\{\|\bX_ty_t(1)\|_2^2\frac{1-P_t}{P_t}\Big\}\le C_X^2C_y^2\sum_{t=1}^Th_t\le C_X^2C_y^2Th_T,
\\
\eE\Big\|\bbb_T(0)-\sum_{t=1}^T\bX_ty_t(0)\Big\|_2^2=&\sum_{t=1}^T\eE\Big\{\|\bX_ty_t(0)\|_2^2\frac{P_t}{1-P_t}\Big\}\le C_X^2C_y^2\sum_{t=1}^Th_t
\le C_X^2C_y^2Th_T,
\end{align*}
where the equalities follow from the orthogonality of the martingale differences with respect to $\{\cG_t\}$, the first inequalities use Assumption~\ref{ass:XY_new} and the truncation of $P_t$, and the second inequalities follow from the monotonicity of $h_t$. Since $\bbeta^*(z)$ minimizes the full-sample squared prediction loss, the normal equations give $\bS_T\bbeta^*(z)=\sum_{t=1}^T\bX_ty_t(z)$. Together with $(\bS_T+\lambda\bI_d)\bbeta_{T+1}^{\mathrm{np}}(z)=\bbb_T(z)$,
this yields
$$
\bbeta_{T+1}^{\mathrm{np}}(z)-\bbeta^*(z)=(\bS_T+\lambda\bI_d)^{-1}\Big\{\bbb_T(z)-\sum_{t=1}^T\bX_ty_t(z) -\lambda\bbeta^*(z) \Big\}.
$$
By Assumption~\ref{ass:prefix_new}, $\|(\bS_T+\lambda\bI_d)^{-1}\|\le(c_XT)^{-1}$ for $T\ge t_0$. Therefore,
\begin{equation}
\label{eq:dp_coef_consistency_unperturbed}
\begin{aligned}
\eE\|\bbeta_{T+1}^{\mathrm{np}}(z)-\bbeta^*(z)\|_2^2 \le&\frac{2}{c_X^2T^2}\eE\Big\|\bbb_T(z)-\sum_{t=1}^T\bX_ty_t(z)\Big\|_2^2+\frac{2\lambda^2C_\beta^2}{c_X^2T^2}
\\\le&\frac{2C_X^2C_y^2h_T}{c_X^2T}+\frac{2\lambda^2C_\beta^2}{c_X^2T^2},
\end{aligned}
\end{equation}
where the first inequality also follows from Assumption~\ref{ass:XY_new}(iii).
Substituting \eqref{eq:dp_coef_consistency_noise} and \eqref{eq:dp_coef_consistency_unperturbed} into \eqref{eq:dp_coef_consistency_decomp} gives
$$
\eE\|\bbeta_{T+1}(z)-\bbeta^*(z)\|_2^2 \le \frac{2K_\beta^2h_{T+1}^2}{T}+\frac{4C_X^2C_y^2h_T}{c_X^2T}+\frac{4\lambda^2C_\beta^2}{c_X^2T^2} =o(1),
$$
where the last equality follows from $h_t=O(\log t)$ and the fact that $\lambda$ and the privacy budgets are independent of $T$. This completes the proof. \hfill\qedsymbol

\subsection{Proof of Corollary~\ref{cor:allocation-consistency}}

For the constant $c_P$ in Corollary~\ref{cor:allocation-consistency}, define the event $\cA_t:=\{\sum_{z\in\{0,1\}}(y_t(z)-\bX_t^\top\bbeta_t(z))^2<c_P^2\}$. We first introduce the following technical lemma.

\begin{lemma}
\label{lem:convex_dp}
For every $t\in[T]$ and all $p,p'\in(0,1)$,
$$
q_t(p)-q_t(p')\le q_t'(p)(p-p')-c_P^2(p-p')^2+c_P^2I(\cA_t).
$$

\end{lemma}
\begin{proof}
    By direct differentiation, for every $p\in(0,1)$,
    $$
    q_t''(p)=\frac{2\big(y_t(1)-\bX_t^\T\bbeta_t(1)\big)^2}{p^3}+\frac{2\big(y_t(0)-\bX_t^\T\bbeta_t(0)\big)^2}{(1-p)^3}\ge2\sum_{z\in\{0,1\}}\big(y_t(z)-\bX_t^\T\bbeta_t(z)\big)^2.
    $$
    Thus, on $\cA_t^c$, the function $q_t$ is $2c_P^2$-strongly convex. On $\cA_t$, ordinary convexity applies, so the desired inequality follows from the fact that $(p-p')^2\le1$.
\end{proof}

We first derive a one-step inequality and auxiliary bounds that will be used in both proofs of (i) and (ii). Applying Lemma~\ref{lem:convex_dp} with $p=P_t$ and $p'=P^*$, and combining the projection inequality with the conditional unbiasedness of $\widetilde G_t$, we obtain
\begin{equation}\label{eq:allocation-one-step}
\begin{aligned}
\eE\{q_t(P_t)-q_t(P^*)\} \le&
\frac1{2\eta_t}\big\{\eE(P_t-P^*)^2-\eE(P_{t+1}-P^*)^2\big\}+\frac{\eta_t}{2}\eE(\widetilde G_t^2)\\
&-c_P^2\eE(P_t-P^*)^2+c_P^2\eP(\cA_t)+I(t\le t_p^*)\Big\{\frac1{\eta_t h_t}+\frac{\eE|\widetilde G_t|}{h_t}\Big\},
\end{aligned}
\end{equation}
where $t_p^*$ is defined in the proof of Proposition~\ref{prop:dpnew1} in Section~\ref{supsubsec:propdp1}. By Lemma~\ref{lem:dpmom}(ii) and the fixed privacy budgets, $\eE(\widetilde G_t^2)=O(h_t^{10})$ and $\eE|\widetilde G_t|=O(h_t^5)$, which also hold at $t=1$ since $\bbeta_1(z)=0$. As $t_p^*$ is fixed, the last term in \eqref{eq:allocation-one-step} contributes $O(1)$ upon summation over $t\in[T]$ under either learning-rate specification.

We also establish a lower bound for the normalized expected allocation regret, which will be used to conclude convergence in both parts. By the decomposition in \eqref{eq:decomposition},
\begin{equation}\label{eq:cor3-1}
\liminf_{T\to\infty}\frac{\eE\cR_T^{(p)}}{T}\ge\liminf_{T\to\infty}\frac{\eE\cR_T}{T}-\limsup_{T\to\infty}\frac{\eE\cR_T^{(\beta)}}{T}
\ge0,
\end{equation}
where the last inequality follows from Assumption~\ref{ass:RT} and Proposition~\ref{prop:dpnew2}, whose upper bound is $o(T)$ under $h_t=O(\log t)$ and fixed privacy budgets.

We now prove the two assertions.

\noindent\textup{(i)}
Choosing $\eta_t=C_\eta t^{-1/2}$ and summing \eqref{eq:allocation-one-step} over $t\in[T]$ gives
\[
\begin{aligned}
\eE\cR_T^{(p)}
+c_P^2\sum_{t=1}^T\eE(P_t-P^*)^2
&\le
\frac1{2\eta_T}+\frac12\sum_{t=1}^T\eta_t\eE(\widetilde G_t^2)+c_P^2\sum_{t=1}^T\eP(\cA_t)+O(1)\\
&\le
O(h_T^{10}\sqrt T)+c_P^2\sum_{t=1}^T\eP(\cA_t),
\end{aligned}
\]
where the first inequality follows from telescoping the squared-distance terms and using $\eE(P_t-P^*)^2\le1$, while the second inequality follows from the gradient moment bound, the monotonicity of $h_t$, and the standard bound $\sum_{t=1}^Tt^{-1/2}\le2\sqrt T$.
Dividing by $T$ and rearranging the terms yields
\[
\begin{aligned}
\frac{1}{T}\sum_{t=1}^T\eE(P_t-P^*)^2
\le
O\Big(\frac{h_T^{10}}{\sqrt T}\Big)
+\frac{1}{T}\sum_{t=1}^T\eP(\cA_t)
-\frac{\eE\cR_T^{(p)}}{c_P^2T}=o(1),
\end{aligned}
\]
where the equality follows from $h_T=O(\log T)$, the averaged residual condition and \eqref{eq:cor3-1}. This implies that $T^{-1}\sum_{t=1}^T\eE(P_t-P^*)^2\to0$ as $T\to\infty$, which proves part~(i).

\noindent\textup{(ii)}
Choosing $\eta_t=C_\eta/t$ with a sufficiently large $C_\eta$ and summing
\eqref{eq:allocation-one-step} over $t\in[T]$ gives
$$
\begin{aligned}
\eE\cR_T^{(p)}\le&-\frac{T}{2C_\eta}\eE(P_{T+1}-P^*)^2+\frac{C_\eta}{2}\sum_{t=1}^T\frac{\eE(\widetilde G_t^2)}{t}+c_P^2\sum_{t=1}^T\eP(\cA_t)+O(1)\\
\le&-\frac{T}{2C_\eta}\eE(P_{T+1}-P^*)^2+O\big(h_T^{10}(1+\log T)\big)+c_P^2\sum_{t=1}^T\eP(\cA_t),
\end{aligned}
$$
where the first inequality follows from telescoping the squared-distance terms, and the second inequality follows from the gradient moment bound and the standard bound $\sum_{t=1}^Tt^{-1}\le1+\log T$. Rearranging the above inequality, we obtain
$$
\begin{aligned}
\eE(P_{T+1}-P^*)^2
\le O\Big(\frac{h_T^{10}(1+\log T)}{T}\Big)
+\frac{2C_\eta c_P^2}{T}
\sum_{t=1}^T\eP(\cA_t)
-\frac{2C_\eta\eE\cR_T^{(p)}}{T}=
o(1),
\end{aligned}
$$
where the equality follows from $h_T=O(\log T)$, the averaged residual condition and \eqref{eq:cor3-1}. This implies that $\eE(P_{T+1}-P^*)^2\to0$ as $T\to\infty$, which proves part~(ii) and completes the proof.

\subsection{Proof of Theorem~\ref{thm:normality}}
First, we write the per-round adaptive AIPW contribution as
$$
\psi_t = \bX_t^{\T}\bbeta_t(1) - \bX_t^{\T}\bbeta_t(0) + \frac{(Y_t -\bX_t^{\T}\bbeta_t(1))Z_t}{P_t} - \frac{( Y_t - \bX_t^{\T}\bbeta_t(0))(1-Z_t)}{1 - P_t},
$$
and define $\tau_t=y_t(1)-y_t(0)$. Thus we have $$
D_t:=\psi_t-\tau_t=\Big(\frac{Z_t}{P_t}-1\Big)\big(y_t(1)-\bX_t^{\T}\bbeta_t(1)\big)-\Big(\frac{1-Z_t}{1-P_t}-1\Big)\big(y_t(0)-\bX_t^{\T}\bbeta_t(0)\big).
$$
By construction, $D_t$ is $\cG_t$-measurable. Since $Z_t\in\{0,1\}$ and
$P_t\in[h_t^{-1},1-h_t^{-1}]$, we have
$|D_t|\le h_t\big(C_y+C_X\max_{z\in\{0,1\}}\|\bbeta_t(z)\|_2\big)$. For $t\ge2$, Minkowski's inequality and
Lemmas~\ref{lem:bound}--\ref{lem:dpmom} therefore give
\begin{equation}
\label{eq:dp_aipw_fourth}
\begin{aligned}
\big(\eE|D_t|^4\big)^{1/4}\le h_t\Big\{\eE\Big(C_y+C_X\max_{z\in\{0,1\}}\|\bbeta_t(z)\|_2\Big)^4\Big\}^{1/4}\le&h_t\Big(C_y+C_XK_\lambda h_t+\frac{\sqrt[4]{2}C_XK_\beta h_t}{\sqrt{t-1}}\Big)
\\
\le&h_t\Big\{C_y+C_X(K_\lambda+\sqrt[4]{2}K_\beta)h_t\Big\},
\end{aligned}
\end{equation}
where the final bound also holds at $t=1$, since $\bbeta_1(z)=\boldsymbol{0}$. Thus, $D_t$ is square-integrable. Moreover, $Z_t\mid\cG_{t-1}\sim\operatorname{Bernoulli}(P_t)$ and $\bbeta_t(z)$ is $\cG_{t-1}$-measurable, thus
\begin{align*}
\eE(D_t\mid\cG_{t-1})&=\Big\{
\frac{\eE(Z_t\mid\cG_{t-1})}{P_t}-1\Big\}\big(y_t(1)-\bX_t^{\T}\bbeta_t(1)\big)-
\Big\{\frac{\eE(1-Z_t\mid\cG_{t-1})}{1-P_t}-1
\Big\}\big(y_t(0)-\bX_t^{\T}\bbeta_t(0)\big)\\
&=\Big(\frac{P_t}{P_t}-1\Big)\big(y_t(1)-\bX_t^{\T}\bbeta_t(1)\big)-
\Big(\frac{1-P_t}{1-P_t}-1\Big)\big(y_t(0)-\bX_t^{\T}\bbeta_t(0)\big)=0.
\end{align*}
Therefore, $\{D_t,\cG_t\}_{t=1}^T$ forms a square-integrable martingale difference sequence.

Next, to apply the martingale central limit theorem in Theorem 1 of \citet{brown1971martingale}, we verify that the normalized predictable quadratic variation converges in probability to one and the conditional Lindeberg condition holds. For the first condition, direct calculation gives
\begin{equation}
\label{eq:norm-1}
\eE(D_t^2\mid\cG_{t-1})= P_t(1-P_t)\Big\{\frac{y_t(1)-\bX_t^{\T}\bbeta_t(1)}{P_t}+\frac{y_t(0)-\bX_t^{\T}\bbeta_t(0)}{1-P_t}\Big\}^2=f_t\big(P_t,\bbeta_t(1),\bbeta_t(0)\big).
\end{equation}
Hence, the martingale difference property yields
\begin{equation}
\label{eq:norm-2}
\sigma_\mathrm{AIPW}^2:=T\var(\widehat{\tau}_T)=\frac{1}{T}\sum_{t=1}^T\eE\big\{f_t\bigl(P_t,\bbeta_t(1),\bbeta_t(0)\bigr)\big\}.
\end{equation}
Applying Assumption~\ref{ass:normality}(ii) to \eqref{eq:norm-1}--\eqref{eq:norm-2}, we obtain
$$
\frac{1}{T}\sum_{t=1}^T\eE(D_t^2\mid\cG_{t-1})-\sigma_\mathrm{AIPW}^2\xrightarrow{p}0.
$$
Moreover, Corollary~\ref{cor:dp} and Assumptions~\ref{ass:XY_new} and~\ref{ass:normality}(i) imply $\liminf_{T\to\infty}\sigma_\mathrm{AIPW}^2 =\liminf_{T\to\infty}\varsigma_*^2>0$. Consequently, the normalized predictable quadratic variation converges in probability to one, i.e.,
$$
\frac{1}{T\sigma_\mathrm{AIPW}^2}\sum_{t=1}^T\eE(D_t^2\mid\cG_{t-1})\xrightarrow{p}1.
$$
For the second condition, fix $\delta>0$. Since $D_t^2 I\big\{ |D_t|>\delta\sqrt T\sigma_{\mathrm{AIPW}}\big\}\le D_t^4/(\delta^2T\sigma_{\mathrm{AIPW}}^2)$, we obtain
\begin{align*}
\eE\Bigg[\frac{1}{T\sigma_{\mathrm{AIPW}}^2}\sum_{t=1}^T\eE\Big\{D_t^2 I\big(|D_t|>\delta\sqrt T\sigma_{\mathrm{AIPW}}\big)\mid\cG_{t-1}\Big\}\Bigg]\le&\frac{1}{\delta^2T^2\sigma_{\mathrm{AIPW}}^4}\sum_{t=1}^T\eE(D_t^4)
\\\le&\frac{h_T^4}{\delta^2T\sigma_{\mathrm{AIPW}}^4}\Big\{C_y+C_X(K_\lambda+\sqrt[4]{2}K_\beta)h_T\Big\}^4
\\=&O\Big(\frac{h_T^8}{T}\Big)=o(1),
\end{align*}
where the second inequality follows from
\eqref{eq:dp_aipw_fourth} and the monotonicity of $h_t$, and the last equality follows from $h_T=O(\log T)$, which gives $h_T^8/T=O((\log T)^8/T)=o(1)$. Since the conditional Lindeberg sum is nonnegative, Markov's inequality gives
$$
\frac{1}{T\sigma_{\mathrm{AIPW}}^2}\sum_{t=1}^T\eE\Big\{D_t^2 I\big(|D_t|>\delta\sqrt T\sigma_{\mathrm{AIPW}}\big)\mid\cG_{t-1}\Big\}\xrightarrow{p}0.
$$

Having verified both conditions, we apply the martingale central limit theorem to the triangular array $\{D_t/(\sqrt{T}\sigma_\mathrm{AIPW}),\cG_t:t\in[T]\}$. It follows that
\[
\frac{1}{\sigma_\mathrm{AIPW}}\sum_{t=1}^T\frac{D_t}{\sqrt{T}}=\frac{\sqrt{T}(\widehat{\tau}_T-\tau)}{\sigma_\mathrm{AIPW}}\xrightarrow{d}\cN(0,1).
\]
Moreover, Corollary~\ref{cor:dp} gives $\sigma_\mathrm{AIPW}^2-\varsigma_*^2\to0$, while Assumption~\ref{ass:normality}(i), together with Assumption~\ref{ass:XY_new}(ii), ensures that $\liminf_{T\to\infty}\varsigma_*^2>0$. Hence, $\sigma_\mathrm{AIPW}/\varsigma_*\to1$, and Slutsky's theorem further yields
\[
\frac{\sqrt{T}\big(\widehat{\tau}_T-\tau\big)}{\varsigma_*}=\frac{\sqrt{T}\big(\widehat{\tau}_T-\tau\big)}{\sigma_\mathrm{AIPW}}\frac{\sigma_\mathrm{AIPW}}{\varsigma_*}\xrightarrow{d}\cN(0,1).
\]
This completes the proof. \hfill\qedsymbol

\subsection{Proof of Corollary~\ref{cor:inference}}
We begin with introducing a technical lemma.
\begin{lemma}
\label{lem:consistency}
Under the conditions of Corollary~\ref{cor:dp}, for each
$z\in\{0,1\}$, it follows that
$$
\eE\big\{\widehat{\cE}^{2}(z)\big\}=\cE^2(z),\quad\var\big\{\widehat{\cE}^{2}(z)\big\}=O\Big(\frac{h_T^2}{T}\Big)=o(1).
$$
Consequently, we have
$$
\widehat{\cE}^{2}(z)-\cE^2(z)=o_p(1),
\quad
\widehat{\cE}(z)-\cE(z)=o_p(1).
$$
\end{lemma}

\begin{proof}
For each $z\in\{0,1\}$, define $\omega_t^{(z)}:=I(Z_t=z)/\{zP_t+(1-z)(1-P_t)\}$.  Our argument adapts the proof of Theorem 5.7 in Appendix D.5 of \citet{chen2026sigmoid}.
Since $Z_t\mid\cG_{t-1}\sim\operatorname{Bernoulli}(P_t)$, the law of iterated expectations yields, for $s<t$, $\eE\big\{\omega_t^{(z)}\mid\cG_{t-1}\big\}=1$ and $\eE\big\{\omega_s^{(z)}\omega_t^{(z)}\big\} =\eE\big[\omega_s^{(z)}\eE\big\{\omega_t^{(z)}\mid\cG_{t-1}\big\}\big]=1.$ Fix $z\in\{0,1\}$ and let
$\by(z):=\big(y_1(z),\ldots,y_T(z)\big)^{\T}$. For a vector $\bv$, let $\operatorname{diag}(\bv)$
denote the diagonal matrix with diagonal entries given by $\bv$; for a square matrix $A$, let $\operatorname{diag}(A)$ denote the vector
of its diagonal entries. Define $A_z:=\operatorname{diag}\{\by(z)\}\bQ\operatorname{diag}\{\by(z)\}=\big(a_{ts}^{(z)}\big)_{t,s\in[T]}.$ Then it follows that
$$
\widehat{\cE}^{2}(z)=\frac{1}{T}\Big\{\sum_{t=1}^T a_{tt}^{(z)}\omega_t^{(z)}
+\sum_{t=1}^T\sum_{s\ne t}
a_{ts}^{(z)}\omega_t^{(z)}\omega_s^{(z)}\Big\}.
$$
Taking expectations and applying the conditional-expectation
identities above, we obtain
$$
\eE\big\{\widehat{\cE}^{2}(z)\big\}
=\frac{1}{T}\Big\{\sum_{t=1}^T a_{tt}^{(z)}+\sum_{t=1}^T\sum_{s\ne t}a_{ts}^{(z)}\Big\}=\frac{1}{T}\boldsymbol{1}^{\T}A_z\boldsymbol{1}
=\frac{1}{T}\by(z)^{\T}
\bQ\by(z)
=\cE^2(z),
$$
where the last equality follows from the definition of the full-sample OLS residuals.

For the variance, a direct expansion gives
\begin{align*}
\widehat{\cE}^{2}(z)-\cE^2(z)=
\frac{1}{T}\sum_{t=1}^T
(\omega_t^{(z)}-1)\Big\{a_{tt}^{(z)}+2\sum_{s\ne t}a_{st}^{(z)}+2\sum_{s<t}a_{st}^{(z)}
(\omega_s^{(z)}-1)\Big\}.
\end{align*}
Since the factor multiplying $\omega_t^{(z)}-1$ is
$\cG_{t-1}$-measurable and
$\eE\{\omega_t^{(z)}-1\mid\cG_{t-1}\}=0$, the summands form a
martingale difference sequence. Moreover, the probability
truncation implies that
$$
\eE\big[
\{\omega_t^{(z)}-1\}^2\mid\cG_{t-1}
\big]=\{zP_t+(1-z)(1-P_t)\}^{-1}-1
\leq h_T,$$
where the inequality follows from the monotonicity of $h_t$. Hence, by the orthogonality of martingale differences,
\begin{equation}
\label{eq:cor5-1}
\begin{aligned}
\var\big\{\widehat{\cE}^{2}(z)\big\}=&\frac{1}{T^2}\sum_{t=1}^T
\eE\Big[(\omega_t^{(z)}-1)^2\Big\{a_{tt}^{(z)}+2\sum_{s\ne t}a_{st}^{(z)}+2\sum_{s<t}a_{st}^{(z)}
(\omega_s^{(z)}-1)\Big\}^2\Big]\\
\le&\frac{h_T}{T^2}\sum_{t=1}^T\eE\Big\{a_{tt}^{(z)}+2\sum_{s\ne t}a_{st}^{(z)}+2\sum_{s<t}a_{st}^{(z)}
(\omega_s^{(z)}-1)\Big\}^2\\
\leq&\frac{h_T}{T^2}\sum_{t=1}^T
\Big\{a_{tt}^{(z)}+2\sum_{s\ne t}a_{st}^{(z)}\Big\}^2+\frac{4h_T^2}{T^2}
\sum_{s<t}\big\{a_{st}^{(z)}\big\}^2.
\end{aligned}
\end{equation}
Since $\bQ$ is an orthogonal projection and $|y_t(z)|\leq C_y$, we have $\|A_z\|\leq C_y^2\|\bQ\| =C_y^2$ and
$\|A_z\|_{F}^2\leq C_y^4\|\bQ\|_F^2\le C_y^4T.$ Moreover,
\begin{equation}
\label{eq:cor5-2}
\sum_{t=1}^T\Big\{a_{tt}^{(z)}+2\sum_{s\ne t}a_{st}^{(z)}
\Big\}^2
=\big\|2A_z\boldsymbol 1-\operatorname{diag}(A_z)\big\|_2^2
\leq8\|A_z\|^2\|\boldsymbol 1\|_2^2+2\|A_z\|_{F}^2
\leq10C_y^4T.
\end{equation}
Furthermore, the symmetry of $A_z$ gives $\sum_{1\leq s<t\leq T}\big\{a_{st}^{(z)}\big\}^2
\leq \|A_z\|_{F}^2/2\leq C_y^4T/2,$ which, together with the bounds in \eqref{eq:cor5-1}--\eqref{eq:cor5-2}, yields
$$
\var\big\{\widehat{\cE}^{2}(z)\big\}
\leq \frac{10C_y^4h_T}{T}+\frac{2C_y^4h_T^2}{T}=
O\Big(\frac{h_T^2}{T}\Big)=o(1),
$$
where the last equality follows from the choice of $h_T$ in Corollary~\ref{cor:dp}. Therefore, Chebyshev's inequality and the
continuous mapping theorem finally give
$\widehat{\cE}^{2}(z)-\cE^2(z)=o_p(1)$ as well as $\widehat{\cE}(z)-\cE(z)=
\big\{\widehat{\cE}^{2}(z)\vee0\big\}^{1/2}-\cE(z)
=o_p(1).$
\end{proof}

We are now ready to prove Corollary~\ref{cor:inference}.

\noindent(i) By Lemma~\ref{lem:consistency} and the uniform boundedness of $\cE(z)$ under Assumption~\ref{ass:XY_new}, we have
\begin{equation}
\label{eq:cor5-3}
T\cdot\widehat{V}_{T,B}-T\cdot V_{T,B}=4\big\{\widehat{\cE}(1)\widehat{\cE}(0)
-\cE(1)\cE(0)\big\}=4\widehat{\cE}(1)\big\{\widehat{\cE}(0)-\cE(0)\big\}+4\cE(0)\big\{\widehat{\cE}(1)-\cE(1)\big\}=o_p(1).
\end{equation}
Moreover, Assumption~\ref{ass:normality}(i) as well as Assumption~\ref{ass:XY_new} (ii) imply that
\begin{equation}
\label{eq:cor5-4}
\liminf_{T\to\infty}\varsigma_*^2\geq2c_E^2\liminf_{T\to\infty}(1+\varrho)>0.
\end{equation}
Then for every fixed $\delta\in(0,1)$,
the event $\widehat V_{T,B}/V_T^*<1-\delta$ yields
$$
\frac{\widehat{V}_{T,B}-V_{T,B}}{V_T^*}=\frac{\widehat{V}_{T,B}}{V_T^*}-\frac{V_{T,B}}{V_T^*}<
(1-\delta)-1=-\delta,
$$
which further implies that
$$
\Bigg\{
\frac{\widehat V_{T,B}}{V_T^*}<1-\delta
\Bigg\}\subseteq
\Bigg\{
\frac{|T\cdot\widehat{V}_{T,B}-T\cdot V_{T,B}|}{\varsigma_*^2}>\delta\Bigg\}.
$$
Combining \eqref{eq:cor5-3}--\eqref{eq:cor5-4}, it follows that
\begin{equation}
\label{eq:cor5-5}
\eP\left\{\frac{\widehat{V}_{T,B}}{V_T^*}<1-\delta
\right\}\leq\eP\left\{
\frac{\left|T\cdot \widehat{V}_{T,B}-T\cdot V_{T,B}\right|}
{\varsigma_*^2}>\delta
\right\}
\to 0.
\end{equation}
Applying Theorem~\ref{thm:normality}, we then have
\begin{align*}
\eP\Big\{|\widehat{\tau}_T-\tau|
\leq z_{1-\alpha/2}\sqrt{\widehat{V}_{T,B}}
\Big\}=&\eP\Bigg\{
\Bigg|\frac{\widehat{\tau}_T-\tau}{
\sqrt{V_T^*}}\Bigg|
\leq
z_{1-\alpha/2}
\sqrt{\frac{\widehat{V}_{T,B}}{V_T^*}}
\Bigg\}\\\geq&
\eP\left\{\Bigg|\frac{\widehat{\tau}_T-\tau}{\sqrt{V_T^*}}\Bigg|\leq
z_{1-\alpha/2}\sqrt{1-\delta},
\ \frac{\widehat{V}_{T,B}}{V_T^*}\geq1-\delta\right\}\\
\geq&\eP\left\{ \Bigg|\frac{\widehat{\tau}_T-\tau}{
\sqrt{V_T^*}}\Bigg|\leq z_{1-\alpha/2}\sqrt{1-\delta}
\right\}-\eP\left\{\frac{\widehat{V}_{T,B}}{V_T^*}<1-\delta
\right\}.
\end{align*}
Taking the lower limit in the above inequality together with \eqref{eq:cor5-5} yields
$$
\liminf_{T\to\infty}
\eP\Big\{|\widehat{\tau}_T-\tau|
\leq z_{1-\alpha/2}\sqrt{\widehat{V}_{T,B}}
\Big\}\geq2\Phi\Big(z_{1-\alpha/2}\sqrt{1-\delta}\Big)-1,
$$
where $\Phi$ denotes the distribution function of the standard Gaussian distribution. Finally, letting $\delta\downarrow0$ gives
$$
\liminf_{T\to\infty}\eP\Big\{|\widehat{\tau}_T-\tau|
\leq z_{1-\alpha/2}\sqrt{\widehat{V}_{T,B}}
\Big\}\geq2\Phi\big(z_{1-\alpha/2}\big)-1
=1-\alpha.
$$

\noindent(ii) Combining \eqref{eq:varNeyman_AIPW} and \eqref{eq:cor5-3} with $\widehat{\varrho}_T-\varrho=o_p(1)$ yields
\begin{align*}
T\cdot\widehat{V}_{T,B}^{*}-T\cdot V_T^{*}=2(1+\widehat{\varrho}_T)\bigl\{\widehat{\cE}(1)\widehat{\cE}(0)-\cE(1)\cE(0)\bigr\}+2(\widehat{\varrho}_T-\varrho)\cE(1)\cE(0)=o_p(1),
\end{align*}
which together with \eqref{eq:cor5-4}, implies that $\widehat{V}_{T,B}^{*}/V_T^{*}\overset{p}{\to}1$.
By Theorem~\ref{thm:normality} and Slutsky's theorem, we have $(\widehat{\tau}_T-\tau)/\sqrt{\widehat{V}_{T,B}^{*}}
\overset{d}{\to}\cN(0,1).$
Consequently,
\[
\lim_{T\to\infty}
\eP\left(|\widehat{\tau}_T-\tau|\leq z_{1-\alpha/2}\sqrt{\widehat{V}_{T,B}^{*}}\right)=1-\alpha.
\]
This completes the proof. \hfill\qedsymbol

\section{Additional results for DP-ANA without covariates}
\label{supsec:B}
\subsection{Pipeline and Algorithm}
\label{supsubsec:imple}

\begin{figure}[ht]
\centering
\includegraphics[width=1\textwidth]{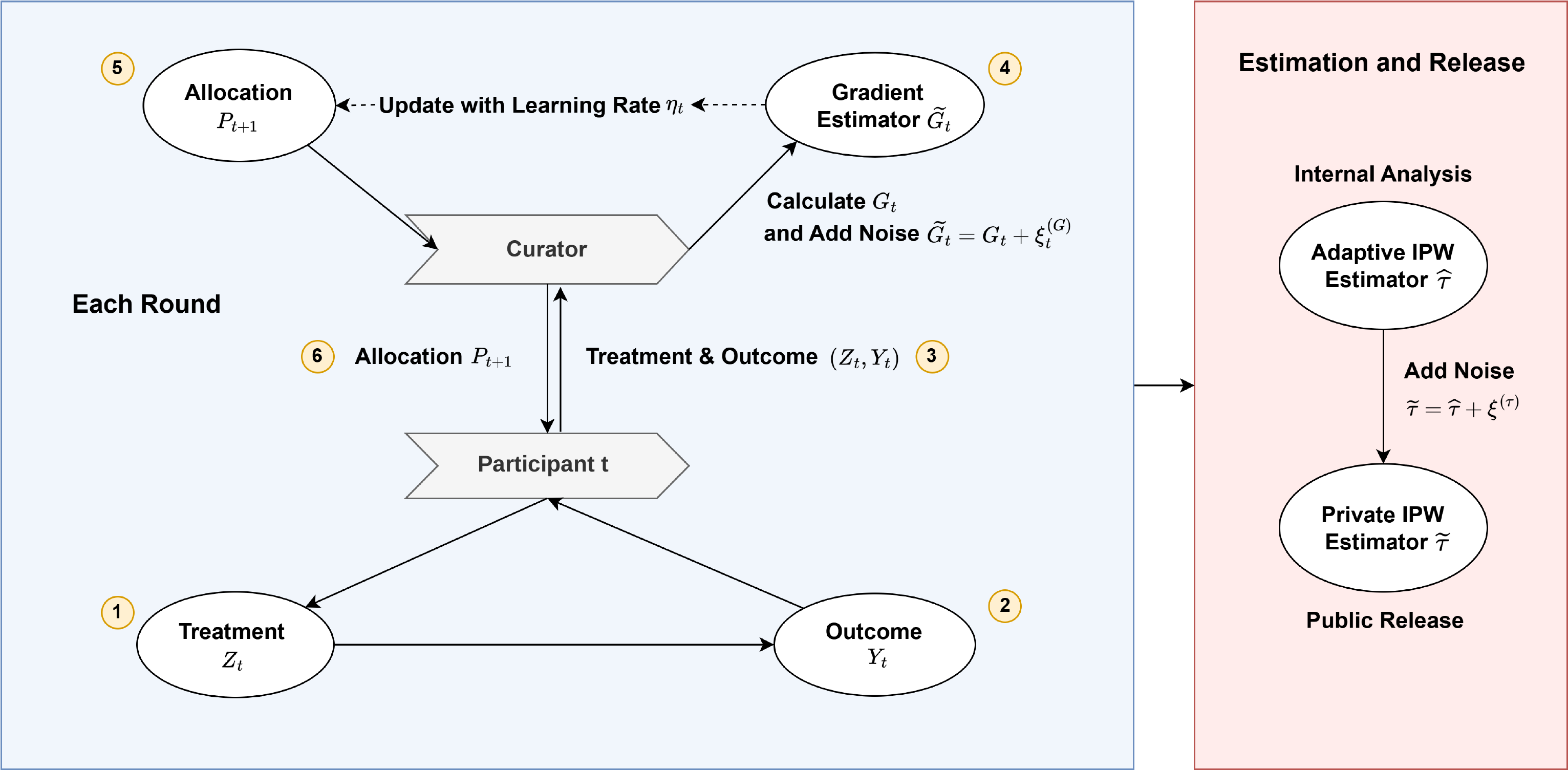}
\caption{Pipeline of the proposed DP-ANA design. In Step 6, the curator sends $P_{t+1}$ to participant $t+1$.}
\label{fig:pipeline}
\end{figure}

This section supplements the description of the DP-ANA design in Section~\ref{subsec:fullyadaptive} with a graphical overview and a detailed algorithm. Figure~\ref{fig:pipeline} illustrates the sequential allocation process and the two release scenarios for the final ATE estimator, and Algorithm~\ref{algor:fully} specifies the corresponding allocation updates and estimation steps.

\begin{algorithm}[!htbp]
\caption{DP-ANA design}
\label{algor:fully}
\vskip6pt
\begin{algorithmic}[1]
\setlength{\baselineskip}{15pt}
\State \textbf{Input}: Learning rates $\{\eta_t\}_{t=1}^{T}$, truncation parameters $\{h_t\}_{t=2}^{T+1}$, per-round privacy budgets $\{\varepsilon_{G_t}\}_{t=1}^{T}$, IPW privacy budget $\varepsilon_\tau$, per-round sensitivities $\{\Delta_{G_t}\}_{t=1}^{T}$, and IPW sensitivity $\Delta_{\tau}$.

\State \textbf{Initialization}: $P_1 \gets 0.5$.%

\For{$t = 1$ \textbf{to} $T$}
    \State \textbf{Participant}:
    \State Receive $P_t$, draw $Z_t \sim \operatorname{Bernoulli}(P_t)$, and observe $Y_t = y_t(Z_t)$.
    \State Send $(Z_t, Y_t)$ to the curator.

    \State \textbf{Curator}:
    \State Receive $(Z_t, Y_t)$, and compute the stochastic gradient $G_t$ using \eqref{eq:gt}.
    \State Generate noise $\xi_t^{(G)} \sim \operatorname{Lap}(\Delta_{G_t}/\varepsilon_{G_t})$, and obtain $\widetilde{G}_t = G_t + \xi_t^{(G)}$.
    \State Update $P_{t+1} \gets \{h_{t+1}^{-1} \vee (P_t - \eta_{t} \widetilde{G}_{t})\} \wedge (1-h_{t+1}^{-1})$.
    \State Send $P_{t+1}$ to the next participant.
\EndFor

\State \textbf{Curator}:
\State Form an estimate of ATE $\widehat{\tau}_T$ using \eqref{eq:IPW}.
\State Generate noise $\xi^{(\tau)} \sim \operatorname{Lap}(\Delta_\tau/\varepsilon_\tau)$, and obtain $
\widetilde{\tau}_T = \widehat{\tau}_T + \xi^{(\tau)}.$

\State \textbf{Output}:
\State \quad The adaptive IPW estimator $\widehat{\tau}_T$ for internal analysis by a trusted curator;
\State \quad The privatized adaptive IPW estimator $\widetilde{\tau}_T$ for public release.
\end{algorithmic}
\end{algorithm}

\subsection{Further theoretical properties}
Following the implementation and privacy accounting in Section~\ref{supsubsec:imple}, we establish asymptotic variance optimality for the internal and publicly released IPW estimators and mean-square convergence of the final allocation probability to the Neyman allocation.
\begin{corollary}
\label{cor:pureNeyvar}
    (i) Suppose that the conditions of Theorem~\ref{thm:pureDP} and Assumption~\ref{ass:RT} hold, $h_t = o((t/\log t)^{1/6})$ and $\varepsilon_G$ is a constant independent of $T$. Then, we have $\eE(\cR_T)=o(T)$, which implies that
    $$
    T \cdot \var(\widehat{\tau}_T) \to \varsigma_*^2\quad{\rm as}\quad T\to\infty.
    $$
    (ii) Moreover, if $\varepsilon_\tau$ is a constant independent of $T$, then $T \cdot \var(\widetilde{\tau}_T) \to \varsigma_*^2$ as $T\to\infty$.
\end{corollary}
\begin{proof}
    \noindent(i) By Theorem~\ref{thm:pureDP}, the regret bound is given by $O(h_T^5\log T + h_T^6\log T/\varepsilon_G^2)$. Under the conditions that $\varepsilon_G$ is a constant independent of $T$ and $h_T =o((T /\log T)^{1/6})$, both terms are $o(T)$.  Combining this bound with Assumption~\ref{ass:RT}, we conclude that $\eE(\cR_T)=o(T)$, which further implies that $T \cdot \var(\widehat{\tau}) \to \varsigma_*^2$ as $T\to\infty.$

\noindent (ii) Recall that $\widetilde{\tau}_T=\widehat{\tau}_T+\xi^{(\tau)}$ in Section~\ref{subsec:fullyadaptive}, where $\xi^{(\tau)}\sim \operatorname{Lap}(\Delta_\tau/\varepsilon_\tau)$ is independent of $\widehat{\tau}_T$. By independence, we obtain that
\begin{align*}
    T \cdot \var(\widetilde{\tau}_T) = T \cdot \var(\widehat{\tau}_T) + T \cdot\var(\xi^{(\tau)}) =T \cdot \var(\widehat{\tau}_T)+\frac{2T\Delta_\tau^2}{\varepsilon_\tau^2} \le T \cdot \var(\widehat{\tau}_T) + \frac{8C_y^2h_T^2}{T\varepsilon_\tau^2},
\end{align*}
where the first inequality follows from Lemma~\ref{lem:L1sen} that $\Delta_{\tau}\le2C_yh_T/T$. Under the condition that $\varepsilon_\tau$ is a constant independent of $T$ and $h_T =o((T /\log T)^{1/6})$, it follows that $8C_y^2h_T^2/(T\varepsilon_\tau^2)=o(T^{-2/3}(\log T)^{1/3})=o(1)$, which, together with the result in part (i), yields $T \cdot \var(\widetilde{\tau}_T)\to \varsigma_*^2$ as $T\to\infty$.
\end{proof}

Corollary~\ref{cor:pureNeyvar} specifies the privacy budget requirement and the choice of $h_t$ needed to achieve sublinear regret and asymptotic efficiency. Under these conditions, the variances of our adaptive IPW estimators $\widehat{\tau}_T$ and $\widetilde{\tau}_T$ under the proposed DP-ANA design both asymptotically attain the Neyman variance (see Section~\ref{subsec:designobjectives}), and are therefore asymptotically efficient relative to the Neyman allocation. In particular, this result can be achieved with fixed privacy budgets $\varepsilon_G$ and $\varepsilon_\tau$ that are independent of $T$, which highlights the validity of the proposed method under strong privacy protection.

\begin{corollary}\label{cor:converge1}
    Under the conditions of Corollary~\ref{cor:pureNeyvar}(i), we have $\eE(P_{T+1} - P^*)^2\rightarrow0$ as $T\rightarrow\infty$.
\end{corollary}

\begin{proof}
    According to \eqref{eq:prfthm1-4} in Section~\ref{supsubsec:thm1}, we obtain
\begin{equation}
\label{eq:prfprop1-1}
\begin{aligned}
\eE(P_{T+1} - P^*)^2 \leq& -\frac{2C_\eta\eE(\cR_T)}{T}+\frac{2C_\eta}{T}\sum_{t=1}^T\Big(\frac{C_y^4C_\eta h_t^5}{t} + \frac{4C_y^4C_\eta h_t^6}{\varepsilon_{G_t}^2t}\Big) \\
&+\frac{2C_\eta}{T}\sum_{t=1}^{t^*}\Big(\frac{t}{C_\eta h_t} + 2C_y^2h_t + \frac{2C_y^2h_t^2}{\varepsilon_{G_t}}\Big)\\
    =& -\frac{2C_\eta\eE(\cR_T)}{T}+O\Big(\frac{h_T^5\log T}{T} + \frac{h_T^6 \log T}{T}\Big),
\end{aligned}
\end{equation}
where the first equality follows from the privacy budget allocation $\varepsilon_{G_t}=\varepsilon_{G}$, and the calculations from \eqref{eq:prfthm1-6} in Section~\ref{supsubsec:thm1}. Under the conditions of Corollary~\ref{cor:pureNeyvar}(i), we have $h_T^5\log T/T + h_T^6 \log T/T=o(1)$. Moreover, Assumption~\ref{ass:RT} implies that
$$
\limsup_{T\to\infty}
-\frac{2C_\eta\eE(\cR_T)}{T}=-2C_\eta
\liminf_{T\to\infty} \frac{\eE(\cR_T)}{T}\leq 0.$$
Taking the limit superior in \eqref{eq:prfprop1-1} therefore gives $0\leq\limsup_{T\to\infty}\eE(P_{T+1}-P^*)^2\leq 0$, and hence $\eE(P_{T+1}-P^*)^2\to0$.
\end{proof}

Corollary~\ref{cor:converge1} shows that the privatized allocation probability converges to the Neyman allocation $P^*$ in mean square, and thus in probability.

\subsection{Theoretical analysis of the naive design}
\label{supsubsec:naive-design}
This section provides the theoretical analysis of the naive design introduced in Section~\ref{subsec:naive-comparison}. We first characterize the bias of its stochastic gradient estimator and then establish its expected Neyman regret bound.

\subsubsection{Bias of the stochastic gradient}
Under the perturbation mechanisms specified in Section~\ref{subsec:naive-comparison}, a direct calculation gives
\begin{align*}
    \eE(\widetilde{Z}_t | Z_t) &= q_t(1-Z_t)+(1-q_t)Z_t = q_t + (1-2q_t)Z_t, \\
    \eE(\widetilde{Y}^2_t|Z_t) &= y_t(Z_t)^2 + 2\sigma_t^2,
\end{align*}
where $\sigma_t=2C_y/\varepsilon_{Y_t}$.
Then, taking the expectation of $\widetilde{G}_t^{\NV}$ conditional on $\cF_{t-1}$, we have
\begin{align*}
    \eE(\widetilde{G}_t^{\NV}|\cF_{t-1}) = &P_t\{y_t(1)^2 + 2\sigma_t^2\}\Big\{-\frac{1-q_t}{P_t^3}+\frac{q_t}{(1-P_t)^3}\Big\} \\
    &+ (1-P_t)\{y_t(0)^2 + 2\sigma_t^2\} \Big\{-\frac{q_t}{P_t^3}+\frac{1-q_t}{(1-P_t)^3}\Big\},
\end{align*}
which generally differs from the true gradient $f_t'(P_t) = -y_t(1)^2/P_t^2+y_t(0)^2/(1-P_t)^2$. The resulting bias can systematically
distort the update direction and slow down convergence \citep{driggs2022biased}.

Moreover, we can define the bias as $b_t:=\eE(\widetilde{G}_t^{\NV}|\cF_{t-1}) - f_t'(P_t)$. It can be decomposed into two parts: $b_t = S_{1t} + 2\sigma_t^2 S_{2t}$, where
\begin{align*}
    S_{1t} &= q_t\Big[y_t(1)^2\Big\{\frac{1}{P_t^2}+\frac{P_t}{(1-P_t)^3}\Big\}-y_t(0)^2\Big\{\frac{1-P_t}{P_t^3}+\frac{1}{(1-P_t)^2}\Big\}\Big],\\
    S_{2t} &= -\frac{1-q_t}{P_t^2}+\frac{q_t P_t}{(1-P_t)^3} -\frac{q_t(1-P_t)}{P_t^3} + \frac{1-q_t}{(1-P_t)^2}.
\end{align*}
We can then give an upper bound for $|b_t|$. Since $y_t(1)^2\leq C_y^2$, $y_t(0)^2\leq C_y^2$, $1/P_t\leq h_t$ and $1/(1-P_t)\leq h_t$, we have $|S_{1t}|\leq 2C_y^2 q_t(h_t^{2}+h_t^{3})$ and $|S_{2t}|\leq 2h_t^{3}+2h_t^{2}$. Hence, $|b_t|\leq 2C_y^2q_t(h_t^{2}+h_t^{3})+4\sigma_t^2(h_t^{3}+h_t^{2})\leq 3(C_y^2q_t+2\sigma_t^2)h_t^{3}$ as $h_t\ge 2$.

\subsubsection{Regret analysis}
We next establish a finite-sample upper bound on the expected Neyman regret of the naive design.

\begin{theorem}\label{supthm:naive}
    Suppose that Assumption \ref{ass:Y} holds, $h_t$ is non-decreasing with $h_1=2$ and $h_t \to \infty$ as $t \to \infty$, and $\eta_t = C_\eta t^{-1}$ for a sufficiently large positive constant $C_\eta$. Let $\varepsilon_{Y} = \varepsilon_{Z} = \varepsilon_G/2$, where $\varepsilon_{Y_t}\equiv\varepsilon_Y$ and $\varepsilon_{Z_t}\equiv\varepsilon_Z$ for all $t\in[T]$, with $\varepsilon_G$ denoting the privacy budget associated with the stochastic gradient perturbation. Then, we have
    \begin{align*}
      \eE(\cR_T) \le& C_\eta \Big(C_y^4 +  \frac{192C_y^4}{\varepsilon_G^2} +  \frac{6144C_y^4}{\varepsilon_G^4} \Big)\Big\{\frac{\exp(\varepsilon_{G}/2)h_T^{5}}{1+\exp(\varepsilon_{G}/2)}+\frac{h_T^{6}}{1+\exp(\varepsilon_{G}/2)}\Big\}(\log T+1)\\&+3h_T^3T\Big\{\frac{C_y^2}{1+\exp(\varepsilon_{G}/2)}+\frac{32C_y^2}{\varepsilon_G^2}\Big\}+\frac{t^*(t^*+1)}{4C_\eta}\\
      &+2\Big(C_y^2+\frac{32C_y^2}{\varepsilon_G^2}\Big)\Big\{\frac{\exp(\varepsilon_{G}/2)t^*h_{t^*}}{1+\exp(\varepsilon_{G}/2)}+\frac{t^*h_{t^*}^2}{1+\exp(\varepsilon_{G}/2)}\Big\} \\
      =& O\Big(h_T^5\log T+\frac{h_T^6\log T(1+\varepsilon_G^{-4})}{1+\exp({\varepsilon_G/2})}+\frac{h_T^3T}{\varepsilon_G^2}\Big),
    \end{align*}
    where $t^*$ denotes the smallest integer such that $h_{t^*}\ge 1+C_y/c_y$.
\end{theorem}

To show Theorem~\ref{supthm:naive}, we first introduce a technical lemma.
\begin{lemma}\label{lem:mom2}
    Under Assumption~\ref{ass:Y}, we have
    \begin{align*}
         \eE\{(\widetilde{G}_t^{\NV})^2|\cF_{t-1}\}&\leq 2(C_y^4 + 12C_y^2\sigma_t^2 + 24\sigma_t^4)\{(1-q_t)h_t^{5}+q_th_t^{6}\},\\
    \eE\{|\widetilde{G}_t^{\NV}|| \cF_{t-1}\}&\leq 2(C_y^2+2\sigma_t^2)\{(1-q_t)h_t^{2}+q_th_t^{3}\}.
    \end{align*}
\end{lemma}
\begin{proof}
Following the definition of $\widetilde{G}_t^{\NV}$ with simple calculations, we obtain
\begin{align*}
    (\widetilde{G}_t^{\NV})^2 &= \widetilde{Y}_t^4 \Big\{ -\frac{\widetilde{Z}_t}{P_t^3} + \frac{1-\widetilde{Z}_t}{(1-P_t)^3} \Big\}^2 = \widetilde{Y}_t^4\Big\{ \frac{\widetilde{Z}_t}{P_t^6} + \frac{1-\widetilde{Z}_t}{(1-P_t)^6} \Big\},\\
    |\widetilde{G}_t^{\NV}|&=\widetilde{Y}_t^2  \Big| -\frac{\widetilde{Z}_t}{P_t^3} + \frac{1-\widetilde{Z}_t}{(1-P_t)^3} \Big|.
\end{align*}
We then take expectation conditional on the history $\cF_{t-1}$, yielding that
\begin{align*}
    \eE\{(\widetilde{G}_t^{\NV})^2| \cF_{t-1}\} = &P_t\{y_t(1)^4 + 12y_t(1)^2\sigma_t^2 + 24\sigma_t^4\}\Big\{\frac{1-q_t}{P_t^6}+\frac{q_t}{(1-P_t)^6}\Big\} \\&+ (1-P_t)\{y_t(0)^4 + 12y_t(0)^2\sigma_t^2 + 24\sigma_t^4\}\Big\{\frac{q_t}{P_t^6}+\frac{1-q_t}{(1-P_t)^6}\Big\}\\
    \leq& 2(C_y^4 + 12C_y^2\sigma_t^2 + 24\sigma_t^4)\{(1-q_t)h_t^{5}+q_th_t^{6}\},\\
    \eE\{|\widetilde{G}_t^{\NV}|| \cF_{t-1}\} = &P_t\{y_t(1)^2+2\sigma_t^2\}\Big\{\frac{1-q_t}{P_t^3} + \frac{q_t}{(1-P_t)^3}\Big\} \\&+ (1-P_t)\{y_t(0)^2+2\sigma_t^2\}\Big\{\frac{q_t}{P_t^3} + \frac{1-q_t}{(1-P_t)^3}\Big\}\\
    \leq& 2(C_y^2+2\sigma_t^2)\{(1-q_t)h_t^{2}+q_th_t^{3}\},
\end{align*}
where the inequalities follow from Assumption \ref{ass:Y} that $y_t(1)^2\leq C_y^2$ and $y_t(0)^2\leq C_y^2$, and the facts that $1/P_t\leq h_t$ and $1/(1-P_t)\leq h_t$.
\end{proof}

We are now ready to prove Theorem~\ref{supthm:naive}. Following \eqref{eq:naive1} in Section~\ref{supsubsec:thm1}, we replace $G_t$ with $\widetilde{G}_t^{\NV}$ and take conditional expectation given $\cF_{t-1}$, yielding
\begin{align*}
    \{f_t'(P_t)+b_t\}(P_t - P^*) \leq &\frac{1}{2\eta_t} \{(P_t - P^*)^2 - \eE((P_{t+1} - P^*)^2 | \cF_{t-1})\} + \frac{\eta_t}{2} \eE\{(\widetilde{G}_t^{\NV})^2|\cF_{t-1}\} \\&+ I(t \leq t^*)\Big(\frac{1}{\eta_th_t} + \frac{\eE(|\widetilde{G}_t^{\NV}| |\cF_{t-1})}{h_t}\Big),
\end{align*}
where the inequality follows from the definition $\eE(\widetilde{G}_t^{\NV}|\cF_{t-1}) = f_t'(P_t) + b_t$.
By Lemma~\ref{lem:convex}, applying Lemma~\ref{lem:mom2} indicates that
\begin{equation}
\label{eq:naive2}
\begin{aligned}
    f_t(P_t)-f_t(P^*)\leq &f_t'(P_t)(P_t-P^*)-c_y^2(P_t-P^*)^2
    \\\le &\frac{1}{2\eta_t}\{ (P_t - P^*)^2 - \eE((P_{t+1} - P^*)^2|\cF_{t-1})\} + \frac{\eta_t}{2} \eE\{(\widetilde{G}_t^{\NV})^2|\cF_{t-1}\}\\
    &+I(t \leq t^*)\Big(\frac{1}{\eta_th_t} + \frac{\eE(|\widetilde{G}_t^{\NV}| |\cF_{t-1})}{h_t}\Big)-b_t(P_t-P^*)-c_y^2(P_t-P^*)^2
    \\\leq&\Big(\frac{1}{2\eta_t}-c_y^2\Big)(P_t - P^*)^2 - \frac{1}{2\eta_t}\eE\{(P_{t+1} - P^*)^2| \cF_{t-1}\}-b_t(P_t-P^*)\\&+ \eta_t(C_y^4 + 12C_y^2\sigma_t^2 + 24\sigma_t^4)\{(1-q_t)h_t^{5}+q_th_t^{6}\}\\&+I(t \leq t^*)\Big[\frac{1}{\eta_th_t} + 2(C_y^2+2\sigma_t^2)\{(1-q_t)h_t+q_th_t^{2}\}\Big].
\end{aligned}
\end{equation}
Taking expectation on both sides of \eqref{eq:naive2} and summing over $t\in[T]$, we have
\begin{equation}
\label{eq:naive3}
\begin{aligned}
     \eE(\cR_T)\leq& \sum_{t=1}^T\Big(\frac{1}{2\eta_t}-c_y^2\Big)\eE(P_t - P^*)^2- \sum_{t=1}^T\frac{1}{2\eta_t}\eE(P_{t+1} - P^*)^2-\sum_{t=1}^T\eE\{b_t(P_t-P^*)\}\\&+ \sum_{t=1}^T\eta_t(C_y^4 + 12C_y^2\sigma_t^2 + 24\sigma_t^4)\{(1-q_t)h_t^{5}+q_th_t^{6}\} \\&+\sum_{t=1}^{t^*}\Big[\frac{1}{\eta_th_t} + 2(C_y^2+2\sigma_t^2)\{(1-q_t)h_t+q_th_t^{2}\}\Big]\\
     = &\Big(\frac{1}{2\eta_1} - c_y^2\Big) \eE(P_1 - P^*)^2 - \frac{1}{2\eta_T} \eE(P_{T+1} - P^*)^2 + \sum_{t=2}^T \Big( \frac{1}{2\eta_t} - \frac{1}{2\eta_{t-1}} - c_y^2\Big) \eE(P_t - P^*)^2
     \\& + \sum_{t=1}^T\eta_t(C_y^4 + 12C_y^2\sigma_t^2 + 24\sigma_t^4)\{(1-q_t)h_t^{5}+q_th_t^{6}\}-\sum_{t=1}^T\eE b_t(P_t-P^*)\\&+\sum_{t=1}^{t^*}\Big[\frac{1}{\eta_th_t} + 2(C_y^2+2\sigma_t^2)\{(1-q_t)h_t+q_th_t^{2}\}\Big]\\
     \leq&\sum_{t=1}^T\frac{C_\eta}{t}(C_y^4 + 12C_y^2\sigma_t^2 + 24\sigma_t^4)\{(1-q_t)h_t^{5}+q_th_t^{6}\}-\sum_{t=1}^T\eE b_t(P_t-P^*)\\
     &+\sum_{t=1}^{t^*}\Big[\frac{t}{C_\eta h_t} + 2(C_y^2+2\sigma_t^2)\{(1-q_t)h_t+q_th_t^{2}\}\Big],
\end{aligned}
\end{equation}
where the second inequality follows from choosing $\eta_t = C_{\eta}t^{-1}$ for a sufficiently large positive constant $C_\eta$. According to the definition of $\sigma_t$, the terms involving $\sigma_t$ in \eqref{eq:naive3} decrease as $\varepsilon_{Y_t}$ increases. Moreover, under $h_t\ge2$, both $(1-q_t)h_t+q_th_t^{2}$ and $(1-q_t)h_t^{5}+q_th_t^{6}$ increase with $q_t$, while $q_t = 1/(1+\exp(\varepsilon_{Z_t}))$ decreases as $\varepsilon_{Z_t}$ increases. Therefore, we adopt the budget allocation $\varepsilon_{Y_t} = \varepsilon_Y = \varepsilon_G/2$ and $\varepsilon_{Z_t} = \varepsilon_Z = \varepsilon_G/2$, $t\in[T]$, as a balanced allocation of the privacy budget. Applying these to \eqref{eq:naive3} yields
\begin{align*}
   \eE(\cR_T) \leq& C_\eta\Big(C_y^4 +  \frac{192C_y^4}{\varepsilon_G^2} +  \frac{6144C_y^4}{\varepsilon_G^4}\Big) \sum_{t=1}^T \Big\{\frac{(1-q)h_t^5}{t}+\frac{qh_t^6}{ t}\Big\}\\
   &+3\Big(C_y^2q+\frac{32C_y^2}{\varepsilon_G^2}\Big)\sum_{t=1}^Th_t^3+\sum_{t=1}^{t^*}\Big[\frac{t}{C_\eta h_t} + 2\Big(C_y^2+\frac{32C_y^2}{\varepsilon_G^2}\Big)\{(1-q)h_t+qh_t^{2}\}\Big]\\
   \leq&C_\eta\Big(C_y^4 +  \frac{192C_y^4}{\varepsilon_G^2} +  \frac{6144C_y^4}{\varepsilon_G^4}\Big) \{(1-q)h_T^5+qh_T^6\}\sum_{t=1}^T \frac{1}{t}\\
   &+3h_T^3T\Big(C_y^2q+\frac{32C_y^2}{\varepsilon_G^2}\Big)+\frac{t^*(t^*+1)}{4C_\eta}+2\Big(C_y^2+\frac{32C_y^2}{\varepsilon_G^2}\Big)\{(1-q)t^*h_{t^*}+qt^*h_{t^*}^2\}\\
   \leq&C_\eta \Big(C_y^4 +  \frac{192C_y^4}{\varepsilon_G^2} +  \frac{6144C_y^4}{\varepsilon_G^4} \Big)\{(1-q)h_T^{5}+qh_T^{6}\}(\log T+1)+\\&3h_T^3T\Big(C_y^2q+\frac{32C_y^2}{\varepsilon_G^2}\Big)+\frac{t^*(t^*+1)}{4C_\eta}+2\Big(C_y^2+\frac{32C_y^2}{\varepsilon_G^2}\Big)\{(1-q)t^*h_{t^*}+qt^*h_{t^*}^2\},
\end{align*}
where $q:=1/\{1+\exp(\varepsilon_{G}/2)\}$, the first inequality follows from the fact that $|-\sum_{t=1}^T\eE b_t(P_t-P^*)|\leq \sum_{t=1}^T\eE(|b_t||P_t-P^*|)\leq 3(C_y^2q_t+2\sigma_t^2)\sum_{t=1}^Th_t^3$, the
second inequality follows from the condition that the truncation parameter $h_t$ is non-decreasing as well as $h_1=2$, and the third inequality follows from the fact that $\sum_{t=1}^Tt^{-1}\le1+\log T$.

Since $h_t\to\infty$ as $t\to\infty$, it guarantees that $t^*$ and $h_{t^*}$ are both independent of $T$. Using $q\le 8/\varepsilon_G^2$ and considering the cases $\varepsilon_G\le1$ and $\varepsilon_G>1$, the bound above yields
\begin{equation}\label{eq:naive-3}
\eE(\cR_T)=O\Big(h_T^5\log T+\frac{h_T^6\log T(1+\varepsilon_G^{-4})}{1+\exp({\varepsilon_G/2})}+\frac{h_T^3T}{\varepsilon_G^2}\Big).
\end{equation}
The proof of Theorem~\ref{supthm:naive} is complete. \hfill\qedsymbol

Together with Assumption~\ref{ass:RT}, Theorem~\ref{supthm:naive} further implies that under the conditions $\varepsilon_G \gg h_T^{3/2}$ and $h_T=o(T^{1/5}(\log T)^{-1/5})$, we have $\eE(\cR_T)=o(T)$ as detailed below: (i) the condition $\varepsilon_G \gg h_T^{3/2}$ yields that $h_T^3T/\varepsilon_G^2 = o(T)$; (ii) the condition $\varepsilon_G \gg h_T^{3/2}$ and $h_T=o(T^{1/5}(\log T)^{-1/5})$ leads to $h_T^6\log T(1+\varepsilon_G^{-4})/\{1+\exp({\varepsilon_G/2})\}=o(\log T)=o(T)$. Thus, all three terms in~\eqref{eq:naive-3} are $o(T)$.

\section{Further methodology and derivations}
\label{supsec:method}

\subsection{Theoretical guarantees for the non-private regression-adjusted ANA}
\label{supsec:benchmark}

In this section, we establish finite-sample regret bounds for the non-private regression-adjusted ANA design introduced in Section~\ref{subsec:non-privateANA}. Under Assumption~\ref{ass:RT}, we next show that a slowly growing truncation sequence and fixed ridge regularization yield sublinear expected Neyman regret, and the variance-regret relationship in \eqref{eq:variance-regret} then implies asymptotic variance optimality.

We now establish two finite-sample bounds in Propositions~\ref{prop:new2}--\ref{prop:new1} below for expected prediction and allocation regrets, respectively, and then obtain the bound in the following theorem for the expected Neyman regret given the decomposition in \eqref{eq:decomposition}. The following proposition gives a finite-sample bound on $\eE(\cR_T^{(\beta)})$.

\begin{proposition}
\label{prop:new2}
    Suppose that Assumptions~\ref{ass:XY_new}--\ref{ass:prefix_new} hold, $h_t$ is non-decreasing, and $\{\lambda_t\}$ is a positive non-decreasing sequence. Then, we have
     \begin{align*}
      \eE(\cR_T^{(\beta)})\le&d\kappa_E^2(C_y+2C_XK_\lambda)^2h_T^2\log\Big(\frac{\lambda_{T+1}+TC_X^2/d}{\lambda_1}\Big)+4\kappa_E^2C_\beta^2\lambda_{T+1}\\=&O\big(h_T^2\log(\lambda_{T+1}+T)+\lambda_{T+1}\big),
     \end{align*}
     where $K_\lambda$ is defined in Lemma~\ref{lem:bound} and $\kappa_E:=\sqrt{\cE(0)/\cE(1)}\vee\sqrt{\cE(1)/\cE(0)}$.
\end{proposition}

The following proposition then
bounds $\eE(\cR_T^{(p)})$ for the ANA design.

\begin{proposition}
\label{prop:new1}
    Suppose that the conditions of Proposition~\ref{prop:new2} hold,
    $h_1=2$ and $h_t\to\infty$ as $t\to\infty$, and $\eta_t=C_\eta t^{-1/2}$ for a positive constant $C_\eta$. Then, we have
    \begin{align*}
        \eE(\cR_T^{(p)})\le& \frac{\sqrt{T}}{2C_\eta}+2C_\eta(C_y+C_XK_\lambda h_T)^4h_T^5\sqrt{T} +\frac{(t^*+1)^{3/2}}{2C_{\eta}}+2(C_y+C_XK_\lambda h_{t^*})^2t^*h_{t^*}\\
    =&O\big(h_T^9\sqrt{T} \big),
    \end{align*}
    where $K_\lambda$ is defined in Lemma~\ref{lem:bound} and $t^*$ denotes the smallest integer such that $h_{t^*}\ge 1+C_y/c_E$.
\end{proposition}

Theorem~\ref{thm:new} combines Propositions~\ref{prop:new2}--\ref{prop:new1} to obtain a finite-sample bound on $\eE(\cR_T)$.

\begin{theorem}
\label{thm:new}
    Suppose that the conditions of Proposition~\ref{prop:new1} hold. Then, we have
    \begin{align*}
        \eE(\cR_T)\le& \frac{\sqrt{T}}{2C_\eta}+2C_\eta(C_y+C_XK_\lambda h_T)^4h_T^5\sqrt{T} +\frac{(t^*+1)^{3/2}}{2C_{\eta}}+2(C_y+C_XK_\lambda h_{t^*})^2t^*h_{t^*}\\&+d\kappa_E^2(C_y+2C_XK_\lambda)^2h_T^2\log\Big(\frac{\lambda_{T+1}+TC_X^2/d}{\lambda_1}\Big)+4\kappa_E^2C_\beta^2\lambda_{T+1}\\=&O\big(h_T^9\sqrt{T}+h_T^2\log(\lambda_{T+1}+T)+\lambda_{T+1}\big),
    \end{align*}
    where $K_\lambda$, $\kappa_E$ and $t^*$ are defined in Propositions~\ref{prop:new2}--\ref{prop:new1}. In particular, if $h_t=O(\log t)$ and $\lambda_t\equiv\lambda$ for some fixed $\lambda>0$, then we have $\eE(\cR_T)=\widetilde{O}\big(\sqrt{T}\big)$.
\end{theorem}

Theorem~\ref{thm:new} establishes a near-$\sqrt{T}$ bound on the expected Neyman regret under a fixed ridge parameter $\lambda_t\equiv\lambda>0$ and $h_t=O(\log t)$, consistent with the relevant regret analysis in \citet{chen2026sigmoid}. Comparing this result with Theorem~\ref{thm:dpnew} allows us to quantify the additional regret induced by privacy perturbations.

\subsubsection{Proof of Proposition~\ref{prop:new2}}
We first introduce the following notation. Specifically, we define the joint coefficients as
\begin{align*}
    \btheta_t:=&\sqrt{\frac{\cE(0)}{\cE(1)}}\bbeta_t(1)+\sqrt{\frac{\cE(1)}{\cE(0)}}\bbeta_t(0),\quad \btheta^*:=\sqrt{\frac{\cE(0)}{\cE(1)}}\bbeta^*(1)+\sqrt{\frac{\cE(1)}{\cE(0)}}\bbeta^*(0),\\
    V_t:=&\frac{Z_tY_t}{P_t}\sqrt{\frac{\cE(0)}{\cE(1)}}+\frac{(1-Z_t)Y_t}{1-P_t}\sqrt{\frac{\cE(1)}{\cE(0)}},\quad v_t:= y_t(1)\sqrt{\frac{\cE(0)}{\cE(1)}}+y_t(0)\sqrt{\frac{\cE(1)}{\cE(0)}},
\end{align*}
and the corresponding full-information loss function and pseudo loss function are defined as
$$
\ell_t(\btheta):=(v_t-\bX_t^\T\btheta)^2,\quad\widehat{\ell}_t(\btheta):=(V_t-\bX_t^\T\btheta)^2.
$$
Then we introduce the following technical lemmas.
\begin{lemma}
\label{lem:new2-1}
    For every $t\in[T]$, the joint coefficient $\btheta_t$ is the unique minimizer that satisfies
    $$
    \btheta_t = \underset{\btheta\in \eR^d}{\argmin}\Big\{\sum_{s=1}^{t-1}\widehat{\ell}_s(\btheta)+\lambda_t\|\btheta\|_2^2\Big\}.$$
    Moreover, $\eE(\cR_T^{(\beta)})=\eE\sum_{t=1}^T\{\widehat{\ell}_t(\btheta_t)-\widehat{\ell}_t(\btheta^*)\}.$
\end{lemma}
\begin{proof}
    According to the definition of $\btheta_t$ and $\bbeta_t(z)$, it follows that
    \begin{align}
        \btheta_t =& \sqrt{\frac{\cE(0)}{\cE(1)}}(\bS_{t-1}+\lambda_t\bI_d)^{-1}\sum_{s=1}^{t-1}\frac{\bX_sZ_sY_s}{P_s}+\sqrt{\frac{\cE(1)}{\cE(0)}}(\bS_{t-1}+\lambda_t\bI_d)^{-1}\sum_{s=1}^{t-1}\frac{\bX_s(1-Z_s)Y_s}{1-P_s}\nonumber\\
        =&(\bS_{t-1}+\lambda_t\bI_d)^{-1}\sum_{s=1}^{t-1}\bX_sV_s.\label{eq:propnew-6}
    \end{align}
    Then consider the regularized objective function $\sum_{s=1}^{t-1}\widehat{\ell}_s(\btheta)+\lambda_t\|\btheta\|_2^2$. Taking the gradient with respect to $\btheta$ and setting it equal to zero, we obtain
    \begin{equation*}
    -2\sum_{s=1}^{t-1}\bX_s(V_s-\bX_s^\T\btheta)+2\lambda_t\btheta = 2(\bS_{t-1}+\lambda_t\bI_d)\btheta-2\sum_{s=1}^{t-1}\bX_s V_s=0.
    \end{equation*}
    Combining \eqref{eq:propnew-6} and the convexity of the objective function, which follows from the fact that $\lambda_t>0$ and $\bS_{t-1}+\lambda_t\bI_d$ is positive definite, it follows that $\btheta_t$ is the unique minimizer.

    Besides, according to the fact that $\eE(V_t|\cF_{t-1})=v_t$, then we have
    $$
    \eE\{\widehat{\ell}_t(\btheta)|\cF_{t-1}\} = \ell_t(\btheta)+\eE\{(V_t-v_t)^2|\cF_{t-1}\},
    $$
    where the equality follows from the fact that $\widehat{\ell}_t(\btheta) = \ell_t(\btheta)+2(V_t-v_t)(v_t-\bX_t^\T\btheta)+(V_t-v_t)^2.$ Plugging in $\btheta=\btheta_t$ and $\btheta=\btheta^*$ respectively derives that
    $$
    \eE\{\widehat{\ell}_t(\btheta_t)-\widehat{\ell}_t(\btheta^*)|\cF_{t-1}\} = \ell_t(\btheta_t)-\ell_t(\btheta^*).
    $$
    Summing over $t\in[T]$ and taking expectations on both sides along with the definition $\eE(\cR_T^{(\beta)}) = \eE\{\sum_{t=1}^T \ell_t(\btheta_t)-\sum_{t=1}^T \ell_t(\btheta^*)\}$ then gives the desired result.
\end{proof}

\begin{lemma}
\label{lem:new2-2}
    Under Lemma~\ref{lem:bound}, for every $t\in[T]$, it follows that
    $$
    \|\btheta_t\|_2\le2\kappa_EK_\lambda h_t,\quad |V_t-\bX_t^\T\btheta_t|\le\kappa_E(C_y+2C_XK_\lambda)h_t,\quad \|\btheta^*\|_2\le2\kappa_E C_\beta,
    $$
    where $\kappa_E:=\sqrt{\cE(0)/\cE(1)}\vee\sqrt{\cE(1)/\cE(0)}$.
\end{lemma}
\begin{proof}
    According to Lemma~\ref{lem:bound}, we have
    $$
    \|\btheta_t\|_2 \le \sqrt{\frac{\cE(0)}{\cE(1)}}K_\lambda h_t+\sqrt{\frac{\cE(1)}{\cE(0)}}K_\lambda h_t\le2\kappa_EK_\lambda h_t.
    $$
    Combining with Assumption~\ref{ass:XY_new}, we further obtain
    $$
    |V_t-\bX_t^\T\btheta_t|\le|V_t|+\|\bX_t\|_2\|\btheta_t\|_2 \le\kappa_EC_yh_t+2\kappa_EC_XK_\lambda h_t\le\kappa_E(C_y+2C_XK_\lambda)h_t,
    $$
    where the second inequality follows from the fact that $1/P_t\le h_t$ and $1/(1-P_t)\le h_t$. In a similar spirit, it follows that
    $$
    \|\btheta^*\|_2\le\sqrt{\frac{\cE(0)}{\cE(1)}}C_\beta+\sqrt{\frac{\cE(1)}{\cE(0)}}C_\beta\le2\kappa_E C_\beta,
    $$
    which completes the proof.
\end{proof}

We are now ready to prove
Proposition~\ref{prop:new2}. To accommodate the time-varying regularization sequence, we introduce the regularized objective $L_t(\btheta):=\sum_{s=1}^{t-1}\widehat{\ell}_s(\btheta)+\lambda_t\|\btheta\|_2^2$, so that, by Lemma~\ref{lem:new2-1}, $\btheta_t=\argmin_{\btheta\in\mathbb{R}^d}L_t(\btheta).$ We further define the auxiliary objective
$\widetilde{L}_{t+1}(\btheta):=\sum_{s=1}^{t}\widehat{\ell}_s(\btheta)+\lambda_t\|\btheta\|_2^2$ and let $\widetilde{\btheta}_{t+1}
:=\argmin_{\btheta\in\mathbb{R}^d}\widetilde{L}_{t+1}(\btheta)$. The auxiliary objective $\widetilde L_{t+1}$ differs from $L_{t+1}$ only in that it retains the previous ridge parameter $\lambda_t$ instead of $\lambda_{t+1}$.

According to Lemma~\ref{lem:new2-1}, it suffices to bound $\eE\sum_{t=1}^T\{\widehat{\ell}_t(\btheta_t)-\widehat{\ell}_t(\btheta^*)\}$. Adding and subtracting
$\widetilde{L}_{t+1}(\widetilde{\btheta}_{t+1})$
and noting that the optimality of
$\widetilde{\btheta}_{t+1}$ implies $\widetilde{L}_{t+1}(\widetilde{\btheta}_{t+1})\le\widetilde{L}_{t+1}(\btheta_{t+1})$, we obtain
\begin{align*}
\widehat{\ell}_t(\btheta_t)=&\widetilde{L}_{t+1}(\btheta_t)-L_t(\btheta_t)\\\le&\widetilde{L}_{t+1}(\btheta_t)-\widetilde{L}_{t+1}(\widetilde{\btheta}_{t+1})+L_{t+1}(\btheta_{t+1})-L_t(\theta_t)-(\lambda_{t+1}-\lambda_t)\|\theta_{t+1}\|_2^2.
\end{align*}
Summing over $t\in[T]$ and noting that $L_1(\btheta_1)=0$, it follows that
\begin{align*}
\sum_{t=1}^T\widehat{\ell}_t(\btheta_t)\le&\sum_{t=1}^T
\Big\{\widetilde{L}_{t+1}(\btheta_t)-\widetilde{L}_{t+1}(\widetilde{\btheta}_{t+1})\Big\}
+L_{T+1}(\btheta_{T+1})-\sum_{t=1}^T(\lambda_{t+1}-\lambda_t)\|\btheta_{t+1}\|_2^2\\\le&\sum_{t=1}^T
\Big\{\widetilde{L}_{t+1}(\btheta_t)-\widetilde{L}_{t+1}(\widetilde{\btheta}_{t+1})\Big\}+\sum_{t=1}^T
\widehat{\ell}_t(\btheta^*)+\lambda_{T+1}\|\btheta^*\|_2^2,
\end{align*}
where the second inequality follows from the fact that $\btheta_{T+1}$ minimizes $L_{T+1}$ and the monotonicity of $\lambda_t$. Therefore, we have
\begin{equation}
\label{eq:propnew-8}
    \sum_{t=1}^T\{\widehat{\ell}_t(\btheta_t)-\widehat{\ell}_t(\btheta^*)\}\le\sum_{t=1}^T
\Big\{\widetilde{L}_{t+1}(\btheta_t)-\widetilde{L}_{t+1}(\widetilde{\btheta}_{t+1})\Big\}+
\lambda_{T+1}\|\theta^*\|_2^2.
\end{equation}

We next bound the successive objective differences in \eqref{eq:propnew-8}. Since $\widetilde{L}_{t+1}$ is quadratic and $\widetilde{\btheta}_{t+1}$ is its minimizer, by the same argument as in the proof of Lemma~\ref{lem:new2-1}, direct calculation gives
\begin{align*}\widetilde{L}_{t+1}(\btheta_t)-\widetilde{L}_{t+1}(\widetilde{\btheta}_{t+1})=&(\btheta_t-\widetilde{\btheta}_{t+1})^{\T}(\bS_t+\lambda_t \bI_d)(\btheta_t-\widetilde{\btheta}_{t+1})\\=&(V_t-\bX_t^{\T}\btheta_t)^2\bX_t^{\T}(\bS_t+\lambda_t \bI_d)^{-1}\bX_t\\=&(V_t-\bX_t^{\T}\btheta_t)^2\Big[\bX_t^\T(\bS_{t-1}+\lambda_t\bI_d)^{-1}\bX_t-\frac{\{\bX_t^\T(\bS_{t-1}+\lambda_t\bI_d)^{-1}\bX_t\}^2}{1+\bX_t^\T(\bS_{t-1}+\lambda_tI_d)^{-1}\bX_t}\Big]\\\le&(V_t-\bX_t^{\T}\btheta_t)^2\log\frac{\det(\bS_t+\lambda_t\bI_d)}{\det(\bS_{t-1}+\lambda_t\bI_d)}\\\le&(V_t-\bX_t^{\T}\btheta_t)^2\log\frac{\det(\bS_t+\lambda_{t+1}\bI_d)}{\det(\bS_{t-1}+\lambda_t\bI_d)},
\end{align*}
where the second equality follows from the fact that $\widetilde{\btheta}_{t+1}-\btheta_t=(\bS_t+\lambda_t \bI_d)^{-1}\bX_t(V_t-\bX_t^{\T}\btheta_t)$, the third equality follows from the Sherman-Morrison formula, the first inequality follows from the matrix determinant lemma as well as the fact that $x/(1+x)\le\log(1+x)$, and the second inequality follows from the fact that $\lambda_{t+1}\ge\lambda_t$. Summing over $t\in[T]$, we obtain
\begin{equation}
\label{eq:propnew-9}
\begin{aligned}
\sum_{t=1}^T\Big\{\widetilde{L}_{t+1}(\btheta_t)-\widetilde{L}_{t+1}(\widetilde{\btheta}_{t+1})\Big\}\le&\sum_{t=1}^T\Big\{(V_t-\bX_t^{\T}\btheta_t)^2\log\frac{\det(\bS_t+\lambda_{t+1}\bI_d)}{\det(\bS_{t-1}+\lambda_t\bI_d)}\Big\}\\\le&\kappa_E^2(C_y+2C_XK_\lambda)^2h_T^2\sum_{t=1}^T\log\frac{\det(\bS_t+\lambda_{t+1}\bI_d)}{\det(\bS_{t-1}+\lambda_t\bI_d)}\\=&\kappa_E^2(C_y+2C_XK_\lambda)^2h_T^2\log\frac{\det(\bS_T+\lambda_{T+1}\bI_d)}{\lambda_1^d}\\\le&d\kappa_E^2(C_y+2C_XK_\lambda)^2h_T^2\log\Big(\frac{\lambda_{T+1}+TC_X^2/d}{\lambda_1}\Big),
\end{aligned}
\end{equation}
where the second inequality follows from Lemma~\ref{lem:new2-2} and the monotonicity of the truncation parameter $h_t$, the third inequality follows from Assumption~\ref{ass:XY_new} as well as the determinant-trace inequality.

Combining~\eqref{eq:propnew-8}--\eqref{eq:propnew-9} and taking expectations on both sides, we then derive an upper bound of $\eE(\cR_T^{(\beta)})$ as follows:
\begin{align*}
    \eE(\cR_T^{(\beta)})=&\eE\sum_{t=1}^T\{\widehat{\ell}_t(\btheta_t)-\widehat{\ell}_t(\btheta^*)\}\\\le& d\kappa_E^2(C_y+2C_XK_\lambda)^2h_T^2\log\Big(\frac{\lambda_{T+1}+TC_X^2/d}{\lambda_1}\Big)+\lambda_{T+1}\|\theta^*\|_2^2\\\le& d\kappa_E^2(C_y+2C_XK_\lambda)^2h_T^2\log\Big(\frac{\lambda_{T+1}+TC_X^2/d}{\lambda_1}\Big)+4\kappa_E^2C_\beta^2\lambda_{T+1}\\=&O\Big(h_T^2\log(\lambda_{T+1}+T)+\lambda_{T+1}\Big),
\end{align*}
where the second inequality follows from Lemma~\ref{lem:new2-2} and the second equality follows from the fact that $c_E\le\cE(z)\le\{T^{-1}\sum_{t=1}^Ty_t(z)^2\}^{1/2}\le C_y$, and thus $\kappa_E\le(C_y/c_E)^{1/2}$. The proof is complete. \hfill\qedsymbol

\subsubsection{Proof of Proposition~\ref{prop:new1}}
We first introduce the following technical lemma.

\begin{lemma}
\label{lem:new_mom}
    Under Assumptions~\ref{ass:XY_new}--\ref{ass:prefix_new}, it follows that
    $$
    \eE(G_t^2|\cF_{t-1})\le2(C_y+C_XK_\lambda h_t)^4h_t^5,\quad\eE(|G_t||\cF_{t-1})\le 2(C_y+C_XK_\lambda h_t)^2h_t^2.
    $$
\end{lemma}
\begin{proof}
    According to Assumption~\ref{ass:XY_new} as well as Lemma~\ref{lem:bound}, we have $|y_t(z) - \bX_t^{\T}\bbeta_t(z)|\le C_y+C_XK_\lambda h_t$, $z\in\{0,1\}$. By the definition of $G_t$, it follows that
    \begin{align*}
    \eE(G_t^2|\cF_{t-1})&= \frac{(y_t(1) - \bX_t^{\T}\bbeta_t(1))^4}{P_t^5}+\frac{(y_t(0) - \bX_t^{\T}\bbeta_t(0))^4}{(1-P_t)^5}\leq 2(C_y+C_XK_\lambda h_t)^4h_t^5,\\
    \eE(|G_t||\cF_{t-1})&=\frac{(y_t(1) - \bX_t^{\T}\bbeta_t(1))^2}{P_t^2}+\frac{(y_t(0) - \bX_t^{\T}\bbeta_t(0))^2}{(1-P_t)^2}\le 2(C_y+C_XK_\lambda h_t)^2h_t^2,
     \end{align*}
where the first inequality follows from the fact that $1/P_t\le h_t$ and $1/(1-P_t)\le h_t$. By the law of iterated expectations, the deterministic conditional moment bound also holds unconditionally.
\end{proof}

We are now ready to prove Proposition~\ref{prop:new1}. Under Assumption~\ref{ass:XY_new}, if $t\ge t^*$, where $t^*$ is the smallest integer such that $h_{t^*}\ge1+C_y/c_E$, then one can show that $P^*\in[1/h_t,1-1/h_t]$. The result follows first from the fact that $\cE(z)^2\le T^{-1}\sum_{t=1}^Ty_t(z)^2$, and then immediately by plugging in Assumption~\ref{ass:XY_new}.

Since $P_{t+1}$ is projected onto $[h^{-1}_{t+1},1-h^{-1}_{t+1}]$, Lemma C.1 of \citet{dai2023clip} first yields the corresponding bound with $h_{t+1}$. As $\{h_t\}$ is non-decreasing, the following slightly looser bound holds, with only a change of notation to match that used in this paper:
\begin{equation}
\label{eq:propnew-2}
   |P_{t+1} - P^*| \le |(P_t - \eta_tG_t)-P^*| + (1/h_t)\cdot I(P^* \notin [1/h_t,1-1/h_t]),\  \forall t\in[T].
\end{equation}
Squaring both sides of \eqref{eq:propnew-2} and proceeding as in the proof of the corresponding non-covariate result, it follows that
\begin{equation}
\label{eq:propnew-3}
 G_t(P_t - P^*) \leq \frac{1}{2\eta_t}\{(P_t - P^*)^2 - (P_{t+1}-P^*)^2\} + \frac{\eta_t}{2}G_t^2 + I(t \leq t^*)\Big(\frac{1}{\eta_th_t} + \frac{|G_t|}{h_t}\Big).
\end{equation}
This follows from $|(P_t - \eta_tG_t)-P^*|\le 1-1/h_t+\eta_t|G_t|$, which, in turn, follows from the fact that $P_t\in[1/h_t,1-1/h_t]$ and $P^*\in(0,1)$. Since the quantities
$P_t$, $\bbeta_t(1)$, and $\bbeta_t(0)$ conditional on $\cF_{t-1}$ are fixed, hence
$$
\eE\{G_t|\cF_{t-1}\}=-\frac{(y_t(1)-\bX_t^{\T}\bbeta_t(1))^2}{P_t^2}+\frac{(y_t(0)-\bX_t^{\T}\bbeta_t(0))^2}{(1-P_t)^2}=q^\prime_t(P_t).
$$
Taking conditional expectations on both sides of
\eqref{eq:propnew-3} and applying
Lemma~\ref{lem:new_mom} therefore yields
\begin{equation}
\label{eq:propnew-4}
\begin{aligned}
(P_t - P^*)q_t'(P_t)
 \leq &\frac{1}{2\eta_t}[(P_t - P^*)^2 - \eE\{(P_{t+1}-P^*)^2|\cF_{t-1}\}]   \\&+\eta_t(C_y+C_XK_\lambda h_t)^4h_t^5+I(t \leq t^*)\Big\{\frac{1}{\eta_th_t} + 2(C_y+C_XK_\lambda h_t)^2h_t\Big\}.
\end{aligned}
\end{equation}

Since $q_t^{''}(p)=2(y_t(1) - \bX_t^{\T}\bbeta_t(1))^2/p^3+2(y_t(0) - \bX_t^{\T}\bbeta_t(0)\big)^2/(1-p)^3\ge0$, $q_t$ is convex on $(0,1)$, and hence
$$
q_t(P_t)-q_t(P^*)\le q_t'(P_t)(P_t-P^*).
$$
Combining this inequality with \eqref{eq:propnew-4}
and then taking expectations gives
\begin{align*}
    \eE\{q_t(P_t) - q_t(P^*)\} \leq &\frac{1}{2\eta_t}\{\eE(P_t - P^*)^2 - \eE(P_{t+1}-P^*)^2\} + \eta_t(C_y+C_XK_\lambda h_t)^4h_t^5 \\
&+I(t \leq t^*)\Big\{\frac{1}{\eta_th_t} + 2(C_y+C_XK_\lambda h_t)^2h_t\Big\}.
\end{align*}
Summing over $t\in[T]$, we then derive an upper bound of $\eE(\cR_T^{(p)})$ as follows:
\begin{align*}
    \eE(\cR_T^{(p)})\le &\frac{1}{2\eta_1}\eE(P_1 - P^*)^2-\frac{1}{2\eta_T}\eE(P_{T+1} - P^*)^2+\sum_{t=2}^{T} \Big(\frac{1}{2\eta_t}-\frac{1}{2\eta_{t-1}}\Big)\eE(P_t - P^*)^2\\
&+\sum_{t=1}^T\eta_t(C_y+C_XK_\lambda h_t)^4h_t^5 +\sum_{t=1}^{t^*}\Big\{\frac{1}{\eta_th_t} + 2(C_y+C_XK_\lambda h_t)^2h_t\Big\}\\
\leq& \frac{\sqrt{T}}{2C_\eta}+\sum_{t=1}^T\frac{C_\eta(C_y+C_XK_\lambda h_t)^4h_t^5}{\sqrt{t}}+\sum_{t=1}^{t^*}\Big\{\frac{\sqrt{t}}{C_\eta h_t} + 2(C_y+C_XK_\lambda h_t)^2h_t\Big\}\\\le& \frac{\sqrt{T}}{2C_\eta}+C_\eta(C_y+C_XK_{\lambda} h_T)^4h_T^5\sum_{t=1}^T\frac{1}{\sqrt{t}}+\frac{1}{2C_{\eta}}\sum_{t=1}^{t^*}\sqrt{t}+2(C_y+C_XK_\lambda h_{t^*})^2t^*h_{t^*} \\
    \le& \frac{\sqrt{T}}{2C_\eta}+2C_\eta(C_y+C_XK_\lambda h_T)^4h_T^5\sqrt{T} +\frac{(t^*+1)^{3/2}}{2C_{\eta}}+2(C_y+C_XK_\lambda h_{t^*})^2t^*h_{t^*}\\
    =&O\big(h_T^9\sqrt{T} \big),
\end{align*}
where the second inequality follows from choosing $\eta_t=C_\eta t^{-1/2}$ with a positive constant $C_\eta$ and the fact that $(P_t - P^*)^2\le1$ for every $t\in[T]$, the third inequality uses the monotonicity of the truncation sequence $h_t$ together with $h_1=2$, and the fourth inequality follows from the standard bound $\sum_{t=1}^T t^{-1/2}\le2\sqrt{T}$ as well as  $\sum_{t=1}^{t^*}\sqrt{t}\le(t^*+1)^{3/2}$. The proof is complete. \hfill\qedsymbol

\subsubsection{Proof of Theorem~\ref{thm:new}}
By the decomposition in \eqref{eq:decomposition} and the bounds established in Propositions~\ref{prop:new2}--\ref{prop:new1}, we obtain
\begin{align*}\eE(\cR_T)=&\eE(\cR_T^{(p)})+\eE(\cR_T^{(\beta)})\\\le& \frac{\sqrt{T}}{2C_\eta}+2C_\eta(C_y+C_XK_\lambda h_T)^4h_T^5\sqrt{T} +\frac{(t^*+1)^{3/2}}{2C_{\eta}}+2(C_y+C_XK_\lambda h_{t^*})^2t^*h_{t^*}\\&+d\kappa_E^2(C_y+2C_XK_\lambda)^2h_T^2\log\Big(\frac{\lambda_{T+1}+TC_X^2/d}{\lambda_1}\Big)+4\kappa_E^2C_\beta^2\lambda_{T+1}\\=&O\big(h_T^9\sqrt{T}+h_T^2\log(\lambda_{T+1}+T)+\lambda_{T+1}\big),
\end{align*}
where $K_\lambda$, $\kappa_E$, and $t^*$ are defined in Propositions~\ref{prop:new2}--\ref{prop:new1}. The proof is complete. \hfill\qedsymbol

\subsection{A sufficient condition for Assumption~\ref{ass:normality}(ii)}
\label{supsec:E}
Assumption~\ref{ass:normality}(ii), adapted from \citet{li2026}, involves the randomness of both the allocation probabilities and the regression coefficients. Under the conditions of Corollary~\ref{cor:dp}, replacing $\bbeta_t(z)$ by $\eE\bbeta_t^{\mathrm{np}}(z)$ in $f_t$ has an asymptotically negligible effect on the time-averaged loss in $L^1$. The following proposition therefore establishes a sufficient condition on the variability of $P_t$ for Assumption~\ref{ass:normality}(ii) to hold.
\begin{proposition}
\label{prop:stability}
Suppose that the conditions of Corollary~\ref{cor:dp} hold. If
\begin{equation}
\label{eq:dp_allocation_stability}
\frac{1}{T}\sum_{t=1}^T(C_y+C_XK_\lambda h_t)^4h_t^4\var(P_t)\to0,
\end{equation}
where $K_\lambda$ is defined in Lemma~\ref{lem:bound} with $\lambda_1=\lambda$, then Assumption~5(ii) holds.
\end{proposition}
\begin{proof}
We first control the fluctuations of the private coefficients around the deterministic vectors $\eE\bbeta_t^{\mathrm{np}}(z)$, where $\bbeta_t^{\mathrm{np}}(z)=(\bS_{t-1}+\lambda\bI_d)^{-1}\bbb_{t-1}(z)$ is computed along the DP-ANA allocation sequence. By Lemma~\ref{lem:bound}, $\|\eE\bbeta_t^{\mathrm{np}}(z)\|_2\le \eE\|\bbeta_t^{\mathrm{np}}(z)\|_2\le K_\lambda h_t$. For $t\ge2$, conditional unbiasedness of the IPW increments and orthogonality of martingale differences give
\[
\eE\|\bbb_{t-1}(z)-\eE\bbb_{t-1}(z)\|_2^2\le C_X^2C_y^2\sum_{s=1}^{t-1}h_s.
\]
Since $\bS_{t-1}$ is deterministic and $\|(\bS_{t-1}+\lambda\bI_d)^{-1}\|\le K_\lambda/\{C_XC_y(t-1)\}$, it follows that
\begin{align*}
\eE\|\bbeta_t^{\mathrm{np}}(z)-\eE\bbeta_t^{\mathrm{np}}(z)\|_2^2\le\frac{K_\lambda^2}{(t-1)^2}\sum_{s=1}^{t-1}h_s\le\frac{K_\lambda^2h_t}{t-1},
\end{align*}
where the last inequality follows from the monotonicity of $h_t$. Consequently, Minkowski's inequality and
Lemma~\ref{lem:dpmom}(i) yield
\begin{equation}
\begin{aligned}
\Big\{\eE\|\bbeta_t(z)-\eE\bbeta_t^{\mathrm{np}}(z)\|_2^2\Big\}^{1/2}
&\le
\Big\{\eE\|\bbeta_t(z)-\bbeta_t^{\mathrm{np}}(z)\|_2^2\Big\}^{1/2}+\Big\{\eE\|\bbeta_t^{\mathrm{np}}(z)-\eE\bbeta_t^{\mathrm{np}}(z)\|_2^2\Big\}^{1/2}\\
&\le
\frac{K_\beta h_t+K_\lambda\sqrt{h_t}}{\sqrt{t-1}}
\le
\frac{(K_\beta+K_\lambda)h_t}{\sqrt{t-1}}.
\label{eq:dp_prediction_fluctuation}
\end{aligned}
\end{equation}

We next compare$f_t(P_t,\bbeta_t(1),\bbeta_t(0))$ with $f_t(P_t,\eE\bbeta_t^{\mathrm{np}}(1),\eE\bbeta_t^{\mathrm{np}}(0))$. By the definition of $f_t$, $P_t\in[h_t^{-1},1-h_t^{-1}]$, and $|y_t(z)-\bX_t^\T\eE\bbeta_t^{\mathrm{np}}(z)|\le C_y+C_XK_\lambda h_t$, we have
\begin{align*}
\Big|f_t(P_t,\bbeta_t(1),\bbeta_t(0))-f_t(P_t,\eE\bbeta_t^{\mathrm{np}}(1),\eE\bbeta_t^{\mathrm{np}}(0))\Big|
\le&4C_Xh_t(C_y+C_XK_\lambda h_t)\sum_{z\in\{0,1\}}\|\bbeta_t(z)-\eE\bbeta_t^{\mathrm{np}}(z)\|_2
\\
&+
2C_X^2h_t\sum_{z\in\{0,1\}}\|\bbeta_t(z)-\eE\bbeta_t^{\mathrm{np}}(z)\|_2^2.
\end{align*}
Taking expectations and applying \eqref{eq:dp_prediction_fluctuation} gives, for $t\ge2$,
\begin{align*}
\eE\Big|
f_t(P_t,\bbeta_t(1),\bbeta_t(0))-f_t(P_t,\eE\bbeta_t^{\mathrm{np}}(1),\eE\bbeta_t^{\mathrm{np}}(0))\Big|
\le&
\frac{8C_X(K_\beta+K_\lambda)h_t^2(C_y+C_XK_\lambda h_t)}{\sqrt{t-1}}
\\&+\frac{4C_X^2(K_\beta+K_\lambda)^2h_t^3}{t-1}.
\end{align*}
At $t=1$, the difference is zero because both coefficient vectors are initialized at $\boldsymbol{0}$.
Thus,
\begin{align}
&\frac1T\sum_{t=1}^T
\eE\Big|f_t(P_t,\bbeta_t(1),\bbeta_t(0))-f_t(P_t,\eE\bbeta_t^{\mathrm{np}}(1),\eE\bbeta_t^{\mathrm{np}}(0))
\Big|\nonumber\\
\le&
\frac{16C_X(K_\beta+K_\lambda)h_T^2
(C_y+C_XK_\lambda h_T)}{\sqrt T}
+\frac{4C_X^2(K_\beta+K_\lambda)^2h_T^3
(1+\log T)}{T}
\nonumber\\
=&
O\Big(\frac{h_T^3}{\sqrt T}+\frac{h_T^3(1+\log T)}{T}
\Big)
=o(1),
\label{eq:dp_variance_prediction_error}
\end{align}
where the inequality follows from the monotonicity of $h_t$ and standard bounds $\sum_{t=2}^T(t-1)^{-1/2}\le2\sqrt T$ and
$\sum_{t=2}^T(t-1)^{-1}\le1+\log T$, and the final equality follows from $h_T=O(\log T)$.

It remains to control the variation induced by $P_t$. For $p\in[h_t^{-1},1-h_t^{-1}]$, direct differentiation gives
\begin{align*}
\frac{\partial}{\partial p}
f_t(p,\eE\bbeta_t^{\mathrm{np}}(1),\eE\bbeta_t^{\mathrm{np}}(0))
=
-\frac{\{y_t(1)-\bX_t^\T\eE\bbeta_t^{\mathrm{np}}(1)\}^2}{p^2}
+
\frac{\{y_t(0)-\bX_t^\T\eE\bbeta_t^{\mathrm{np}}(0)\}^2}{(1-p)^2}.
\end{align*}
Hence, this function is
$2(C_y+C_XK_\lambda h_t)^2h_t^2$-Lipschitz on the
allocation interval.
For any square-integrable random variable $U$ and
an $L$-Lipschitz function $g$ on its support,
\[\var\{g(U)\}=
\frac12\eE\{g(U)-g(U')\}^2
\le L^2\var(U),
\]
where $U'$ is an independent copy of $U$.
Applying this inequality yields
\[
\var\big\{
f_t(P_t,\eE\bbeta_t^{\mathrm{np}}(1),\eE\bbeta_t^{\mathrm{np}}(0))
\big\}
\le
4(C_y+C_XK_\lambda h_t)^4h_t^4\var(P_t).
\]
Finally, applying the Cauchy-Schwarz inequality together with the above variance bound gives
\begin{align*}
&\eE\Bigg|
\frac1T\sum_{t=1}^T
\Big[f_t(P_t,\bbeta_t(1),\bbeta_t(0))-\eE\big\{
f_t(P_t,\bbeta_t(1),\bbeta_t(0))\big\}\Big]\Bigg|
\\
\le&
\frac2T\sum_{t=1}^T
\eE\Big|f_t(P_t,\bbeta_t(1),\bbeta_t(0))-f_t(P_t,\eE\bbeta_t^{\mathrm{np}}(1),\eE\bbeta_t^{\mathrm{np}}(0))\Big|
\\
&+\eE\Bigg|\frac1T\sum_{t=1}^T
\Big[
f_t(P_t,\eE\bbeta_t^{\mathrm{np}}(1),\eE\bbeta_t^{\mathrm{np}}(0))
-
\eE\big\{
f_t(P_t,\eE\bbeta_t^{\mathrm{np}}(1),\eE\bbeta_t^{\mathrm{np}}(0))
\big\}
\Big]
\Bigg|
\\
\le&
\frac2T\sum_{t=1}^T
\eE\Big|
f_t(P_t,\bbeta_t(1),\bbeta_t(0))
-f_t(P_t,\eE\bbeta_t^{\mathrm{np}}(1),\eE\bbeta_t^{\mathrm{np}}(0))
\Big|+
\Bigg[
\frac1T\sum_{t=1}^T
\var\big\{
f_t(P_t,\eE\bbeta_t^{\mathrm{np}}(1),\eE\bbeta_t^{\mathrm{np}}(0))
\big\}
\Bigg]^{1/2}
\\
\le&
\frac2T\sum_{t=1}^T\eE\Big|f_t(P_t,\bbeta_t(1),\bbeta_t(0))-f_t(P_t,\eE\bbeta_t^{\mathrm{np}}(1),\eE\bbeta_t^{\mathrm{np}}(0))\Big|+2\Bigg[
\frac1T\sum_{t=1}^T
(C_y+C_XK_\lambda h_t)^4h_t^4\var(P_t)\Bigg]^{1/2}\\
\to&0,
\end{align*}
where the convergence follows from \eqref{eq:dp_allocation_stability} and \eqref{eq:dp_variance_prediction_error}. Thus, the centered average converges to zero in $L^1$, and hence in probability, establishing Assumption~\ref{ass:normality}(ii).
\end{proof}

Condition~\eqref{eq:dp_allocation_stability} requires the average allocation variability to vanish after accounting for its amplification in the conditional variance. The factor $(C_y+C_XK_\lambda h_t)^4$ controls the squared residual contribution at the deterministic reference coefficients, while $h_t^4$ accounts for the sensitivity of the inverse-probability weights to changes in $P_t$. Under Corollary~\ref{cor:dp}, the additional variation from the private regression coefficients vanishes on average, so this allocation-stability condition is sufficient for Assumption~\ref{ass:normality}(ii).

\subsection{Regression-adjusted naive design}
\label{supsubsec:naive-regression}
In this section, we introduce the regression-adjusted naive design considered in Section~\ref{sec:simulation}, which extends the design without covariates presented in Sections~\ref{subsec:naive-comparison} and~\ref{supsubsec:naive-design} by directly privatizing individual records.

Specifically, the covariates and observed outcome are perturbed as $\widetilde{\bX}_t=\bX_t+\boldsymbol{\xi}_t^{(X)}$ and $\widetilde Y_t=Y_t+\xi_t^{(Y)}$, where the coordinates of $\boldsymbol{\xi}_t^{(X)}$ are independent $\mathrm{Lap}(\Delta_{X,t}/\varepsilon_{X,t})$ variables and $\xi_t^{(Y)}\sim\mathrm{Lap}(\Delta_{Y,t}/\varepsilon_{Y,t})$.
Here, we use the sensitivity bounds $\Delta_{X,t}=2\sqrt{d}C_X$ and $\Delta_{Y,t}=2C_y$ for $t\in[T]$, where $C_X$ and $C_y$ are specified in Assumption~\ref{ass:XY_new}. The treatment assignment $Z_t$ is privatized via the randomized response as $\widetilde Z_t=1-Z_t$ with probability $\{1+\exp(\varepsilon_{Z,t})\}^{-1}$ and $\widetilde Z_t=Z_t$ otherwise. The corresponding per-round privacy budgets $\varepsilon_{X,t}$, $\varepsilon_{Z,t}$, and $\varepsilon_{Y,t}$ are chosen as $\varepsilon_{X,t}\equiv\varepsilon_X =\varepsilon_{\mathrm{adapt}}/3$, $\varepsilon_{Z,t}\equiv\varepsilon_Z =\varepsilon_{\mathrm{adapt}}/3$, and $\varepsilon_{Y,t}\equiv\varepsilon_Y =\varepsilon_{\mathrm{adapt}}/3$ for all $t\in[T]$. The regression-adjusted ANA updates are applied to the privatized records, retaining the actual assignment probabilities in the IPW denominators. Specifically, the ridge regression coefficients are computed as
\begin{align*}
\bbeta_t(1)
&=
\Big(\lambda \bI_d+\sum_{s=1}^{t-1}\widetilde{\bX}_s\widetilde{\bX}_s^\T\Big)^{-1}\sum_{s=1}^{t-1}\frac{\widetilde Z_s\widetilde Y_s\widetilde{\bX}_s}{P_s},
\\
\bbeta_t(0)
&=
\Big(\lambda \bI_d+\sum_{s=1}^{t-1}\widetilde{\bX}_s\widetilde{\bX}_s^\T\Big)^{-1}\sum_{s=1}^{t-1}\frac{(1-\widetilde Z_s)\widetilde Y_s\widetilde{\bX}_s}{1-P_s},
\end{align*}
where $\lambda>0$ and empty sums are
interpreted as zero, so that $\bbeta_1(z)=\boldsymbol{0}$ for $z\in\{0,1\}$.
The stochastic gradient for allocation update is then given by
\[
\widetilde G_t^{\mathrm{Naive}}
=
-\frac{\widetilde Z_t
\bigl\{\widetilde Y_t-\widetilde{\bX}_t^\T\bbeta_t(1)\bigr\}^2}
{P_t^3}
+
\frac{(1-\widetilde Z_t)
\bigl\{\widetilde Y_t-\widetilde{\bX}_t^\T\bbeta_t(0)\bigr\}^2}
{(1-P_t)^3},
\]
which replaces the stochastic gradient in ANA. By the property of sequential composition within each round, parallel composition across rounds, and post-processing, the released allocation sequence satisfies $\varepsilon_{\mathrm{adapt}}$-DP. As in DP-ANA, public release additionally perturbs the final adaptive AIPW estimator using a Laplace mechanism calibrated to its conditional sensitivity, with privacy budget $\varepsilon_\tau$. The joint release of the allocation sequence and $\widetilde{\tau}_T$ as defined in \eqref{eq:tilde_tau} therefore satisfies $(\varepsilon_{\mathrm{adapt}}+\varepsilon_\tau)$-DP.

\subsection{Variance estimation for the regression-adjusted RCT method}
\label{supsubsec:rct}
Unlike the adaptive designs targeting the Neyman allocation, RCT employs a fixed allocation probability $P_t=1/2$ for all $t\in[T]$. Substituting $P=1/2$ and the oracle regression coefficients $\bbeta^*(z)$, $z\in\{0,1\}$, into \eqref{eq:var_adaptive_AIPW} yields the corresponding normalized variance
\[
T\cdot V^*_{T,\mathrm{RCT}} =\cE^2(1)+\cE^2(0)+2\varrho\cE(1)\cE(0),
\]
which, together with \eqref{eq:varNeyman_AIPW}, implies that $T\cdot V^*_{T,\mathrm{RCT}}-T\cdot V_T^*=\{\cE(1)-\cE(0)\}^2.$ Thus, the normalized variance under balanced allocation does not generally approach the optimal Neyman variance. Thus, the variance estimators developed in Section~\ref{subsec:inference}, which rely on asymptotic variance optimality, are not directly applicable to RCT. Accordingly, this section presents the corresponding variance estimators for regression-adjusted RCT.

Provided that
\begin{equation}
T^{-1}\sum_{t=1}^T
\eE\|\bbeta_t(z)-\bbeta^*(z)\|_2^2=o(1),
\quad z\in\{0,1\},
\label{eq:rct-mean-square}
\end{equation}
it follows from \eqref{eq:var_adaptive_AIPW}, Assumption~\ref{ass:XY_new} and the Cauchy-Schwarz inequality that $T\cdot\var(\widehat{\tau}_T)-T\cdot V_{T,\mathrm{RCT}}^*=o(1)$. Analogous to Section~\ref{subsec:inference}, we use $\varrho\leq 1$ to obtain the upper bound for inference:
\[
T\cdot V_{T,\mathrm{RCT}}^*\leq \{\cE(1)+\cE(0)\}^2=:T\cdot V_{T,B,\mathrm{RCT}}.
\]
We next estimate $V_{T,B,\mathrm{RCT}}$ using the residual second-moment estimators in Section~\ref{subsec:inference} with $P_t=1/2$, yielding
\[
\widehat{V}_{T,B,\mathrm{RCT}}=\frac{\{\widehat{\cE}(1)+\widehat{\cE}(0)\}^2}{T}.
\]
Moreover, if $\widehat{\varrho}_T-\varrho=o_p(1)$, we construct
\[
\widehat{V}_{T,B,\mathrm{RCT}}^*=\frac{\widehat{\cE}^{2}(1)+\widehat{\cE}^{2}(0)+2\widehat{\varrho}_T\widehat{\cE}(1)\widehat{\cE}(0)}{T}.
\]

Following the proof of Lemma~\ref{lem:consistency} with $P_t=1/2$, we then have $\widehat{\cE}(z)-\cE(z)=o_p(1)$ for $z\in\{0,1\}$. By the same argument as in the proof of Corollary~\ref{cor:inference}, we have
\[
T\cdot\widehat{V}_{T,B,\mathrm{RCT}}-T\cdot V_{T,B,\mathrm{RCT}}=o_p(1),
\quad
T\cdot\widehat{V}_{T,B,\mathrm{RCT}}^*-T\cdot V_{T,\mathrm{RCT}}^*=o_p(1).
\]
Under Assumption~\ref{ass:normality}(i), condition \eqref{eq:rct-mean-square} ensures that replacing the sequential regression coefficients by their oracle counterparts changes the AIPW estimator by $o_p(T^{-1/2})$. The central limit theorem for the oracle estimator and Slutsky's theorem then yield
\[
\frac{\widehat{\tau}_T-\tau}{\sqrt{V_{T,\mathrm{RCT}}^*}}
\overset{d}{\to}\cN(0,1).
\]
Consequently, analogous Wald-type inference to that in Corollary~\ref{cor:inference} can be developed for RCT using the corresponding variance estimators.

\section{Additional simulation results}
\label{supsec:supsimu-total}

\subsection{Sensitivity calibration}
\label{supsubsec:calibration}

In this section, we derive the $\ell_1$-sensitivities used in the simulations presented in Sections~\ref{sec:simulation} and~\ref{supsec:supsimu-total}, with the sensitivity calibration for Gaussian residuals deferred to Section~\ref{supsubsec:gaussian}.

\textbf{(i) Regression-adjusted design}. Recall that $\bX_t=(1,W_t)^\T$, where $W_t\sim\mathrm{Uniform}[-1,1]$, and the potential outcomes are generated as $y_t(0)=-0.2-0.3W_t+0.5E_{0,t}$ and $y_t(1)=0.2+0.4W_t+1.2E_{1,t}$. For $z\in\{0,1\}$, let $\cS_z$ denote the support of $(W_t,y_t(z))$. Since $E_{0,t}$ and $E_{1,t}$ have marginals of $\mathrm{Uniform}[-1,1]$ distribution, and are independent of $W_t$, we have $\cS_0=\{(w,y)\in\eR^2: |w|\leq 1,|y+0.2+0.3w|\leq 0.5\}$, and $\cS_1=\{(w,y)\in\eR^2: |w|\leq 1,|y-0.2-0.4w|\leq 1.2\}.$ We assume that $\cS_0$ and $\cS_1$ are publicly known prior to the experiment. As in the proof of Lemma~\ref{lem:sensitivity}(i), we compute the $\ell_1$-sensitivities of the Gram-matrix increment $\bU_t^{(S)}$, the IPW increment $\bU_t^{(b)}$, and the stochastic gradient $G_t$ in Step~3 of  Algorithm~\ref{algor:regression}, conditional on the privatized statistics from previous rounds, with $P_t$ and $\bbeta_t(z)$ held fixed.

First, since $\bU_t^{(S)}=(1,W_t,W_t^2)^\T$, we have
\begin{equation}
    \label{eq:sen_sim_S}
    \Delta_{S,t}=\max_{w,w'\in[-1,1]}|w-w'|(1+|w+w'|) =\frac{9}{4},
\end{equation}
where the last equality follows from
$|w-w'|\leq 2-|w+w'|$, with the maximum attained  at $(w,w')=(1,-1/2)$.

Next, for a record replacement that preserves the treatment assignment $z\in\{0,1\}$, the identity $|u|+|v|=\max_{s\in\{-1,1\}}|u+sv|$ yields that
\[
\begin{aligned}
\max_{(w,y),(w',y')\in\cS_z}
\left\{|y-y'|+|wy-w'y'|\right\}
&=\max_{s\in\{-1,1\}}
\left\{
\max_{(w,y)\in\cS_z}(1+sw)y
-\min_{(w,y)\in\cS_z}(1+sw)y
\right\}\\
&=
\begin{cases}
23/10, & z=0,\\
193/40, & z=1,
\end{cases}
\end{aligned}
\]
where the last equality follows from evaluating the extrema of the corresponding quadratic functions of $w$ over $[-1,1]$.
When the treatment assignment changes, the two records contribute to different blocks, with  $\max_{(w,y)\in\cS_z}(1+|w|)|y|$ equal to $2$ and $3.6$ for $z=0$ and $z=1$, respectively. Accounting for the  inverse probability weights in the two cases, we obtain
\begin{equation}
    \label{eq:sen_sim_b}
\Delta_{b,t}=\frac{193}{40P_t}\vee\frac{23}{10(1-P_t)}\vee\left(\frac{3.6}{P_t}+\frac{2}{1-P_t}\right).
\end{equation}

Finally, let $\bbeta_t(z)=(\beta_{t,0}(z),
\beta_{t,1}(z))^\T$. By the definition of $\cS_z$, we have
\[
\max_{(w,y)\in\cS_z}
|y-\beta_{t,0}(z)-w\beta_{t,1}(z)|
=
\begin{cases}
|-0.2-\beta_{t,0}(0)|+|-0.3-\beta_{t,1}(0)|+0.5,
& z=0,\\
|0.2-\beta_{t,0}(1)|+|0.4-\beta_{t,1}(1)|+1.2,
& z=1.
\end{cases}
\]
Since $G_t$ is nonpositive for $Z_t=1$ and
nonnegative for $Z_t=0$, it follows that
\begin{equation}
    \label{eq:sen_sim_P}
\Delta_{P,t}=\frac{\big\{|0.2-\beta_{t,0}(1)|+|0.4-\beta_{t,1}(1)|+1.2\big\}^2}{P_t^3}+\frac{\big\{|-0.2-\beta_{t,0}(0)|+|-0.3-\beta_{t,1}(0)|+0.5\big\}^2}{(1-P_t)^3}.
\end{equation}

Conditional on the privatized statistics from previous rounds, the sensitivities in \eqref{eq:sen_sim_S}, \eqref{eq:sen_sim_b} and \eqref{eq:sen_sim_P} are determined by the known supports $\cS_0$ and $\cS_1$ and remain unchanged under record replacement. Hence, the privacy guarantee in Proposition~\ref{prop:privacy}(i) continues to hold.

For the final release of the adaptive AIPW estimator $\widetilde{\tau}_T$, we follow the proof of Lemma~\ref{lem:sensitivity}(ii) and compute the sensitivity of $\widehat{\tau}_T$ conditional on the privatized statistics generated during the experiment. Let $\bx=(1,w)^\T$. Recall that $\widehat{\tau}_T=T^{-1}\sum_{t=1}^T\psi_t(W_t,Z_t,Y_t)$, where $\psi_t$, evaluated at $(W_t,Z_t,Y_t)=(w,z,y)$, is given by
\[
\psi_t(w,z,y) =\bx^\T\{\bbeta_t(1)-\bbeta_t(0)\} +\frac{\{y-\bx^\T\bbeta_t(1)\}z}{P_t} -\frac{\{y-\bx^\T\bbeta_t(0)\}(1-z)}{1-P_t}.
\]
For each $z\in\{0,1\}$, $\psi_t(w,z,y)$ is affine in $(w,y)$ and hence attains its maximum and minimum over $\cS_z$ at the vertices of $\cS_z$. Conditional on the privatized statistics, a record replacement changes only one summand of $\widehat{\tau}_T$, yielding that
\begin{equation}
\label{eq:delta_tau}
\Delta_\tau =\frac{1}{T}\max_{t\in[T]}
\left\{ \max_{\substack{z\in\{0,1\},(w,y)\in\cS_z}}
\psi_t(w,z,y)-\min_{\substack{z\in\{0,1\},
(w,y)\in\cS_z}}
\psi_t(w,z,y)
\right\}.
\end{equation}
The scale of the Laplace perturbation in~\eqref{eq:tilde_tau} is thus set to $\Delta_\tau/\varepsilon_\tau$, so that the privacy guarantee in Proposition~\ref{prop:privacy}(ii) continues to hold.

For the regression-adjusted naive design described in Section~\ref{supsubsec:naive-regression}, since $\bX_t=(1,W_t)^\T$ with $W_t\in[-1,1]$, we use the following sensitivity bounds
\[
\Delta_{X,t}=\max_{w,w'\in[-1,1]}|w-w'|=2,
\quad\Delta_{Y,t}=2C_y=3.6.
\]
For the final release of the adaptive AIPW estimator $\widetilde{\tau}_T$, we compute $\Delta_\tau$ according to \eqref{eq:delta_tau}, with $P_t$ and $\bbeta_t(z)$ obtained under the naive design.

For the simulations with uninformative covariates in Section~\ref{supsubsec:uninformative}, the sensitivities are computed in the same manner using the corresponding supports of $(W_t,y_t(z))$.

\textbf{(ii) Designs without covariates}.
In the absence of covariates, the potential outcomes satisfy $|y_t(z)|\leq C_y=1.2$ for $z\in\{0,1\}$. As in the proof of Lemma~\ref{lem:L1sen}(i), conditional on the privatized gradients from previous rounds, we retain the dependence of the sensitivity bound on $P_t$ and set
\[
\Delta_{G_t} =2C_y^2\left(\frac{1}{P_t^3}\vee\frac{1}{(1-P_t)^3}\right)\leq 2C_y^2h_t^3.
\]
For the naive design described in Section~\ref{subsec:naive-comparison}, we set $\Delta_{Y_t}=2C_y=2.4$. For the final release of the adaptive IPW estimator, we set $\Delta_\tau=2C_yh_T/T$ for both DP-ANA and the naive design, according to the sensitivity bound in Lemma~\ref{lem:L1sen}(ii).

\subsection{Additional simulations for regression-adjusted DP-ANA}
\label{supsubsec:simu}
\subsubsection{Sensitivity to residual correlation}
\label{supsubsubsec:cor}
To examine the effect of residual correlation on the performance of the proposed design, we extend the simulation setting in Section~\ref{sec:simulation} to two cases with $\rho_E\in\{0,1\}$, corresponding to independent and perfectly positively correlated residuals, respectively. All other simulation settings remain unchanged. We evaluate the normalized variances of the (adaptive) AIPW estimators as well as the empirical sizes and powers of the Wald tests. For inference based on $\widehat{V}_{T,B}^*$, we retain $\widehat{\varrho}_T=0.5$ as in Section~\ref{sec:simulation} to further examine the effect of misspecifying the residual correlation.

\begin{figure}[!htbp]
\centering
\includegraphics[width=1\textwidth]{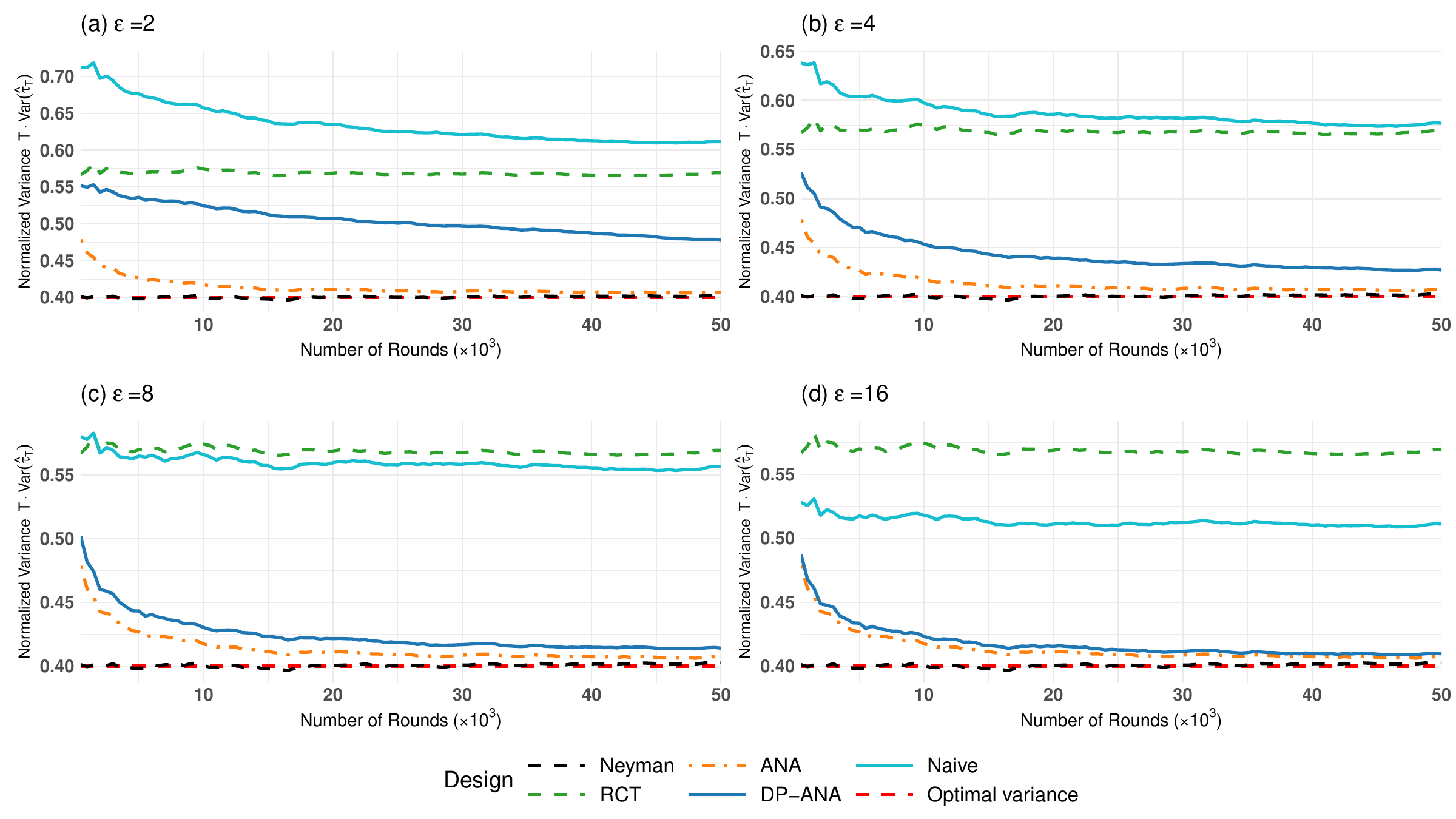}
\caption{Normalized variances of the (adaptive) AIPW estimator $\widehat{\tau}$ across different designs and privacy budgets with $\rho_E=0$.}
\label{fig:rho=0}
\end{figure}

\begin{figure}[!htbp]
\centering
\includegraphics[width=1\textwidth]{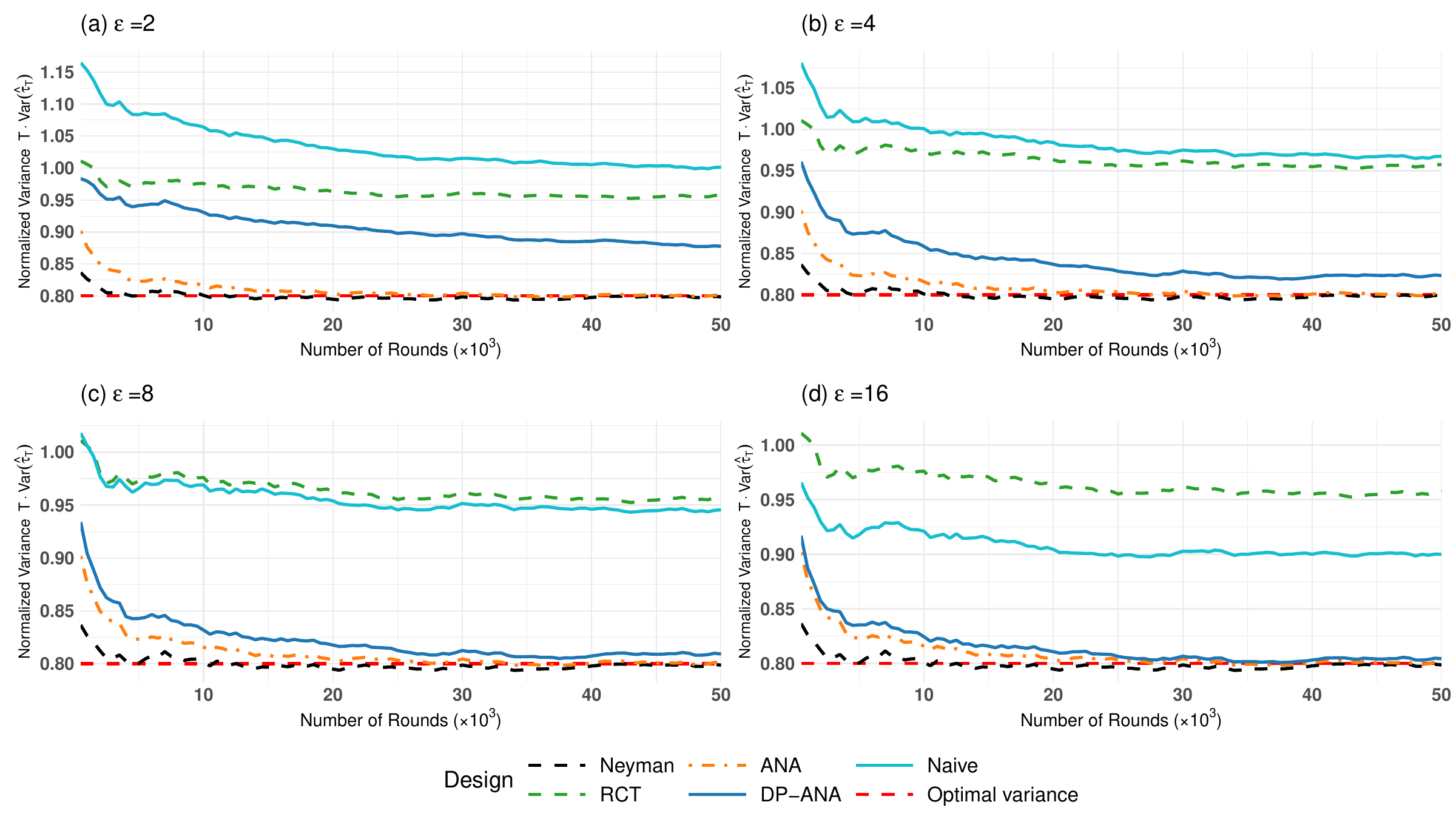}
\caption{Normalized variances of the (adaptive) AIPW estimator $\widehat{\tau}$ across different designs and privacy budgets with $\rho_E=1$.}
\label{fig:rho=1}
\end{figure}

Figures~\ref{fig:rho=0} and \ref{fig:rho=1} present the normalized variance curves under $\rho_E=0$ and $\rho_E=1$, respectively. The results exhibit patterns similar to those in the main experiment, further supporting the efficiency of DP-ANA across different residual correlation settings.

\begin{table}[htbp!]
\centering
\caption{Empirical sizes and powers (\%) of the Wald tests at the nominal level $\alpha=0.05$ with $\rho_E=0$ and $\widehat{\varrho}_T=0.5$.}
\label{tab:testing-rho0}
\footnotesize
\setlength{\tabcolsep}{3pt}
\begin{tabular}{@{}lc ccc@{\hspace{10pt}}ccc@{}}
\toprule
& & \multicolumn{6}{c}{$\widehat{V}_{T,B}/\widehat{V}_{T,B}^{*}$} \\
\cmidrule(lr){3-8}
& & \multicolumn{3}{c}{$\tau_{H_0}=\tau$}
  & \multicolumn{3}{c}{$\tau_{H_0}=0.9\tau$} \\
\cmidrule(lr){3-5}\cmidrule(lr){6-8}
Design &
& $T=3{,}000$ & $T=5{,}000$ & $T=8{,}000$
& $T=3{,}000$ & $T=5{,}000$ & $T=8{,}000$ \\
\midrule
Neyman & &
0.56/1.58 & 0.49/1.53 & 0.56/1.62 &
71.02/82.21 & 95.82/98.25 & 99.85/99.95 \\
RCT & &
1.09/2.32 & 1.05/2.33 & 1.14/2.30 &
59.41/69.63 & 88.90/93.40 & 98.78/99.38 \\
ANA & &
0.77/2.06 & 0.63/1.90 & 0.65/1.88 &
69.96/81.12 & 95.16/97.88 & 99.81/99.94 \\
\midrule
\multirow{4}{*}{DP-ANA} & $\varepsilon_{\mathrm{adapt}}=2$ &
1.66/3.78 & 1.72/3.83 & 1.65/3.68 &
68.20/78.66 & 93.04/96.37 & 99.47/99.78 \\
& $\varepsilon_{\mathrm{adapt}}=4$ &
1.14/2.87 & 1.01/2.64 & 0.94/2.49 &
69.15/79.76 & 94.35/97.30 & 99.70/99.90 \\
& $\varepsilon_{\mathrm{adapt}}=8$ &
0.87/2.46 & 0.81/2.18 & 0.80/2.17 &
69.77/80.68 & 94.88/97.65 & 99.78/99.93 \\
& $\varepsilon_{\mathrm{adapt}}=16$ &
0.82/2.23 & 0.72/1.98 & 0.70/1.95 &
70.04/81.01 & 95.10/97.80 & 99.80/99.93 \\
\addlinespace[4pt]
\multirow{4}{*}{Naive} & $\varepsilon_{\mathrm{adapt}}=2$ &
3.43/6.75 & 3.28/6.55 & 3.17/6.20 &
66.08/75.82 & 90.77/94.65 & 98.84/99.50 \\
& $\varepsilon_{\mathrm{adapt}}=4$ &
2.45/5.14 & 2.33/5.03 & 2.38/5.04 &
67.15/77.40 & 92.05/95.62 & 99.18/99.69 \\
& $\varepsilon_{\mathrm{adapt}}=8$ &
1.98/4.29 & 1.98/4.29 & 1.91/4.29 &
67.97/78.21 & 92.73/96.09 & 99.37/99.76 \\
& $\varepsilon_{\mathrm{adapt}}=16$ &
1.46/3.39 & 1.43/3.46 & 1.46/3.44 &
68.65/79.25 & 93.53/96.82 & 99.53/99.84 \\
\bottomrule
\end{tabular}
\end{table}

\begin{table}[htbp!]
\centering
\caption{Empirical sizes and powers (\%) of the Wald tests at the nominal level $\alpha=0.05$ with $\rho_E=1$ and $\widehat{\varrho}_T=0.5$.}
\label{tab:testing-rho1}
\footnotesize
\setlength{\tabcolsep}{3pt}
\begin{tabular}{@{}lc ccc@{\hspace{10pt}}ccc@{}}
\toprule
& & \multicolumn{6}{c}{$\widehat{V}_{T,B}/\widehat{V}_{T,B}^{*}$} \\
\cmidrule(lr){3-8}
& & \multicolumn{3}{c}{$\tau_{H_0}=\tau$}
  & \multicolumn{3}{c}{$\tau_{H_0}=0.9\tau$} \\
\cmidrule(lr){3-5}\cmidrule(lr){6-8}
Design &
& $T=3{,}000$ & $T=5{,}000$ & $T=8{,}000$
& $T=3{,}000$ & $T=5{,}000$ & $T=8{,}000$ \\
\midrule
Neyman & &
4.91/8.81 & 4.84/8.83 & 5.04/9.00 &
65.98/75.16 & 89.16/93.38 & 98.06/99.01 \\
RCT & &
4.99/8.09 & 5.06/8.20 & 5.20/8.17 &
58.05/66.12 & 82.85/87.72 & 95.69/97.22 \\
ANA & &
5.38/9.59 & 5.20/9.36 & 5.28/9.35 &
65.79/74.57 & 88.84/93.05 & 97.89/98.95 \\
\midrule
\multirow{4}{*}{DP-ANA} & $\varepsilon_{\mathrm{adapt}}=2$ &
7.13/11.82 & 6.93/11.66 & 7.09/11.74 &
64.95/73.48 & 87.22/91.62 & 97.15/98.33 \\
& $\varepsilon_{\mathrm{adapt}}=4$ &
6.21/10.67 & 5.96/10.31 & 6.02/10.29 &
65.38/74.07 & 88.07/92.40 & 97.66/98.77 \\
& $\varepsilon_{\mathrm{adapt}}=8$ &
5.72/9.96 & 5.60/9.73 & 5.56/9.74 &
65.62/74.42 & 88.66/92.85 & 97.85/98.88 \\
& $\varepsilon_{\mathrm{adapt}}=16$ &
5.54/9.77 & 5.43/9.48 & 5.44/9.29 &
65.81/74.61 & 88.64/92.96 & 97.91/98.91 \\
\addlinespace[4pt]
\multirow{4}{*}{Naive} & $\varepsilon_{\mathrm{adapt}}=2$ &
9.14/14.50 & 9.04/14.35 & 8.94/14.20 &
63.73/71.70 & 85.59/90.15 & 96.44/97.87 \\
& $\varepsilon_{\mathrm{adapt}}=4$ &
8.08/13.00 & 8.09/13.06 & 7.96/12.98 &
64.36/72.73 & 86.46/90.86 & 96.77/98.13 \\
& $\varepsilon_{\mathrm{adapt}}=8$ &
7.25/12.12 & 7.37/12.06 & 7.35/12.34 &
64.63/73.22 & 86.96/91.47 & 97.03/98.31 \\
& $\varepsilon_{\mathrm{adapt}}=16$ &
6.54/11.16 & 6.69/11.25 & 6.81/11.45 &
65.03/73.67 & 87.63/91.90 & 97.30/98.47 \\
\bottomrule
\end{tabular}
\end{table}

Tables~\ref{tab:testing-rho0} and \ref{tab:testing-rho1} illustrate the effect of residual correlation on statistical inference. As established in Corollary~\ref{cor:inference}(i), inference based on $\widehat{V}_{T,B}$ as defined in \eqref{eq:hat_V_B} is asymptotically valid regardless of the residual correlation. As the residual correlation increases, the gap between $V_{T,B}$ and $V_T^*$ narrows, leading to less conservative inference. Accordingly, for DP-ANA, the empirical sizes of the tests based on $\widehat{V}_{T,B}$ are substantially below the nominal level when $\rho_E=0$, but approach the nominal level as the privacy budget increases when $\rho_E=1$. In contrast, inference based on $\widehat{V}_{T,B}^*$ is sensitive to misspecification of the residual correlation. Overestimating the residual correlation when $\rho_E=0$ leads to conservative inference, whereas underestimating it when $\rho_E=1$ results in substantial size inflation, even for $\varepsilon_{\mathrm{adapt}}=16$. These findings highlight the importance of the consistency  condition on $\widehat{\varrho}_T$ in Corollary~\ref{cor:inference}(ii).

\subsubsection{Sensitivity to tuning parameters}
\label{supsubsubsec:sensitivity}
In this section, we further examine the sensitivity of the proposed regression-adjusted DP-ANA design to the truncation constant $C_h$, the learning rate constant $C_\eta$, the parameter $\lambda$ for the definition of ridge parameter in \eqref{eq:spectral-ridge}, and the privacy budget allocation $(\varepsilon_S,\varepsilon_b,\varepsilon_P)$. Taking the parameter settings in Section~\ref{sec:simulation} as the baseline, we vary one component at a time while keeping the remaining settings unchanged. For each parameter setting, we evaluate the normalized variance of the adaptive AIPW estimator under privacy budgets
$\varepsilon_{\mathrm{adapt}}\in\{2,4,8,16\}$.

\begin{figure}[htbp!]
\centering
\includegraphics[width=1\textwidth]{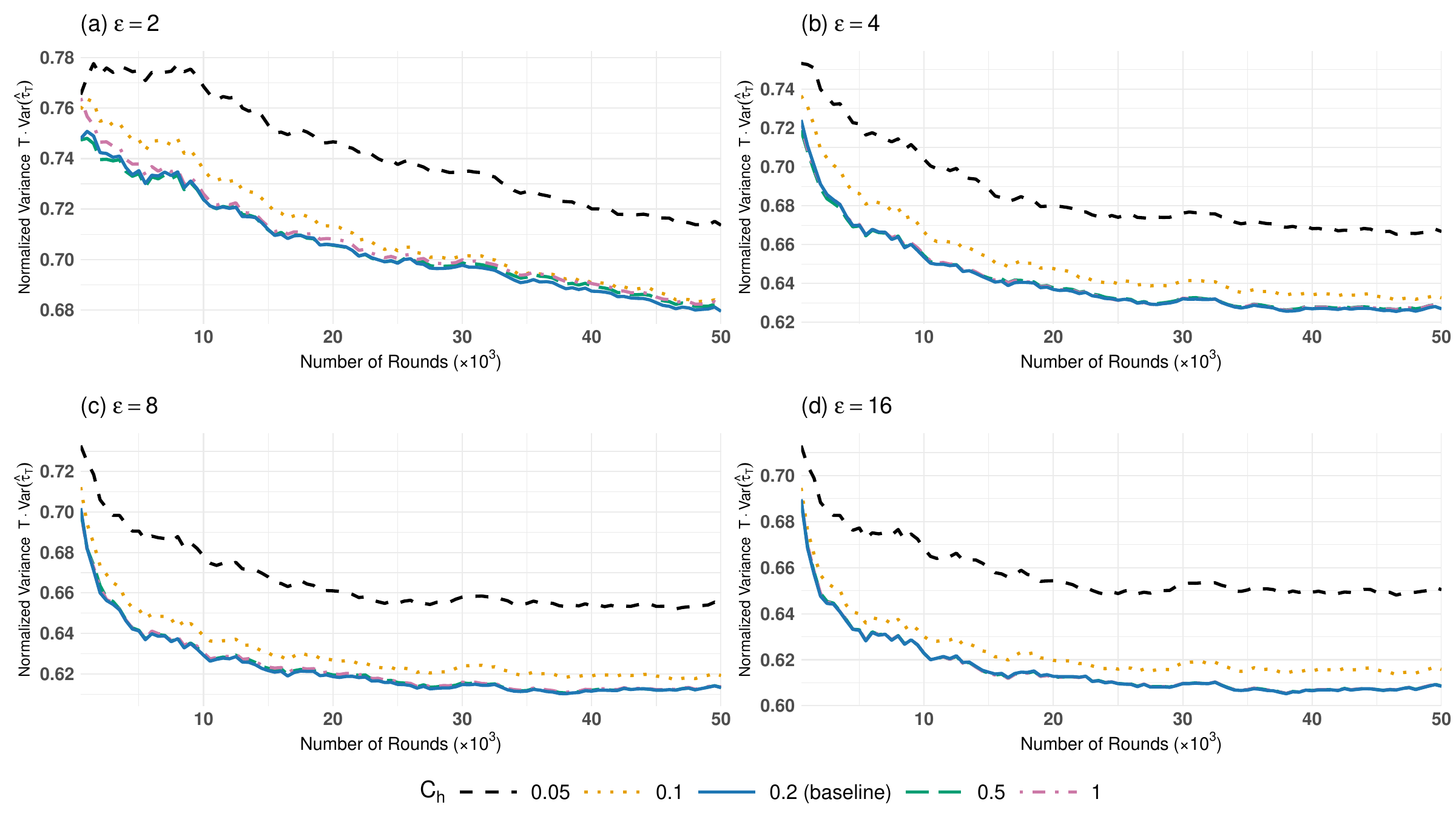}
\caption{Normalized variances of the adaptive AIPW estimator $\widehat{\tau}$ under DP-ANA across different values of $C_h$ and privacy budgets.}
\label{fig:sensitivity_c_h}
\end{figure}

\begin{figure}[htbp!]
\centering
\includegraphics[width=1\textwidth]{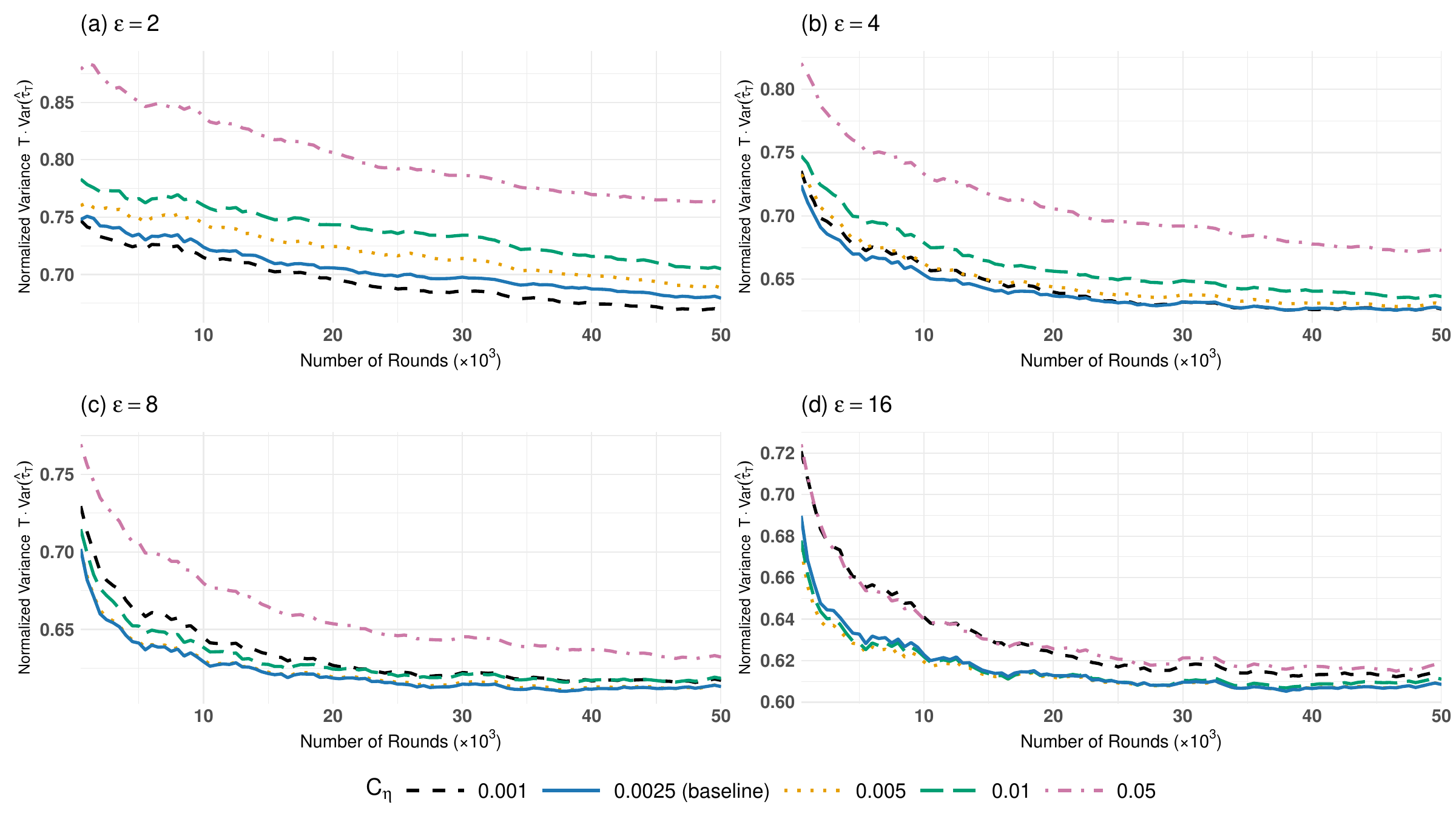}
\caption{Normalized variances of the adaptive AIPW estimator $\widehat{\tau}$ under DP-ANA across different values of $C_\eta$ and privacy budgets.}
\label{fig:sensitivity_C_eta}
\end{figure}

\begin{figure}[htbp!]
\centering
\includegraphics[width=1\textwidth]{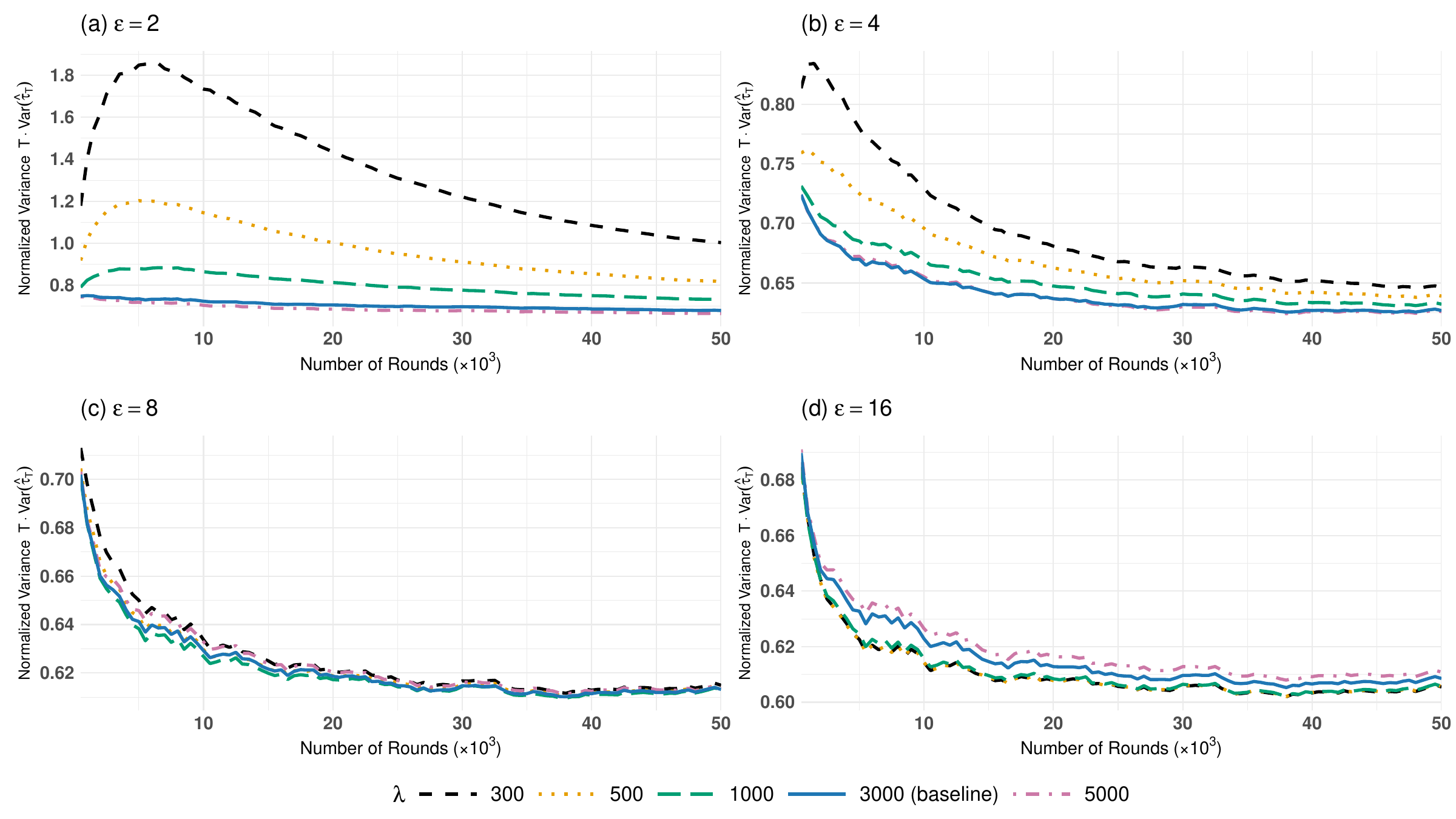}
\caption{Normalized variances of the adaptive AIPW estimator $\widehat{\tau}$ under DP-ANA across different values of $\lambda$ and privacy budgets.}
\label{fig:sensitivity_lambda}
\end{figure}

\begin{figure}[htbp!]
\centering
\includegraphics[width=1\textwidth]{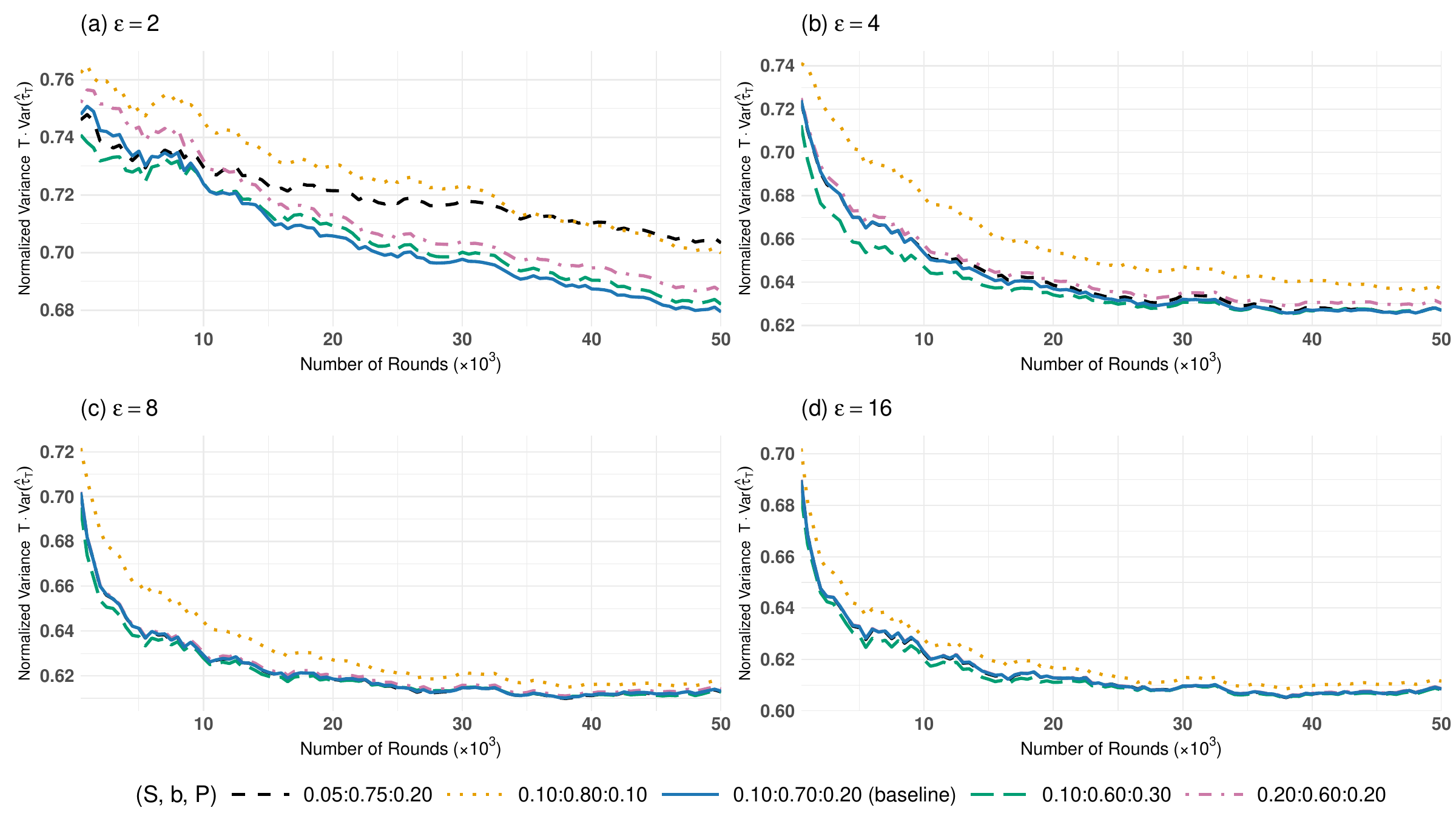}
\caption{Normalized variances of the adaptive AIPW estimator $\widehat{\tau}$ under DP-ANA across different privacy budget allocations and total privacy budgets.}
\label{fig:sensitivity_privacy_allocation}
\end{figure}

Figures~\ref{fig:sensitivity_c_h}--\ref{fig:sensitivity_privacy_allocation} present the sensitivity analysis of DP-ANA with respect to the four tuning parameters. Several observations are worth noting. First, the choice of $C_h$ involves a trade-off between the flexibility in allocation probabilities and the stability of allocation updates under privacy perturbations. A small value of $C_h$ leads to relatively large normalized variances, whereas the variance curves are nearly indistinguishable for $C_h\geq 0.2$, suggesting that DP-ANA is relatively insensitive to the choice of $C_h$ once the allocation interval is sufficiently wide. Second, the choice of $C_\eta$ reflects a trade-off between the convergence of allocation learning and the impact of privacy perturbations. Larger values of $C_\eta$ tend to inflate the normalized variance, particularly under smaller privacy budgets. These findings illustrate the trade-offs in tuning parameter selection as discussed in Implication (T1) of Section~\ref{subsec:implication}. Third, larger values of $\lambda$ help stabilize regression estimation under smaller privacy budgets, whereas smaller values become more favorable as the privacy budget increases. Finally, the results illustrate a trade-off in allocating the privacy budget between regression estimation and allocation learning. The differences across budget allocations diminish as $\varepsilon_{\mathrm{adapt}}$ increases. These observations motivate the adaptive privacy budget allocation discussed in Section~\ref{sec:conclusion}. Overall, the sensitivity of DP-ANA to tuning parameter selection decreases as the privacy budget increases, with the design exhibiting robust performance across a range of parameter settings.

\subsubsection{Performance under weaker ridge regularization}
\label{supsubsec:burnin}
In this section, we explore the use of a burn-in period to reduce the need for strong ridge regularization in private regression estimation. As discussed in Remark~\ref{rmk:lambda} and illustrated in Figure~\ref{fig:sensitivity_lambda} of Section~\ref{supsubsubsec:sensitivity}, a larger ridge parameter helps mitigate the impact of privacy perturbations on regression estimation when relatively few observations are available. This motivates us to incorporate a burn-in period to accumulate sufficient information for stable regression estimation before initiating the adaptive updates.

Specifically, we introduce a burn-in period of $T_0=1,000$ rounds for both ANA and DP-ANA, during which $P_t=1/2$ and $\bbeta_t(z)=\boldsymbol{0}$ for $z\in\{0,1\}$. At the end of the burn-in period, DP-ANA applies a single privacy perturbation to the accumulated Gram-matrix and IPW statistics to initialize the regression coefficients, while ANA uses their unperturbed counterparts. Both designs then proceed with their original adaptive update rules. We set $\lambda=10$ for ANA, DP-ANA, RCT, and Naive design. Only ANA and DP-ANA use the burn-in period. To accommodate the smaller ridge parameter, we allocate a larger share of the privacy budget to the Gram-matrix increment. Specifically, we set $(\varepsilon_S,\varepsilon_b,\varepsilon_P)=(0.30,0.60,0.10)\varepsilon_{\mathrm{adapt}}$ for DP-ANA. The remaining simulation settings follow those in Section~\ref{sec:simulation}.

\begin{figure}[htbp!]
\centering
\includegraphics[width=1\textwidth]{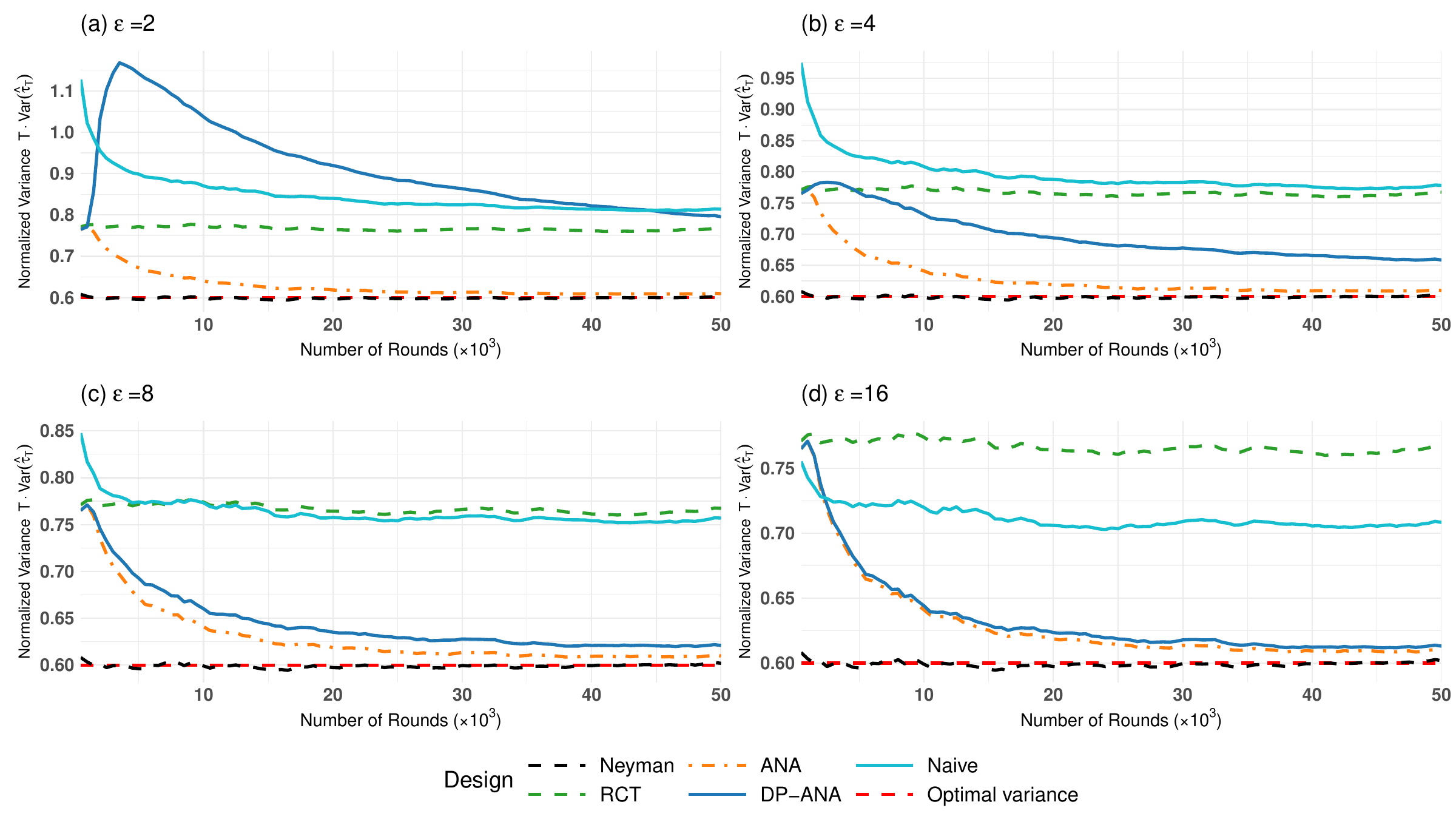}
\caption{Normalized variances of the (adaptive) AIPW estimator $\widehat{\tau}$ across different designs and privacy budgets, with a burn-in period incorporated into ANA and DP-ANA.}
\label{fig:burnin}
\end{figure}

Figure~\ref{fig:burnin} presents the normalized variance curves with a burn-in period incorporated into ANA and DP-ANA. With a substantially smaller ridge parameter ($\lambda=10$), DP-ANA still achieves lower normalized variances than RCT and Naive as the experiment progresses for $\varepsilon_{\mathrm{adapt}}\in\{4,8,16\}$. Although a temporary increase in variance is observed after the burn-in period under smaller privacy budgets, DP-ANA gradually approaches the optimal Neyman variance and closely matches its non-private counterpart as the privacy budget increases. These results suggest that incorporating a burn-in period, together with an appropriate privacy budget allocation, allows DP-ANA to maintain its efficiency gains without relying on strong ridge regularization.

\subsubsection{Robustness to unbounded residuals}
\label{supsubsec:gaussian}
To assess the robustness of the proposed design beyond the boundedness condition on the potential outcomes, we retain the potential outcome models in Section~\ref{sec:simulation} but generate the residual pairs $(E_{0,t},E_{1,t})$ from a bivariate Gaussian distribution with marginal distributions $\cN(0,\sigma_E^2)$, where $\sigma_E=0.5$, and correlation $\rho_E=0.5$. The residual pairs remain independent across participants and independent of the covariates. To accommodate the unboundedness of Gaussian residuals, we compute round-specific residual bounds for DP-ANA and outcome bounds for Naive after generating and fixing the finite population but prior to the experiment. These bounds are treated as prior information for calibrating the respective privacy perturbations. All other simulation settings follow those in Section~\ref{sec:simulation}.

\begin{figure}[htbp!]
\centering
\includegraphics[width=1\textwidth]{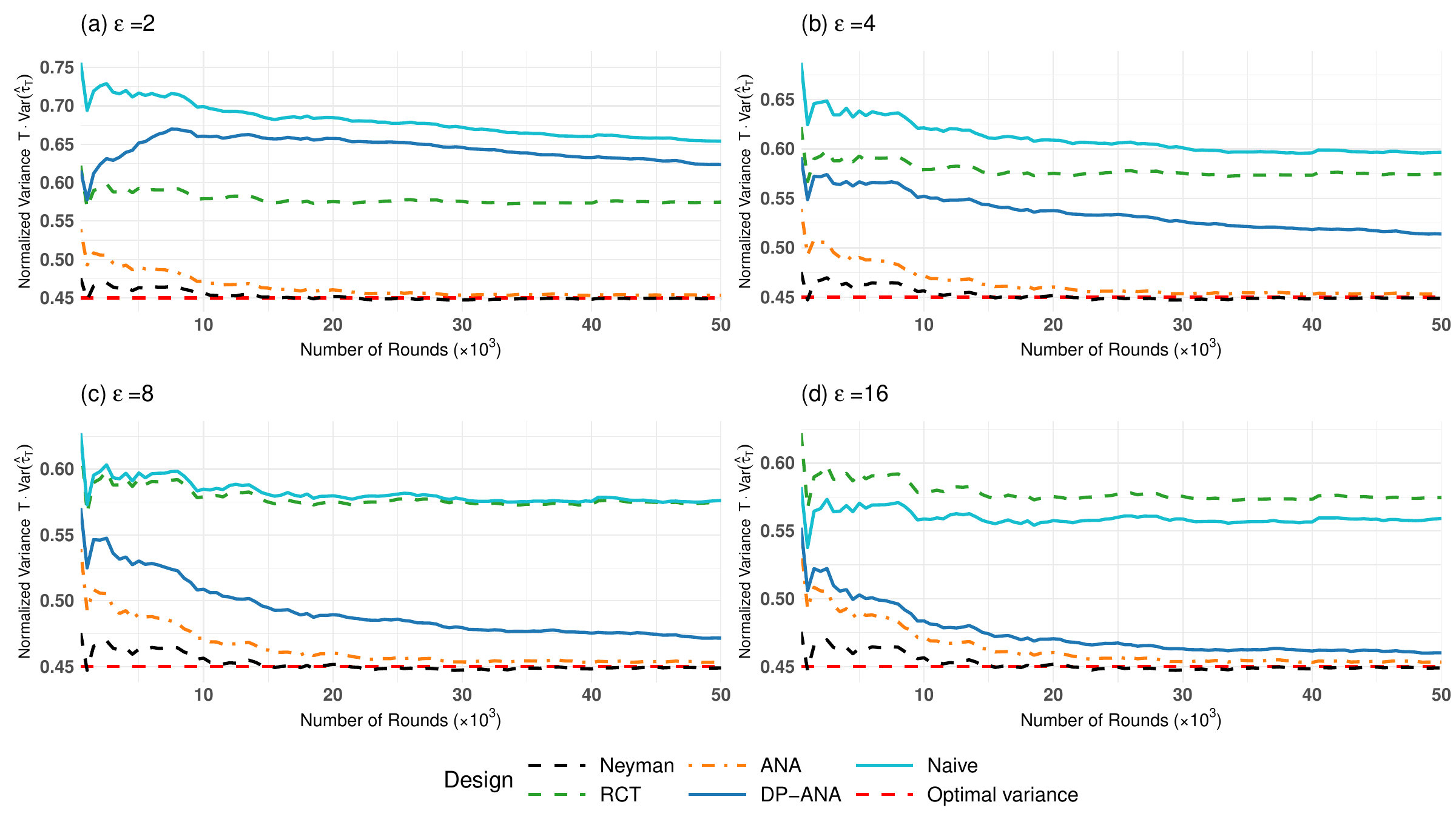}
\caption{Normalized variances of the (adaptive) AIPW estimator $\widehat{\tau}$ across different designs and privacy budgets with Gaussian residuals ($\sigma_E=0.5$).}
\label{fig:gau}
\end{figure}

Figure~\ref{fig:gau} presents the normalized variance curves under Gaussian residuals. Despite the unboundedness of the residuals, DP-ANA consistently outperforms Naive and achieves lower normalized variances than RCT for $\varepsilon_{\mathrm{adapt}}\in\{4,8,16\}$. Moreover, the normalized variance of DP-ANA gradually approaches the optimal Neyman variance as the experiment progresses, although this convergence is slower under smaller privacy budgets. These results complement the discussion in Remark~\ref{rmk:bound}(iii) on horizon-dependent bounds and demonstrate the robustness of DP-ANA to Gaussian residuals when prior information on the residual bounds is available.

\subsubsection{Robustness to uninformative covariates}
\label{supsubsec:uninformative}
To assess the robustness of the proposed regression-adjusted design to the lack of predictive information in the covariates,
we modify the potential outcome models in Section~\ref{sec:simulation} by using $y_t(0)=-0.2+0.5E_{0,t}$ and $y_t(1)=0.2+1.2E_{1,t}$.
The residual distribution and covariate generation remain the same as in Section~\ref{sec:simulation}, with $\rho_E=0.5$. Although $W_t$ is uninformative about the potential outcomes, which may be unknown in advance, we retain $\bX_t=(1,W_t)^\T$ for regression adjustment and implement the same algorithms as in Section~\ref{sec:simulation}. All other simulation settings remain unchanged.

\begin{figure}[htbp!]
\centering
\includegraphics[width=1\textwidth]{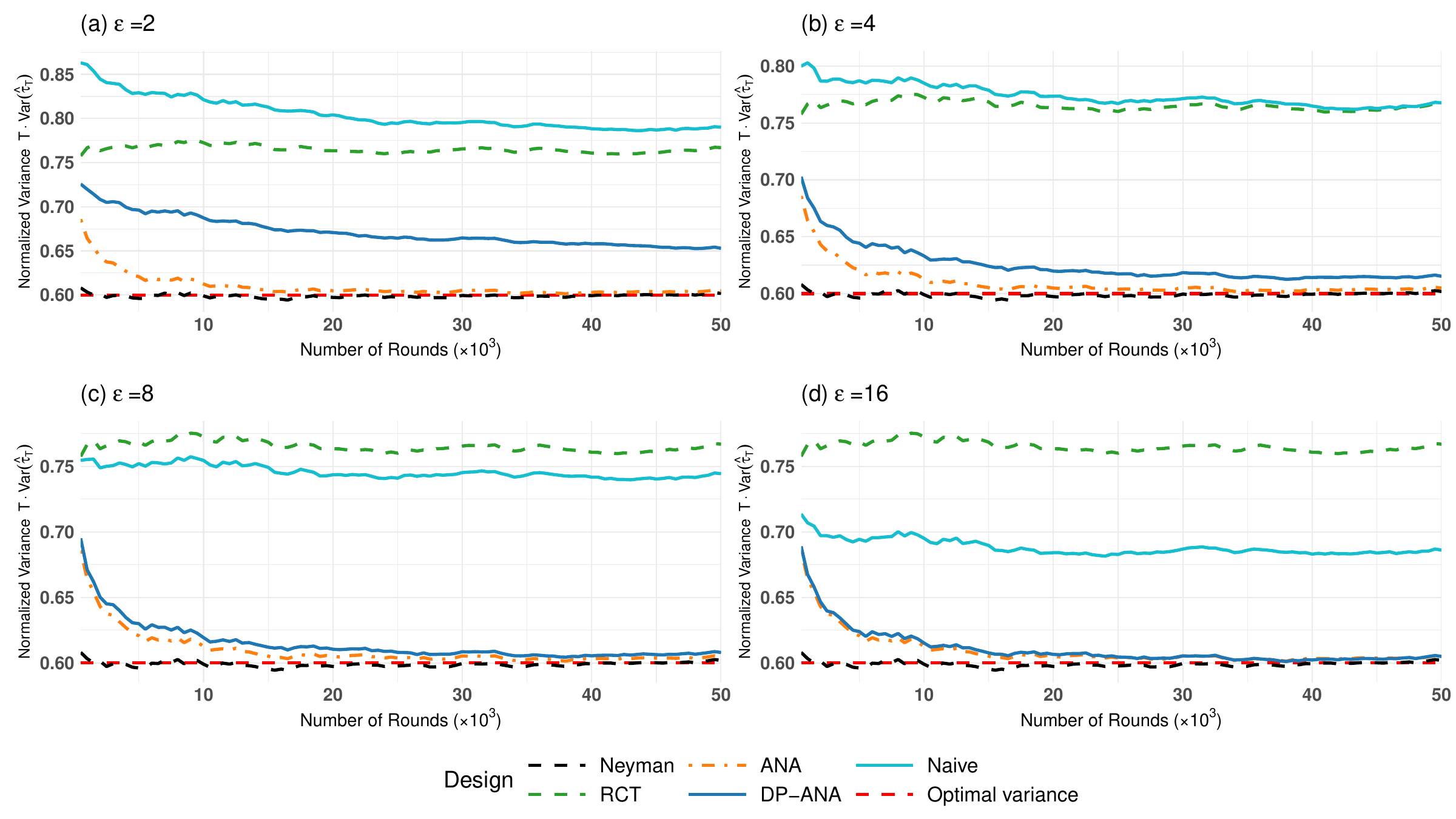}
\caption{Normalized variances of the (adaptive) AIPW estimator $\widehat{\tau}$ across different designs and privacy budgets with uninformative covariates.}
\label{fig:uninformative}
\end{figure}

Figure~\ref{fig:uninformative} presents the normalized variance curves under uninformative covariates. DP-ANA achieves lower normalized variances than both Naive and RCT across all considered privacy budgets and closely matches its non-private counterpart for $\varepsilon_{\mathrm{adapt}}\in\{4,8,16\}$. These results suggest that the proposed regression-adjusted design remains effective even in the absence of informative covariates, without requiring any modification to the algorithm.

\subsection{Simulations without covariates}
\label{supsec:supsimu}
To complement the analysis in Section~\ref{sec:warmup}, we evaluate the numerical performance of the DP-ANA design without covariates in this section. Consider a sequence of $T_{\max}=50,000$ participants, where the potential outcomes are generated as $y_t(z) \overset{\text{i.i.d.}}{\sim} \text{Uniform}(a_z,b_z)$ for $t\in[T_{\max}]$ and $z\in\{0,1\}$, with $(a_0,b_0) = (0.5,0.7)$ and $(a_1,b_1) = (1,1.2)$. We compare the proposed DP-ANA design with non-private ANA design and the Naive method introduced in Section~\ref{subsec:naive-comparison}, as well as with two non-adaptive competing methods, including the RCT which assigns treatment with a fixed probability $P_t=0.5$ at every round, and the oracle Neyman allocation $P^*=(1+\sqrt{109/364})^{-1}\approx 0.646$.
For practical implementation, we set the truncation parameter and the learning rate as $(h_t,\eta_t) = (2+0.1\log t,0.25t^{-1})$ for the ANA and DP-ANA designs. We consider two scenarios corresponding to internal analysis and public release. For internal analysis, we evaluate the adaptive IPW estimator $\widehat{\tau}$ under privacy budget for the stochastic gradient perturbation given by $\varepsilon_G\in\{0.5,1,2,4\}.$ For public release, we additionally evaluate the privatized adaptive IPW estimator $\widetilde{\tau}$ in Section~\ref{subsec:fullyadaptive}, fixing $\varepsilon_G=1$ and varying the privacy budget for the IPW estimation perturbation by $\varepsilon_\tau\in\{0.5,1,2,4\}$. Each simulation is repeated
50,000 times.

\begin{figure}[!htbp]
\centering
\includegraphics[width=1\textwidth]{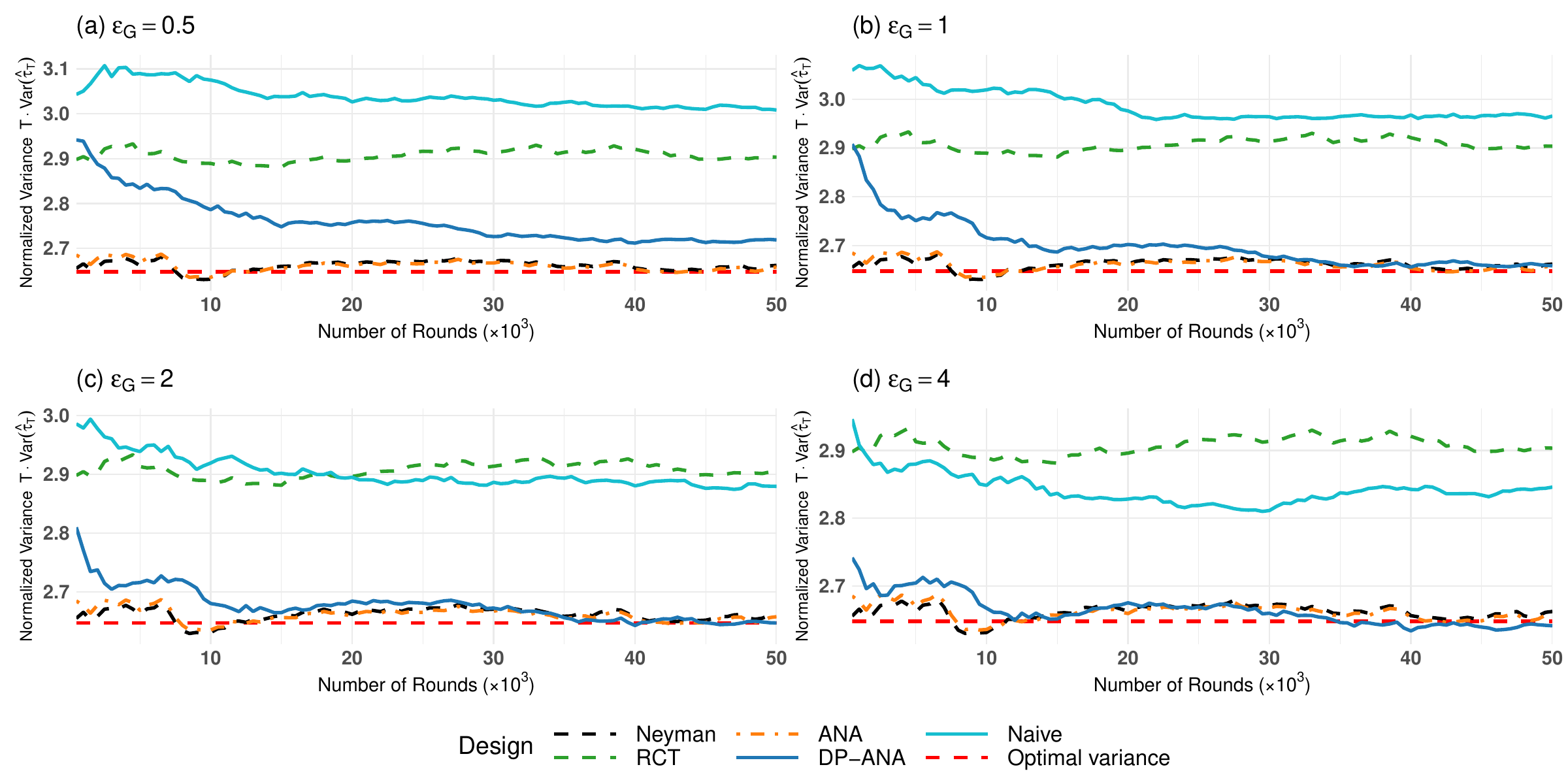}
\caption{Normalized variances of the (adaptive) IPW estimator $\widehat{\tau}$ across different designs and privacy budgets.}
\label{fig:scenario1}
\end{figure}

\begin{figure}[!htbp]
\centering
\includegraphics[width=1\textwidth]{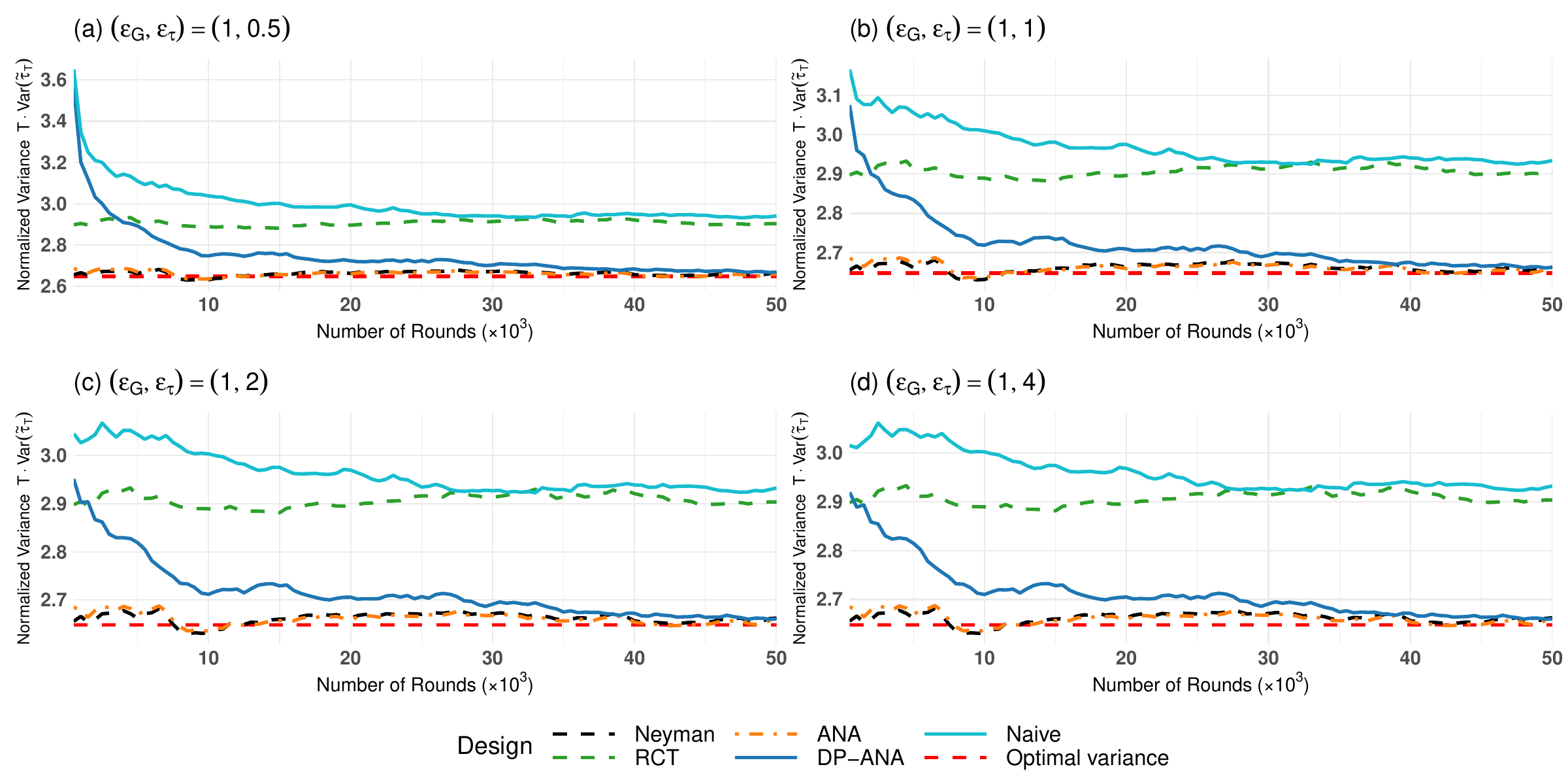}
\caption{Normalized variances of the privatized (adaptive) IPW estimator $\widetilde{\tau}$ across different designs and privacy budgets.}
\label{fig:scenario2}
\end{figure}

Figures~\ref{fig:scenario1} and \ref{fig:scenario2} plot the curves of normalized variances $T\cdot \var(\widehat{\tau})$ and $T\cdot \var(\widetilde{\tau})$, respectively, for each design against the experiment horizon $T$. Several apparent patterns are observable. First, as $T$ increases, the adaptive designs (including ANA and DP-ANA) eventually outperform RCT and all converge to the optimal Neyman variance. This indicates that, even under fixed privacy budgets, our proposed method incurs no efficiency loss in the asymptotic regime, corroborating Corollary~\ref{cor:pureNeyvar}.
Second, DP-ANA achieves substantial efficiency gains even in finite samples, with its normalized variance closely matching that of its non-private counterpart for $\varepsilon_G\in\{2,4\}$, consistent with Theorem~\ref{thm:pureDP}.
Third, compared with the internal analysis scenario in Figure~\ref{fig:scenario1}(b), the additional IPW estimation perturbation primarily affects the finite-sample behavior by inflating the variance in the early rounds of the experiment, particularly when $\varepsilon_\tau$ is relatively small (i.e., $\varepsilon_\tau\in\{0.5,1\}$). Nevertheless, it does not affect the asymptotic convergence of our proposal to the optimal Neyman variance under fixed privacy budgets, further corroborating Corollary~\ref{cor:pureNeyvar}.
Finally, Naive performs poorly: it fails to converge to the Neyman variance and can even underperform RCT, suggesting that directly perturbing outcomes and treatments leads to substantial efficiency loss. These findings are consistent with the discussion in Section~\ref{subsec:naive-comparison}.

\end{document}